\documentclass[11pt]{article}

\usepackage{geometry}
\usepackage[english]{babel}
\usepackage[utf8]{inputenc}
\usepackage[T1]{fontenc}

\usepackage[dvipsnames,table]{xcolor}   
\usepackage{tcolorbox}

\usepackage{graphicx}
\usepackage{subcaption}
\usepackage{float}
\usepackage{booktabs}
\usepackage{multirow}
\usepackage{makecell}
\usepackage{array}
\usepackage{longtable}
\usepackage{tabulary}
\usepackage{wrapfig}
\usepackage{rotating}
\usepackage{enumitem}
\usepackage{tikz}
\usepackage{pgf}
\usepackage{listings}
\usepackage{adjustbox}

\usepackage{amsmath,amsfonts,amsthm,bbm}
\usepackage{mathtools}
\mathtoolsset{showonlyrefs}
\usepackage{dsfont}
\usepackage{scalerel}
\usepackage{newpxtext,newpxmath}

\usepackage{algorithm}
\usepackage[noend]{algpseudocode}

\usepackage{natbib}
\usepackage{xr-hyper}
\usepackage[
  colorlinks,
  citecolor=blue,
  linkcolor=red,
  anchorcolor=red,
  urlcolor=blue
]{hyperref}

\usepackage{authblk}
\usepackage{todonotes}

\makeatletter
\let\oldparagraph\paragraph
\renewcommand{\paragraph}{\@ifstar{\my@paragraphstar}{\my@paragraphnostar}}
\newcommand{\my@paragraphstar}[1]{\oldparagraph*{#1.}}
\newcommand{\my@paragraphnostar}[1]{\oldparagraph{#1.}}
\makeatother

\definecolor{yg}{RGB}{245, 75, 66}

\definecolor{zr}{RGB}{34, 139, 34}

\definecolor{publicadashade}{RGB}{235,241,246}
\newcolumntype{B}{>{\columncolor{publicadashade}\bfseries}c}

\definecolor{shadegray}{gray}{0.90}
\newcolumntype{S}{>{\columncolor{shadegray}}c}

\usepackage{mdframed}
\usepackage{kantlipsum}

\mdfdefinestyle{myenvs}{%
  hidealllines=true,%
  nobreak=true, 
  leftmargin=0pt,
  rightmargin=0pt,
  innerleftmargin=0pt,
  innerrightmargin=0pt,
}

\theoremstyle{plain}
\newmdtheoremenv[style=myenvs]{theorem}{Theorem}[section]
\newmdtheoremenv[style=myenvs]{proposition}[theorem]{Proposition}
\newmdtheoremenv[style=myenvs]{lemma}[theorem]{Lemma}
\newmdtheoremenv[style=myenvs]{example}[theorem]{Example}
\newmdtheoremenv[style=myenvs]{corollary}[theorem]{Corollary}
\theoremstyle{definition}
\newmdtheoremenv[style=myenvs]{definition}[theorem]{Definition}
\newmdtheoremenv[style=myenvs]{assumption}[theorem]{Assumption}

\theoremstyle{remark}
\newtheorem{remark}[theorem]{Remark}

\newcommand{\ind}{\mathds{1}}

\providecommand{\Var}{\operatorname{Var}}
\providecommand{\sign}{\operatorname{sign}}

\newcommand{\argmax}[1]{\underset{#1}{\arg\!\max}}
\newcommand{\argmin}[1]{\underset{#1}{\arg\!\min}}

\def \iid {\stackrel{\textnormal{i.i.d.}}{\sim}}

\usepackage{xspace}

\newcommand{\given}{{\,|\,}}
\newcommand{\biggiven}{\,\big{|}\,}
\newcommand{\Biggiven}{\,\Big{|}\,}

\def\##1\#{\begin{align}#1\end{align}}
\def\$#1\${\begin{align*}#1\end{align*}}

\definecolor{myblue}{rgb}{.8, .8, 1}
\definecolor{mathblue}{rgb}{0.2472, 0.24, 0.6} 
\definecolor{mathred}{rgb}{0.6, 0.24, 0.442893}
\definecolor{mathyellow}{rgb}{0.6, 0.547014, 0.24}
\definecolor{revorange}{rgb}{0.85, 0.45, 0.0}  
\definecolor{revlightblue}{rgb}{0.0, 0.45, 0.75}  
\definecolor{revgreen}{rgb}{0.0, 0.5, 0.0}  
\definecolor{revblue}{rgb}{0.0, 0.3, 0.7}  

\newcommand{\calA}{{\mathcal{A}}}
\newcommand{\calB}{{\mathcal{B}}}

\newcommand{\calF}{{\mathcal{F}}}
\newcommand{\calG}{{\mathcal{G}}}
\newcommand{\calH}{{\mathcal{H}}}
\newcommand{\calI}{{\mathcal{I}}}
\newcommand{\calJ}{{\mathcal{J}}}

\newcommand{\calN}{{\mathcal{N}}}

\newcommand{\calP}{{\mathcal{P}}}

\newcommand{\calR}{{\mathcal{R}}}
\newcommand{\calS}{{\mathcal{S}}}
\newcommand{\calT}{{\mathcal{T}}}

  \def\EE{\mathbb{E}}

  \def\PP{\mathbb{P}}
  
  \def\RR{\mathbb{R}}

\newcommand{\bfsym}[1]{\ensuremath{\boldsymbol{#1}}}

\def\btheta{\bfsym {\theta}} 
 
 \def\bSigma{\bfsym \Sigma}

\def\hat{\widehat}
\def\tilde{\widetilde}

\DeclareTextFontCommand{\texttt}{\ttfamily\upshape}

\newif\ifnarrowcol
\newcommand{\narrowcoldefs}{%
  \def\nbrk{\\&\quad}
  \def\nbrkk{\\&\qquad}
  \def\nbrkn{\\&}
  \def\nbrko{\nonumber\\&\quad}
  \def\ncsep##1{\\&\quad}
  \def\ncsepn##1{\\&}%
  \def\ncsepp##1{\\}%
}
\newcommand{\widecoldefs}{%
  \def\nbrk{}\def\nbrkk{}\def\nbrkn{}\def\nbrko{}%
  \def\ncsep##1{##1}\def\ncsepn##1{##1}\def\ncsepp##1{##1}%
}
\AtBeginDocument{%
  \ifdim\columnwidth<4in\relax \narrowcoltrue \else \narrowcolfalse \fi
  \ifnarrowcol \narrowcoldefs \else \widecoldefs \fi
}

\usepackage{xspace}
\newcommand{\adaplan}{\texttt{AdaPlan}\xspace}

\def\Lroll{L_k^{(\rm roll)}}
\def\hLroll{\hat{L}_k^{(\rm roll)}}

\title{
Adaptive sample splitting for large-scale testing of \\ composite hypotheses
}
\date{\today}
\author{%
  \normalsize
  Yu Gui\textsuperscript{1},
  Michal Engelman\textsuperscript{2,3},
  Pamela Herd\textsuperscript{4},
  Kamil Sicinski\textsuperscript{3},
  Dylan S. Small\textsuperscript{1},
  Zhimei Ren\textsuperscript{1}\thanks{Corresponding author: \texttt{zren@wharton.upenn.edu}}\\
  \small\textsuperscript{1}Department of Statistics and Data Science, The Wharton School, University of Pennsylvania\\
  \small\textsuperscript{2}Department of Sociology, University of Wisconsin--Madison\\
  \small\textsuperscript{3}Center for Demography of Health and Aging, University of Wisconsin--Madison\\
  \small\textsuperscript{4}Gerald R. Ford School of Public Policy, University of Michigan
}

\begin{document}

\maketitle

\begin{abstract}
We propose \adaplan, an adaptive sample splitting 
method for multiple testing of composite null hypotheses.
Sample splitting can improve power through screening and refinement of hypotheses, but
the optimal split ratio depends on the 
data-generating distribution and is generally unknown 
{\em a priori}.
Instead of fixing a split ratio, 
\adaplan adaptively expands the pilot 
sample until a stopping criterion is met.
We formulate the choice of stopping criterion 
as an optimal stopping problem, and 
construct an implementable stopping rule by plugging in
pilot-measurable estimates of the population quantities in 
the solution.
The procedure controls the family-wise error rate (FWER) at the target level and, 
under suitable separation conditions on the population effects,
achieves  power  
close to that of the optimal fixed split.
We illustrate this framework through outcome-wide analysis
in matched designs, composite Gaussian mean tests, 
and partial conjunction hypothesis tests, in which adaptive sample splitting closely tracks the optimal pilot size on simulated data.
The proposed procedure is applied to the Wisconsin Longitudinal Study (WLS), and we find that higher childhood socioeconomic status was associated with more favorable economic, cognitive, and health outcomes in adulthood, including higher household income, better scores on tests of reasoning and verbal fluency, and better self-rated health.

\end{abstract}

\addtocontents{toc}{\protect\setcounter{tocdepth}{0}}

\section{Introduction}
\label{sec:intro}
\subsection{A motivating example: childhood socioeconomic status and later-life outcomes}
Does growing up in a family with a low socioeconomic status (SES) have 
lasting effects on physical, mental, and cognitive health in later life, 
and if so, which outcomes are affected?
Prior literature~\citep{link1995social} argues that social conditions,
such as socioeconomic status, are 
fundamental causes of health inequalities because they influence a 
broad spectrum of disease outcomes through multiple, distinct pathways.
Social disadvantage increases exposure to hazardous environments and chronic stress
while limiting access to healthcare and other resources. 
The effect of childhood SES is not restricted to physical health, and it has been linked to a broad range of outcomes in adulthood, including adult socioeconomic attainment~\citep{sewell1969educational,duncan2010early}, cognitive function~\citep{luo2005impact,greenfield2019childhood}, psychological well-being~\citep{evans2016childhood,angelini2019childhood}, and personality~\citep{sutin2017parental}.
Many outcomes are therefore potentially of interest.
Studying multiple outcomes of interest simultaneously can provide
a broader picture of the effects of an exposure~\citep{vanderweele2017outcome,vanderweele2020outcomewide,chen2020religious}.

Longitudinal studies allow researchers to study these outcomes within the same cohort.
For example, the Wisconsin Longitudinal Study (WLS), which we analyze in Section~\ref{sec:wls}, has followed a cohort of high school graduates since 1957,
collecting data on a broad spectrum of outcomes over their life course~\citep{herd2014cohort}.
Using such data to understand the multifaceted effect of 
an exposure, however, presents several challenges.

First, it is often unclear in advance which hypotheses to test. 
The WLS contains over $27{,}000$ analysis variables, and determining what to focus on might benefit from exploring the data.  
Furthermore, underlying traits are often measured in several ways, some of which may be subject to measurement error.
Moreover, 
the direction of effect may be difficult to anticipate. 
For example, higher SES may reduce the risk of developing 
a disease while increasing the likelihood of receiving a diagnosis~\citep{smith2007nature}.
Exploring the data may help inform these choices, but standard tests are generally no longer valid when the hypotheses are chosen and tested on the same data~\citep{gelman2016statistical}.

Second, unmeasured confounding complicates inference in observational studies. 
Individuals growing up with different SES 
may also differ in other unobserved ways that affect their later-life outcomes.
We can adjust for measured differences through methods like matching and 
use sensitivity analysis to  
account for unmeasured confounding up to a given strength~\citep{rosenbaum2002observational}.
Then, even if childhood SES has no effect on an outcome, 
the null distribution of the test statistic may depend on the unknown confounding mechanism. 
Each null hypothesis is therefore composite, 
and a valid test must guard against 
the worst-case unmeasured confounding allowed by the sensitivity model.
Such a test 
can be overly conservative when the true underlying null distribution is far from the 
worst case. 

Composite nulls are frequently encountered in statistical testing, as they can arise whenever the direction of an effect is of interest. 
For a mean effect $\mu$, the hypotheses become composite if we test $\mu\le0$ against $\mu>0$, or $\mu\ge0$ against $\mu<0$, rather than the point null $\mu=0$ against $\mu\neq0$.
Such large-scale testing of composite nulls is also common in scientific discovery beyond multi-outcome observational studies. 
As another example, in replication analysis~\citep{benjamini2008screening}, 
researchers test, for each finding, the 
partial conjunction null that the effect is present 
in at most a prespecified fraction of studies.
Similarly, in causal mediation analysis~\citep{liu2022large},
researchers test, for each mediator, the union null that 
either the exposure-mediator effect or the mediator-outcome effect is zero. 
As multi-outcome observational studies, 
calibrating the test with respect to the worst-case null 
distribution can make it conservative, and in large-scale testing, 
when many null distributions are far away from their respective 
worst case, the resulting testing procedure 
can be overly conservative.
This calls for a principled statistical protocol for large-scale testing 
of composite nulls that enables flexible exploratory data analysis 
and high detection power.

\subsection{Sample splitting for large-scale testing}
Sample splitting offers a simple yet powerful approach that 
helps with both the formulation of hypotheses and the multiplicity 
in large-scale testing of composite nulls~\citep{cox1975note,heller2009split}.
The data are partitioned into 
a pilot sample and an independent confirmatory sample.
Researchers can freely explore the pilot to formulate hypotheses, 
refine their specification, and screen out non-promising hypotheses.
The confirmatory sample is then used for testing the selected hypotheses, 
with multiplicity adjustment required only for the retained ones.

Sample splitting reduces multiplicity, but at the cost of a reduced sample size for inference. 
In multiple testing with {\em point nulls}, 
the pilot p-value under the true null is uniform, so a lenient screening can keep many true nulls while a strict screening requires a large pilot to keep the true effects.
As a result, it is generally understood that  
sample splitting leads to power loss 
compared with full-sample inference~\citep{cox1975note,skol2006joint,roeder2009genome,tony2019covariate}.
In testing composite nulls, however, 
each pilot $p$-value is computed under the worst case, so it tends to be close to one for a true null that is far from the worst case.
Hence, even a lenient screening with a small pilot can remove many true nulls and may boost power when
screening out non-promising hypotheses sufficiently reduces the multiplicity correction
to offset the power loss from a reduced confirmatory sample size.
Such gains have been observed in sensitivity analyses of observational studies~\citep{heller2009split,bekerman2024planning}.
In addition, compared with methods without splitting, e.g., Bonferroni correction on the full sample, sample splitting also permits flexible exploratory data analysis,
allowing researchers to inspect the pilot data and make decisions accordingly.


While prior efforts have been made to develop 
powerful selection rules and confirmatory tests~\citep{cox1975note,rubin2006method,heller2009split,bekerman2024planning},
the central design choice---the fraction of 
data committed to the pilot stage---is often made heuristically.
For example, in~\citet{bekerman2024planning}, the authors adopt 
a 20--80 split based on numerical observations.
An even split is common in other uses of sample splitting, such as variable selection~\citep{wasserman2009high}, inference after model selection~\citep{rinaldo2019bootstrapping}, and tests that combine $p$-values from several random splits~\citep{meinshausen2009pvalues,diciccio2020exact}.
As~\citet{kuchibhotla2022post} point out in their review of post-selection inference, there is little guidance on how to choose the ratio.
The choice is difficult because the optimal fraction 
depends on unknown quantities of the data-generating process,
such as the number and strengths of true effects, 
the null distributions, 
and the dependence across test statistics;
a splitting ratio optimal under one distribution may 
be sub-optimal under another.
Without oracle knowledge, it may be tempting to 
choose among multiple sample splits after inspecting the 
confirmatory results, but this practice can invalidate inference 
unless the selection bias is accounted for.
These considerations motivate the following question:
\begin{tcolorbox}[colback=white]
    \emph{Can we choose the pilot sample size 
    adaptively from the data while preserving the validity of inference 
    and optimizing the power?}
\end{tcolorbox}

We address this question by introducing 
\emph{adaptive sample splitting}, a novel design
that adaptively expands the pilot sample and uses the accumulating pilot evidence 
to determine when to begin confirmatory testing.
Building on optimal stopping theory, we develop a stopping rule 
that preserves statistical validity and achieves 
discovery power close to the best fixed split under suitable separation conditions on the population effects.

\subsection{Motivation for adaptive sample splitting}
Suppose that we test $M$ hypotheses and want to control the {\em family-wise error rate (FWER)}, the probability of at least one false rejection, at level $\alpha \in (0,1)$.
A straightforward approach to achieve FWER control is the Bonferroni correction, which tests each hypothesis at level $\alpha/M$ on the full sample.
Concretely, for each null hypothesis $\calH_{0\ell}$, we compute a test statistic $T_{[I],\ell}$ from all samples $[I]=\{1,\dots,I\}$ and reject $\calH_{0\ell}$ when $T_{[I],\ell}$ exceeds the critical value of the level-$\alpha/M$ test.

As alluded to before, calibrating each test against the worst-case scenario under the null
can make it conservative when the true underlying distribution is not at the boundary.
For a true null hypothesis, 
the rejection probability may therefore 
be substantially lower than the nominal level $\alpha/M$.
The conservativeness can be propagated in multiple testing, 
when the procedure simultaneously 
guards against the worst-case scenario across all nulls.
As a result, the FWER can lie well below the target level $\alpha$,
leaving a substantial portion of the error budget unused. 

To see why sample splitting can help, consider $I=100$ samples of $M=100$ independent features.
Feature $\ell$ follows $\calN(\theta_\ell,1)$, and we test the null hypothesis $\theta_\ell\le 0$ against $\theta_\ell>0$ using the sample mean statistics.
Suppose that
\[ 
\theta_1 = \dots = \theta_{10} = 0.3 ~\text{ and }~ \theta_{11} = \dots = \theta_M = a,
\]
where $a\le 0$ is the null parameter to be specified. 
We consider two cases, with $a = 0$ and $a=-5$, respectively.
At level $\alpha =0.1$, full-sample Bonferroni rejects 
hypothesis $\ell$ when the full-sample 
test statistic
$T_{[I],\ell} \ge z_{1-0.1/100}/\sqrt{100}\approx 0.3090$, 
where we write $z_p = \Phi^{-1}(p)$, 
and it achieves $46.41\%$ 
power in both cases. For sample splitting, we use $10$ samples 
to filter hypotheses whose pilot p-values are below $0.75$,
and apply Bonferroni testing to the retained hypotheses 
on the remaining $90$ samples. When $a=0$, this approach 
achieves $41.18\%$ power, where the expected number of hypotheses 
retained is $77.0$ and the approximate confirmatory cutoff is $0.3175$.
When $a=-5$, however, sample splitting achieves $66.83\%$ power, 
where the expected number of hypotheses retained is $9.5$ and 
the approximate confirmatory cutoff is $0.2432$.

In the boundary case ($a=0$), screening 
only modestly reduces the multiplicity correction, but not enough to offset
the $10/9$ variance inflation due to the smaller confirmatory sample.
In the ``deep null'' case ($a=-5$), screening 
effectively removes almost all the null hypotheses, 
substantially reducing the multiplicity and improving the power.
The same contrast appears even when there is only one signal and the pilot selects a single feature, as in \citet[Section 3]{heller2009split}.
Suppose that $\theta_1=\theta>0$ and $\theta_2=\dots=\theta_M=a$, and that the feature with the largest mean in a pilot of $m$ samples is tested at level $\alpha$ on the remaining $I-m$ samples.
Full-sample Bonferroni has power $\Phi(\sqrt{I}\,\theta-z_{1-\alpha/M})$ for every $a$, whereas sample splitting has power $\PP(\text{Effect 1 is selected})\cdot\Phi(\sqrt{I-m}\,\theta-z_{1-\alpha})$.
When $a=0$, sample splitting is strictly less powerful than Bonferroni for every $m < I$.
As $a$ decreases, the selection probability approaches one, while the Bonferroni power remains the same.

In practice, however, 
the null means are unknown, so the optimal split generally cannot 
be determined a priori. A splitting ratio that works well under one 
null configuration may be substantially suboptimal under another.
This motivates adaptive sample splitting, 
where we sequentially increase the pilot sample size and use  
accumulating pilot information to determine the final split ratio.


\subsection{Our contributions}

We propose \adaplan, an adaptive sample splitting approach
for multiple testing of composite null hypotheses.  
Our procedure sequentially expands the pilot set to screen out unpromising 
hypotheses, and then tests the retained hypotheses using the remaining 
confirmatory sample at a data-driven stopping time.
We formulate the choice of split as an optimal stopping problem, with 
the conditional expectation of the number of discoveries as the reward,
and construct estimators for the population quantities 
in the solution to implement the stopping rule.
We establish finite-sample FWER control for the method 
and show that, 
under suitable separation conditions on the population effects,
its power 
is close to the best fixed split.

\begin{figure}[t]
    \centering
    \includegraphics[width=0.9\linewidth]{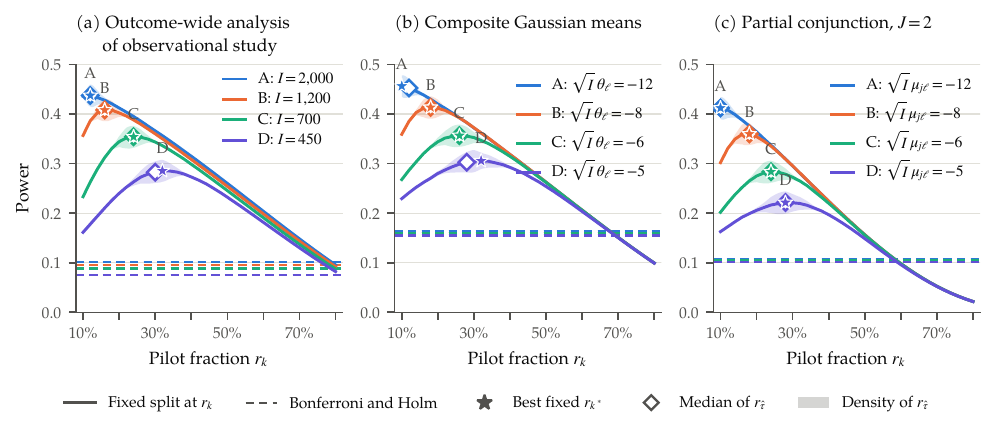}
    \caption{Power versus the pilot fraction.
    Solid curves show the discovery power of the fixed split at step $k$ with pilot fraction $r_k$.
    Stars mark the best fixed fraction; diamonds and shaded bands show the median and the density of the fraction at which Algorithm~\ref{alg:ads} stops.
    Horizontal dashed lines show the power of full-data Bonferroni and Holm on the same datasets, which nearly coincide.
    The results are averaged over $1000$ datasets per setting. Details of the simulations are provided in 
    Section~\ref{sec:simu}.}
    \label{fig:power-estimation-accuracy}
\end{figure}

We instantiate this framework in three settings:
outcome-wide analysis in observational studies, 
composite Gaussian mean testing, and partial conjunction testing.
As a preview, Figure~\ref{fig:power-estimation-accuracy} shows that 
adaptive sample splitting achieves power close to the best fixed splitting ratio
for each data-generating process.

We apply our approach to investigate the effect of early-life 
socioeconomic status (SES) on later-life health with the Wisconsin Longitudinal Study (WLS) dataset.
Across a broad panel of outcomes on various aspects of health, including physical, cognitive, and psychological health, our approach has identified strong evidence of 
association with adult socioeconomic attainment, later-life cognition, openness to experience, and self-rated health.
We also demonstrate the effectiveness of our approach in other real datasets and 
see advantages when compared with both the Bonferroni baseline and 
fixed sample splitting ratio methods.

\begin{figure}[t]
    \centering
    \includegraphics[width=0.9\linewidth]{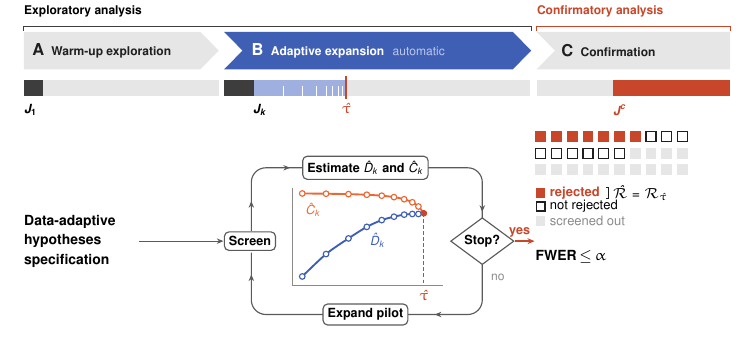}
    \caption{Illustration of our method \adaplan: adaptive sample splitting for multiple-outcome hypothesis testing.}
    \label{fig:intro-fig}
\end{figure}

Notably, our statistical validity results do not put any restrictions 
on how the pilot sample is used, so researchers may use it to perform 
exploratory data analysis to improve the design of the subsequent confirmatory test~\citep{tukey1977exploratory,heller2009split,roy2026exploration}.
This exploratory-confirmatory workflow (Figure~\ref{fig:intro-fig}) is also demonstrated in the WLS application.

\subsection{Related work}
Choosing the sample split ratio has been an active problem in both observational studies and clinical trials.
The first line of research computes the power of each candidate split under a parametric model for a particular test statistic: a normal mean in \citet{cox1975note}, and Gaussian or chi-squared statistics in two-stage designs for genetic association studies~\citep{satagopan2002two,skol2006joint,kraft2006efficient}.
These calculations take the number and the strengths of the true effects as given.
\citet{zehetmayer2015sample} estimate these quantities from an interim sample, but only to determine how many new observations to collect, with approximate control over the false discovery rate (FDR).
Many existing procedures fix the split before the analysis: \citet{anderson2017split} recommend rules of thumb derived from simulations, and \citet{yin2026optimal} maximize power on semi-synthetic data with assumed treatment effects.
In both cases, the split is derived from assumed effect sizes rather than from estimates from data.

Another line of research establishes optimality, but for a different objective or under a known model.
\citet{joseph2022optimal} derives the optimal training-to-testing ratio for linear regression, targeting prediction error.
Closely related to our work,~\citet{guo2026pradas} 
studies FDR-controlled feature selection with {\em mirror statistics},
in which they also formulate the choice of 
sample splitting ratio as an optimal stopping problem. 
They determine a stopping time for each feature (hypothesis) 
by maximizing the expectation of a prespecified function of its mirror statistic. 
Although motivated by discovery power, 
their optimality is with respect to the chosen reward function 
under the assumed parametric model and prior,  
and does not directly imply optimality 
of the resulting selection procedure's power at a given FDR level.
In contrast, \adaplan focuses on multiple testing with composite nulls and 
adaptively determines a common split across hypotheses, with the explicit
objective of maximizing the expected number of discoveries.
It requires no parametric model, 
applies to a broad family of tests based on $M$- and $U$-statistics, 
and enjoys finite-sample FWER control. Moreover, we explicitly 
characterize the gap between \adaplan's power and that of the best split 
in terms of approximation and estimation errors (Theorem~\ref{thm:oracle}).




\section{Problem setup}
\label{sec:setup}
Consider testing $M$ null hypotheses $\{\calH_{0\ell}:\; \ell \in [M]\}$ 
and let $\calS_0 = \{\ell \in [M]:\;\calH_{0\ell} \text{ is true}\}$
denote the set of all true null indices, 
where $[M]:= \{1,\dots,M\}$.
Our goal is to construct a rejection set $\hat \calR \subseteq [M]$ that estimates
the set of non-null indices $[M]\backslash \calS_0$. To limit false rejections, 
we require $\hat \calR$ to control the {\em family-wise error rate (FWER)} 
at a prescribed level $\alpha \in (0,1)$:
\begin{align*}
    \text{FWER}:=\PP\big(|\hat \calR \cap \calS_0| \ge 1 \big) \le \alpha.
\end{align*}
Subject to this constraint, we aim to maximize the expected number of rejections 
$\EE[|\hat \calR|]$.


Suppose $I$ samples are available. For each hypothesis $\ell \in [M]$, 
let $Y_{i\ell}$ denote the test statistic contributed by sample $i\in[I]$ 
for testing $\calH_{0\ell}$. We assume the following throughout.
\begin{assumption}\label{assumption:iid}
The vectors $\mathbf{Y}_i = (Y_{i1},\dots,Y_{iM})$, 
$i\in [I]$, are mutually independent.
\end{assumption}
We note that dependence among the coordinates within each vector is however unrestricted.
For any sample subset $\calJ \subseteq [I]$, we combine the corresponding 
sample-level statistics into an aggregate test statistic via a function $\calT_{\calJ,\ell}$:
\begin{align}
T_{\calJ,\ell}
= \mathcal{T}_{\calJ,\ell}\left(\{Y_{i\ell}\}_{i \in \calJ}\right).
\end{align}
We provide several examples that fall within our framework.


\paragraph{Observational studies with multiple outcomes}
Our main motivating example is an observational study of the effects of a treatment on $M$ outcomes.
Compared with single-outcome studies, such a study leaves less room for investigator bias and is more likely to report null effects~\citep{vanderweele2020outcomewide}.
In this paper, we consider a matched design as a working example, but the proposed adaptive sample splitting procedure is not restricted to matched settings.
To be concrete, suppose there are $I$ matched pairs, each consisting of one treated unit and one control unit.
For unit $j\in\{1,2\}$ in pair $i \in [I]$, let $Z_{ij} \in \{0,1\}$ be the 
treatment indicator, with $1$ indicating treatment and $0$ indicating control. 
Let $t_{ij\ell}$ and $c_{ij\ell}$ denote the potential outcomes under
treatment and control, respectively, for $\ell \in[M]$. The observed outcome is 
$R_{ij\ell} = Z_{ij}\cdot t_{ij\ell} + (1-Z_{ij}) \cdot c_{ij\ell}$. 
For each $\ell \in [M]$, we test Fisher's sharp 
null of no treatment effect:
\begin{align}\label{eq:sharp-null}
\calH_{0\ell}: \quad t_{ij\ell} = c_{ij\ell}, \quad \text{for all } i \in [I],\;\; j = 1,2.
\end{align} 
The corresponding per-pair test statistic is the treated-minus-control difference, 
\begin{align}
Y_{i\ell}=(R_{i1\ell}-R_{i2\ell})\,(Z_{i1}-Z_{i2}),
\label{eq:Yil}
\end{align}
which can be aggregated over any subset $\mathcal{J} \subseteq [I]$ 
to form $T_{\mathcal{J},\ell}$.
Although the sharp null in~\eqref{eq:sharp-null} fully specifies the  individual treatment effects, 
it does not specify the treatment assignment probabilities, which may depend on unmeasured confounders.
We bound this dependence with the $\Gamma$-sensitivity model~\citep{rosenbaum1987sensitivity}: for a given $\Gamma\ge1$,
\begin{align}\label{eq:sensitivity-model}
\frac{1}{1+\Gamma}\le\PP\left(Z_{i1}=1\mid \mathbf{W} \right)\le\frac{\Gamma}{1+\Gamma},\qquad i\in[I],
\end{align}
where $\mathbf{W} = (W_1, \cdots, W_I)$ and each $W_i$ collects the pre-treatment covariates and the potential outcomes of the two units in pair $i$.
The sensitivity parameter $\Gamma$ is the maximum ratio by which the odds of receiving treatment can differ, because of unmeasured confounders, between two units with the same measured confounders.
As a result, each $\calH_{0\ell}$ corresponds to a family of null distributions 
indexed by the unknown treatment assignment probabilities in the range of $[(1+\Gamma)^{-1}, \Gamma (1+\Gamma)^{-1}]$.
This leads to a multiple testing problem with composite nulls, for which 
validity must hold uniformly over all the null distributions 
permitted by the sensitivity model.


\paragraph{Composite Gaussian mean testing}
In studies involving multiple features, a common objective is to identify 
those whose means exceed a prescribed reference level.
After centering the observations at the reference levels, 
suppose we observe $I$ independent Gaussian vectors 
\$ 
\mathbf{Y}_i = (Y_{i1},\dots,Y_{iM}) \sim 
\mathcal{N}(\boldsymbol{\theta}, \Sigma), \quad i \in [I],
\$
where $\boldsymbol{\theta} \in \RR^M$ is the population mean and 
$\Sigma \in \RR^{M\times M}$ is the population covariance matrix.
For each coordinate $\ell \in [M]$, we 
test 
\begin{align}
\label{eq:gaussian-mean}
\calH_{0\ell}:\theta_\ell\leq 0 \text{ versus } \calH_{1\ell}:\theta_\ell>0.
\end{align}
Each null is composite because it allows the re-centered mean to take any non-positive value,
and a test must be valid over all the possible distributions under the null.
A related problem is to find which effects are nonzero and in which direction.
For each $\ell\in[M]$, we then test both
\begin{align*}
\theta_\ell\le0 \text{ versus } \theta_\ell>0
\quad\text{ and }\quad
\theta_\ell\ge0 \text{ versus } \theta_\ell<0,
\end{align*}
which gives $2M$ composite nulls.
If $\theta_\ell\neq0$, exactly one of the two nulls is true, and its parameter lies in the interior of the null region.

\paragraph{Partial conjunction testing}
Partial conjunction analysis is a tool for assessing the replicability of 
scientific findings~\citep{benjamini2008screening} or 
for causal mediation analysis~\citep{liu2022large}. 
Consider $M$ hypotheses, each evaluated in $J$ environments.
 Let $r_\ell \in \{0,1\dots,J\}$ denote the number of environments in which the $\ell$-th hypothesis 
is {\em non-null}. 
For a threshold $r \in \{2,\dots,J\}$, we test 
the partial conjunction hypothesis (PCH) for outcome $\ell \in [M]$  
\$ 
\calH^{r/J}_{0\ell}: r_\ell < r. 
\$
Rejecting $\calH_{0\ell}^{r/J}$ provides evidence that the $\ell$-th hypothesis is 
non-null in at least $r$ environments \citep{wang2022detecting,liang2025powerful}.
Here, each PCH is composite, because it allows multiple configurations of null
and non-null effects across the environments, with the set of admissible null configurations 
expanding with $r$.
For a concrete instantiation, suppose there are $I$ independent samples in each environment 
and let $X_{ij\ell}$ denote the observation obtained from the $i$-th sample in the $j$-th environment 
for outcome $\ell$. We can then take $Y_{i\ell} = (X_{i1\ell},\dots,X_{iJ\ell})$ 
and aggregate these observations over any subset $\mathcal{J} \subseteq [I]$.



We use these three examples as the running examples throughout the paper, 
noting that our framework applies more broadly. 
For the test statistics, we focus on the following two general classes of aggregation functions.
\begin{enumerate}
    \item $M$-statistic.
    For any $\calJ\subseteq[I]$, define 
    \begin{align}
    & T_{\calJ,\ell}
    =\frac{1}{|\calJ|}\sum_{i\in\calJ}\xi_{i\ell}, \quad
    \text{ where }
    \xi_{i\ell}= g(Y_{i\ell}).
    \label{eq:Mstat}
    \end{align}
    for some function $g$ depending on the choice of test.
    \item $U$-statistic. 
    For any $\calJ \subseteq [I]$ with $|\calJ| \ge m$, 
    define the degree-$m$ $U$-statistic:
    \begin{align}
    T_{\calJ,\ell} = \binom{|\calJ|}{m}^{-1}\sum_{\substack{S\subseteq \calJ\\|S|=m}}
    h_\ell(Y_{S,\ell}),
    \end{align}
    where $Y_{S,\ell} = (Y_{i\ell})_{i\in S}$ and 
    $h_\ell$ is a symmetric kernel with $m$ arguments.
    
\end{enumerate}
The two classes of statistics cover a wide range of commonly used test statistics; see \cite{hoeffding1948class,huber1964robust,stephenson1981general,vandervaart1998asymptotic}. 
For example, in matched observational studies, the signed paired difference~\citep{rosenbaum2007sensitivity} is an $M$-statistic, and Wilcoxon's signed-rank statistic is a $U$-statistic.

\section{Methodology}
\label{sec:method}
\subsection{Baseline: fixed sample splitting}\label{sec:fixed-split}
To set the stage, we first describe sample splitting with a fixed ratio.
We divide the $I$ samples into a pilot set $\calJ\subset[I]$ and the complementary confirmatory set $\calJ^c=[I]\setminus\calJ$, with splitting ratio $|\calJ|/I$.
We may use the pilot set to select a subset of promising hypotheses
\begin{align}\label{eq:screen}
\calS_{\calJ} = \big\{\ell \in [M]: T_{\calJ,\ell} \in \tilde \calI_{\calJ,\ell}\big\}, 
\end{align}
where $\tilde \calI_{\calJ,\ell}$ is a screening region that may, in general, be a finite union of intervals. 
For ease of exposition, we consider one-sided testing throughout and write $\tilde \calI_{\calJ,\ell} = [\tilde{\tau}_{\calJ,\ell}, +\infty)$, where $\tilde \tau_{\calJ,\ell}$ may be defined by critical values of a screening test.
For example, in the one-sided Gaussian mean testing problem, we can retain hypothesis $\ell\in[M]$ whenever $\frac{1}{|\calJ|}\sum_{i\in\calJ}Y_{i\ell} \ge \sqrt{\Sigma_{\ell \ell}/|\calJ|}\, z_{0.9}$, where $z_{0.9}$ is the $90$-th percentile of the standard normal distribution.
We will discuss further choices of screening thresholds in Section~\ref{sec:screening}.

We then use the confirmatory set to test the retained hypotheses in $\calS_{\calJ}$ and obtain the rejection set
\begin{align*}
\calR_{\calJ} = \big\{\ell \in \calS_{\calJ}: T_{\calJ^c,\ell} \in \calI^\star_{\calJ,\ell}\big\}, 
\end{align*}
where $\calI_{\calJ,\ell}^\star = [\tau_{\calJ,\ell}^\star,\infty)$ is the rejection region used in the confirmatory test. 

As discussed earlier, choosing the splitting ratio $|\calJ|/I$ presents a tradeoff, with a larger pilot sample improving screening but leaving fewer samples for the confirmatory test. 
The best ratio depends on the unknown data-generating distribution (see Figure~\ref{fig:power-estimation-accuracy} for example), so it is not clear in advance which one to use.
We therefore aim to design a data-adaptive strategy whose expected number of discoveries approaches that of the best fixed ratio.

\subsection{Our method: adaptive sample splitting}\label{sec:adaptive}
Instead of fixing the pilot sample in advance, our adaptive sample splitting approach  
sequentially expands it until a stopping criterion is met, then 
proceeds to confirmatory testing.
Consider a grid of $K=K_I$ candidate pilot set sizes
\$
\calG_I=\{m_1<\cdots<m_{K_I}\}.
\$
For each $k\in[K]$, define the pilot set $\calJ_k=[m_k]$, the ratio $r_k=m_k/I$ and the confirmatory sample size $n_k=I-m_k$, and assume $\min\{r_1,1-r_K\}\ge\eta$ for a fixed $\eta\in(0,1/2)$ with $\lfloor\eta I\rfloor\ge2$.
We replace the subscript $\calJ_k$ by $k$ in the notation of Section~\ref{sec:fixed-split}, so that $\calS_k$ and $\calR_k$ are the screened set and the rejection set of the split at $m_k$, with thresholds $\tilde\tau_{k,\ell}$ and $\tau^\star_{k,\ell}$ and rejection region $\calI^\star_{k,\ell}$.
Let $R_k = |\calR_k|$ denote the number 
of discoveries obtained with the $k$-th split.
Then, with a sequentially expanded pilot, the goal is to find the
index corresponding to the optimal fixed split ratio:
\begin{align}\label{eq:optimal-ratio}
k^* \in \argmax{k\in [K]}~\EE[R_k].
\end{align}
At step $k$, the procedure has seen the pilot data, and we collect this information in
\begin{align}
\calF_k=\sigma\Big(\{Y_{i\ell}\}_{i\in\calJ_k,\,\ell\in[M]},\ \zeta\Big),
\qquad k\in[K],
\label{eq:Fk}
\end{align}
where $\zeta$ encodes auxiliary randomness independent of the data.
Since the pilots are nested, $\calF_1\subseteq\cdots\subseteq\calF_K$.

At each step, we decide whether to expand the pilot or to stop and run the confirmatory test using the information in $\calF_k$.
Our goal is a stopping rule that maximizes the expected number of discoveries.
Formally, let $\calT$ be the set of $[K]$-valued stopping times with respect to $(\calF_k)_{k\in[K]}$, that is, rules whose decision to stop at step $k$ depends only on $\calF_k$.
We look for $\tau^*\in\calT$ with
\begin{align}\label{eq:optimal-stop}
\EE[R_{\tau^*}]=\sup_{\tau\in\calT}\EE[R_\tau].
\end{align}
Since every fixed split is a constant stopping time, it is one of the rules in $\calT$.
The best stopping rule, which can depend on data, therefore makes at least as many discoveries in expectation as the best fixed split.
In particular, 
\$
\EE[R_{\tau^*}]\ge\EE[R_{k^*}] = \max_{k\in [K]}~\EE[R_k].
\$
Next, for each $k\in[K]$, if we stop at step $k$, 
the expected number of discoveries given the pilot is
\begin{align}
&D_k=\EE[R_k\given\calF_k]=\sum_{\ell\in\calS_k}p_{k,\ell},
\ncsep{\quad}\text{where }
p_{k,\ell}=\PP\big(T_{\calJ_k^c,\ell}\in\calI^\star_{k,\ell}\given\calF_k\big)
\label{eq:Dk}
\end{align}
is the conditional probability of rejecting
hypothesis $\ell$.
For every $\tau\in\calT$, the tower property gives $\EE[R_\tau]=\EE[D_\tau]$, so the objective in~\eqref{eq:optimal-stop} 
defines an {\em optimal stopping} problem~\citep{chowgreat} with  
reward process $\{D_k\}_{k\in[K]}$. When 
the data-generating distribution is known, it can be solved by 
computing the {\em Snell envelope}~\citep{snell1952applications},
$\{V_k\}_{k\in[K]}$, defined by the backward recursion: 
\begin{align}
&V_K = D_K, \qquad
V_k = \max\big\{D_k, C_k\big\}, \ncsepn{\quad} \text{ where } C_k := \EE[V_{k+1} \given \calF_k],
\text{ for }k = K-1,\dots,1.
\label{eq:snell}
\end{align}
We call $C_k$ the \emph{continuation} value, which is the expected number of discoveries if we expand the pilot and keep deciding optimally.
The optimal rule stops at the first step where stopping is at least as good as continuing:
\begin{align}\label{eq:stop-rule}
\tau^* = \inf\Big\{
\big\{k\in[K-1]: D_k \ge C_k\big\} \cup \{K\}\Big\}.
\end{align}
The optimality of $\tau^*$ is formalized in Theorem~\ref{thm:snell}.
Its proof follows from standard results of optimal stopping, and 
is included in Appendix~\ref{app:proof-snell} for completeness.
\begin{theorem}[Optimal stopping]
\label{thm:snell}
For every $k\in[K]$, $V_k=\operatorname*{ess\,sup}_{\tau\in\calT,\,\tau\ge k}\EE[D_\tau\given\calF_k]$.
Moreover,
\begin{align*}
\EE[R_{\tau^*}]=\EE[V_1]=\sup_{\tau\in\calT}\EE[R_\tau]\ \ge\ \max_{k\in[K]}\EE[R_k].
\end{align*}
\end{theorem}
We note that Theorem~\ref{thm:snell} holds for any data-generating distribution.
In practice, the data-generating distribution is unknown, and so are $D_k$ and $C_k$.
We therefore construct $\calF_k$-measurable estimates $\hat D_k$ and $\hat C_k$ 
(to be detailed in Section~\ref{sec:estimation}) and plug them 
into~\eqref{eq:stop-rule}, which gives the working stopping time
\begin{align}\label{eq:stop-hat}
\hat\tau=\inf\Big\{\big\{k\in[K-1]:\hat D_k\ge\hat C_k\big\}\cup\{K\}\Big\}.
\end{align}
With the working stopping rule, the final rejection set is given by 
\begin{align}\label{eq:final}
\calR_{\hat \tau} = \{\ell \in \calS_{\hat \tau}: T_{\calJ_{\hat \tau}^c,\ell} \in \calI^\star_{\hat \tau,\ell}\}.
\end{align}
Before discussing the estimation of $C_k$ and $D_k$, we show 
that our method enjoys finite-sample FWER control in the following proposition. 
\begin{proposition}[FWER control]
\label{prop:fwer}
Fix $\alpha \in (0,1)$. If $\hat C_k$ and $\hat D_k$ are both $\calF_k$-measurable and that  
\begin{align*}
&\PP\big(\exists~ \ell \in \calS_k\cap \calS_0 \text{ s.t. }
T_{\calJ_k^c,\ell} \in \calI_{k,\ell}^\star \mid \calF_k\big) \le \alpha,
\nbrk\text{ almost surely }\forall k \in [K],
\end{align*}
then the final rejection set $\calR_{\hat \tau}$ in~\eqref{eq:final} satisfies
\begin{align*}
\PP\big(\,|\calR_{\hat \tau} \cap \calS_0| \geq 1 \mid \calF_{\hat \tau}\,\big) \le \alpha,
\text{ almost surely.}
\end{align*}
As a consequence, it
controls the family-wise error rate at level $\alpha$.
\end{proposition}
The proof of Proposition~\ref{prop:fwer} is provided in Appendix~\ref{app:proof-fwer}.
The result holds for every stopping rule that uses only the pilot and auxiliary randomness, 
so validity does not depend on how $\hat D_k$ and $\hat C_k$ are computed.
Their estimation accuracy, however, does affect the power, as we discuss next.

\subsection{Estimating the reward and the continuation value}
\label{sec:estimation}

In Section~\ref{sec:adaptive}, we have reduced the choice of split to estimating 
the reward $D_k$ and continuation value $C_k$ from the pilot.
To construct their estimators, we resort to Gaussian approximation, which 
will be formalized shortly under mild regularity conditions:
\$
T_{\calJ_k,\ell} \stackrel{d}{\approx} \calN\Big(\mu_\ell, \frac{\sigma_{\ell}^2}{m_k}\Big), \quad
T_{\calJ_k^c,\ell} \stackrel{d}{\approx} \calN\Big(\mu_\ell, \frac{\sigma_\ell^2}{n_k}\Big),
\$
for some common mean parameter $\mu_\ell$ and standard deviation parameter $\sigma_\ell>0$.
At step $k$, for a retained hypothesis $\ell$
with $\mu_\ell = u$, we approximate its confirmatory rejection 
probability conditional on $\calF_k$ with
\begin{align}
\pi_{k,\ell}(u)
=1 -\Phi\!\left(
\frac{\sqrt{n_k}\,\big(\tau_{k,\ell}-u\big)}{\hat \sigma_{k,\ell}}
\right),
\label{eq:pi}
\end{align}
where $\hat \sigma_{k,\ell}$ and $\tau_{k,\ell}$ are
$\calF_k$-measurable estimates of $\sigma_\ell$ and $\tau_{k,\ell}^\star$,
respectively.
When either parameter is known, we simply use its true value.
We specify both quantities for each example in Section~\ref{sec:outcome}.


\begin{algorithm}[t]
\caption{Adaptive data splitting (AdaPlan)}
\label{alg:ads}
\begin{algorithmic}[1]
\Statex \textbf{Input:} Number of hypotheses $M$; size grid $\{m_k\}_{k\in[K]}$; level $\alpha$; number of simulated paths $N_{\rm mc}$.
\For{$k = 1,\dots, K$}
\State Compute the pilot means $x_{k,\ell}$ and scales $\hat\sigma_{k,\ell}$ for $\ell \in [M]$, and the screen $\calS_k$ by~\eqref{eq:screen}.
\State Fit the prior $\hat G_k$ by NPMLE~\eqref{eq:npmle}, and compute $\hat D_k$ via the posterior by~\eqref{eq:reward-hat}.
\State \textbf{if} $k=K$ \textbf{then} set $\hat\tau=K$ and \textbf{break}.
\State Simulate $N_{\rm mc}$ paths of the pilot from~\eqref{eq:future-pilot}, and compute $\hat C_k=\hat C^{(k)}_k$ by~\eqref{eq:snell-hat}.
\State \textbf{if} $\hat D_k\ge\hat C_k$ \textbf{then} set $\hat\tau=k$ and \textbf{break}.
\EndFor
\State Test the hypotheses in $\calS_{\hat\tau}$ on $\calJ^c_{\hat\tau}$, and compute $\hat\calR = \calR_{\hat \tau}$ by~\eqref{eq:final}.
\Statex \textbf{Output:} $\hat\calR = \calR_{\hat \tau}$.
\end{algorithmic}
\end{algorithm}

\subsubsection{Estimating the reward \texorpdfstring{$D_k$}{Dk}}
Under the aforementioned Gaussian approximation,  
$D_k$ can be approximated by $\sum_{\ell \in \calS_k} \pi_{k,\ell}(\mu_\ell)$.
Estimating each $\mu_\ell$ accurately from the pilot data can be challenging.
However, since our target is the expected number of discoveries,
we may improve estimation by pooling information across hypotheses. To this end,
we introduce a shared prior distribution $G$ on $\mu_\ell$ and estimate $D_k$
by summing the posterior expectation of $\pi_{k,\ell}(\mu_{\ell})$.


Concretely, let $x_{k,\ell}=T_{\calJ_k,\ell}$ denote the pilot statistic 
and $s_{k,\ell}=\hat\sigma_{k,\ell}/\sqrt{m_k}$ denote its estimated standard error. 
Treating $s_{k,\ell}$ as fixed, we consider the working model
\begin{align}
&\mu_1,\dots,\mu_M\ \iid\ G,
\ncsepn{\qquad}
x_{k,\ell}\given\mu_\ell\ \stackrel{\rm ind.}{\sim}\ \calN\big(\mu_\ell,s_{k,\ell}^2\big),~\forall \ell \in [M].
\label{eq:working}
\end{align}
Under this model, we further consider 
the posterior distribution of $\mu_\ell$ given $\calF_k$
\$
\Pi_{k,\ell}(du)\propto\phi_{s_{k,\ell}}(x_{k,\ell}-u)\,G(du),
\$ 
where $\phi_s$ is the probability density function of $\calN(0,s^2)$.
The conditional power in~\eqref{eq:Dk} can therefore be estimated by a posterior mean of the planning power:
\begin{align}
p_{k,\ell}
&=\EE\big[\PP(T_{\calJ_k^c,\ell}\in\calI^\star_{k,\ell}\given\calF_k,\mu_\ell)\biggiven\calF_k\big]
\nbrkn\approx\EE\big[\pi_{k,\ell}(\mu_\ell)\given\calF_k\big]
=\int\pi_{k,\ell}(u)\,\Pi_{k,\ell}(du).
\label{eq:posterior}
\end{align}
In this framework, prior information  
can be incorporated through $G$;
for example, a Gaussian prior permits closed-form calculations.
Our default implementation instead takes an empirical Bayes approach, 
using all $M$ pilot means---including those that fail the screen---to 
estimate $G$ via nonparametric maximum likelihood \citep{kiefer1956consistency,jiang2009general,soloff2025multivariate}:
\begin{align}
\hat G_k\in\argmax{G}\ \sum_{\ell=1}^M\log\int\phi_{s_{k,\ell}}(x_{k,\ell}-u)\,G(du),
\label{eq:npmle}
\end{align}
where the maximum is over all distributions on $\RR$.
Replacing $G$ by $\hat G_k$ gives the posteriors $\hat\Pi_{k,\ell}$ and the estimated reward
\begin{align}
\hat D_k=\sum_{\ell\in\calS_k}\int\pi_{k,\ell}(u)\,\hat\Pi_{k,\ell}(du).
\label{eq:reward-hat}
\end{align}

\begin{remark}[Working independence]
Our working model in~\eqref{eq:working} assumes 
independence across hypotheses. 
We note that this is a working assumption used to 
simplify the construction of the reward and continuation-value estimates,
and that our framework permits dependence across hypotheses
by jointly modeling $(x_{k,1},\dots,x_{k,M})$.
Violation of this working assumption may only affect estimation accuracy and power, 
while the FWER guarantee in Proposition~\ref{prop:fwer} remains intact.
\end{remark}

\subsubsection{Estimating the continuation value \texorpdfstring{$C_k$}{Ck}}
We now proceed to estimate the continuation value $C_k=\EE[V_{k+1}\given\calF_k]$.
Under the working model~\eqref{eq:working}, we have for any $j>k$:
\begin{align}
&x_{j,\ell}=\frac{m_{j-1}x_{j-1,\ell}+(m_j-m_{j-1})\,b_{j,\ell}}{m_j},
\ncsepn{\qquad}
b_{j,\ell}\given\mu_\ell\ \stackrel{\rm ind}{\sim}\ \calN\Big(\mu_\ell,\frac{\hat\sigma_{k,\ell}^2}{m_j-m_{j-1}}\Big),
\ncsep{\qquad} j=k+1,\dots,K.
\label{eq:future-pilot}
\end{align}
We write $\hat\PP_k$ and $\hat\EE_k$ for probability and expectation under the distribution fitted at step $k$.
Given $\calF_k$, this distribution draws $\mu_\ell\sim\hat\Pi_{k,\ell}$ independently across $\ell$, and then the later blocks from~\eqref{eq:future-pilot}.
Along each realized path of~\eqref{eq:future-pilot}, the future screens $\calS_j$ 
are obtained from~\eqref{eq:screen}, and the future rewards $\hat D^{(k)}_j$ are calculated from~\eqref{eq:reward-hat} with the prior kept at $\hat G_k$.
Particularly, at the current step, $\hat D^{(k)}_k=\hat D_k$.
Running the recursion~\eqref{eq:snell} on these rewards gives
\begin{align}
&\hat V^{(k)}_K=\hat D^{(k)}_K,\qquad
\hat V^{(k)}_j=\max\big\{\hat D^{(k)}_j,\hat C^{(k)}_j\big\},
\ncsepn{\quad}\text{where }\hat C^{(k)}_j=\hat\EE_k\big[\hat V^{(k)}_{j+1}\given\calF_j\big],
\ncsep{\quad}j=K-1,\dots,k.
\label{eq:snell-hat}
\end{align}
We set $\hat C_k = \hat C^{(k)}_k$,
so that $\hat D_k$ and $\hat C_k$ are the reward and the continuation value of the same fitted model.

In practice, the conditional expectations in~\eqref{eq:snell-hat} have no closed form, because the later screens and Bonferroni levels depend on all hypotheses jointly. 
One practical choice is to approximate them by simulating paths from~\eqref{eq:future-pilot} and, going backward in $j$, regressing the value at step $j+1$ on the state of the pilot at step $j$ \citep{longstaff2001valuing}.

\paragraph{Lower bounds on the continuation value}
Solving the recursion~\eqref{eq:snell-hat}  repeatedly at each step 
can be computationally expensive when $M$ is large.
To reduce the cost, we consider two lower bounds on the 
continuation value that avoid the full recursion.
For $k<K$, define  
\begin{equation}
\begin{aligned}
\text{\ifnarrowcol\scriptsize\fi(look-ahead value)} \ifnarrowcol\;\else\qquad\fi &L_k=\max_{j>k}~\EE[D_j\given\calF_k],\\
\text{\ifnarrowcol\scriptsize\fi(rollout value)} \ifnarrowcol\;\else\qquad\fi &\Lroll=\EE\big[\max\{D_{k+1},L_{k+1}\}\biggiven\calF_k\big],
\label{eq:lookahead}
\end{aligned}
\end{equation}
with $L_K=-\infty$.
The look-ahead value $L_k$ is the expected number of discoveries 
if we commit at stage $k$ to the best remaining fixed split, 
and the rollout value $\Lroll$ observes one more block of the pilot before
deciding when to commit.
By Theorem~\ref{thm:snell}, $V_{k+1}\ge\max\{D_{k+1},L_{k+1}\}$.
Taking expectation conditional on $\calF_k $
and using the tower property gives
\begin{align}
C_k\ \ge\ \Lroll\ \ge\ L_k.
\label{eq:lookahead-order}
\end{align}
The same ordering holds for the corresponding estimates computed under 
a common fitted model, and 
replacing $\hat C_k$ in Algorithm~\ref{alg:ads} 
by one of $\{\hat L_k, \hLroll\}$ 
leads to a rule that stops no later than the original algorithm.
We describe the details for computing $\hat L_k$ and $\hLroll$ 
in Section~\ref{sec:computation} of the appendix.

\subsection{Power guarantees}
\label{sec:theory}
Recall that Theorem~\ref{thm:snell} establishes the optimality 
of stopping when $(C_k,D_k)$ is accessible.
We now develop the power guarantees for 
the working stopping rule which instead uses 
$(\hat C_k, \hat D_k$).
Note that, as a computational simplification, 
we may target $L_k$ or $\Lroll$ as an alternative to $C_k$. 
To unify the targets, we use $\Lambda_k$ to denote the quantity that $\hat C_k$ estimates.
We first have the following oracle inequality,
whose proof is provided in Appendix~\ref{app:oracle-thm}.

\begin{theorem}[Oracle inequality]
\label{thm:oracle}
Let $K\ge2$. For any $k < K$, suppose 
that $\hat D_k$ and $\hat C_k$ are bounded 
and $\calF_k$-measurable, and let $\Lambda \in \{C,L^{(\rm roll)}, L\}$.
Let $\hat\tau$ be the working rule~\eqref{eq:stop-hat} and 
$e_k=|\hat D_k-D_k|+|\hat C_k-\Lambda_k|$.
Then, for every data-generating distribution,
\begin{align}
\EE[R_{\hat\tau}]\ \ge\ \EE\big[\max\{D_1,\Lambda_1\}\big]-\EE\Bigg[\sum_{k=1}^{\hat\tau\wedge(K-1)}e_k\Bigg].
\label{eq:oracle}
\end{align}
Moreover, the first term on the right-hand side satisfies
\begin{align*}
&\EE\big[\max\{D_1,\Lambda_1\}\big]\ \ge\ \max_{k\in[K]}\EE[R_k]
\ncsepn{\quad}\text{and particularly, }\quad
\EE\big[\max\{D_1,C_1\}\big]=\sup_{\tau\in\calT}\EE[R_\tau].
\end{align*}
\end{theorem}
We can further decompose the error into two components, 
one arising from the Gaussian approximation and another from 
estimating the prior using the pilot.
Let $p^{\calN}_{k,\ell}$ denote the normal approximation 
to the conditional power $p_{k,\ell}$ in~\eqref{eq:Dk}, given by
\$ 
p_{k,\ell}^{\calN} = 1 - \Phi\Bigg(\frac{\sqrt{n_k}(\tau^{\calN}_{k,\ell} - \mu_\ell)}{\sigma_{\ell}}\Bigg),
\$
where $\tau_{k,\ell}^{\calN}$ is the Gaussian approximation to $\tau_{k,\ell}^\star$. 
We provide its explicit form in each example in Section~\ref{sec:outcome}.
Let $D^{\calN}_k=\sum_{\ell\in\calS_k}p^{\calN}_{k,\ell}$, and let $\Lambda^{\calN}_k$ be the target obtained from~\eqref{eq:snell} or~\eqref{eq:lookahead} by replacing the rewards 
$(D_k)_{k\in[K]}$ with $(D^{\calN}_k)_{k\in[K]}$, as appropriate.
Importantly, all conditional expectations are taken under the true data-generating 
distribution.
We define
\begin{align}
&\varepsilon_I=\EE\Bigg[\sum_{k=1}^{\hat\tau\wedge(K-1)}\big(|\hat D_k-D^{\calN}_k|+|\hat C_k-\Lambda^{\calN}_k|\big)\Bigg],
\ncsepn{\qquad}
\delta_I=2(K-1)\,\EE\Bigg[\max_{k\in[K]}\sum_{\ell\in\calS_k}\big|p_{k,\ell}-p^{\calN}_{k,\ell}\big|\Bigg].
\label{eq:eps-delta}
\end{align}
The estimation error $\varepsilon_I$ measures how well the estimates recover the reward and the target of the Gaussian approximation.
The approximation error $\delta_I$ measures how well a normal tail approximates the power of the confirmatory tests. Using these two quantities, we characterize the 
sub-optimality gap of our method in the following corollary and provide its proof 
in Section~\ref{app:oracle-cor}.
\begin{corollary}
\label{cor:two-errors}
Under the conditions of Theorem~\ref{thm:oracle},
\begin{align}
\EE[R_{\hat\tau}]\ &\ge\ \EE\big[\max\{D_1,\Lambda_1\}\big]-\varepsilon_I-\delta_I
\ncsepn{\ }\ge\ \max_{k\in[K]}\EE[R_k]-\varepsilon_I-\delta_I.
\label{eq:two-errors}
\end{align}
When the target is $C_k$, there is $\EE[R_{\hat\tau}]\ge\sup_{\tau\in\calT}\EE[R_\tau]-\varepsilon_I-\delta_I$.
\end{corollary}
The Gaussian approximation error $\delta_I=0$ for Gaussian statistics.
For $M$-statistics, which are averages of independent scores, the Berry--Esseen theorem applies under mild assumptions, yielding $\delta_I = O(n_K^{-1/2})$ \citep{berry1941accuracy}; for nondegenerate $U$-statistics with a bounded kernel, $\delta_I = O(n_K^{-1/2})$ holds with an adjusted constant \citep{callaert1978berry} (see details in Appendix~\ref{app:gaussian-approx}).
The estimation error $\varepsilon_I$ quantifies the discrepancy between the empirical Bayes estimates and the reward and target of the Gaussian approximation.
We explicitly characterize the benefit $\EE[R_{\hat \tau}] - \max_{k \in [K]}\EE[R_k]$ of the adaptive stopping rule in each example in Section~\ref{sec:outcome}, and show that this term can be strictly positive when the nulls are composite and separated from the composite rejection boundary.

\section{Instantiations}
\label{sec:outcome}
In this section, we demonstrate how the proposed method can be applied to three multiple testing problems with composite nulls:
(1) outcome-wide analysis in matched designs, 
(2) Gaussian mean testing, and (3) partial conjunction hypothesis testing. 
We also compare the expected number of rejections with that of the best fixed split in each case.
Throughout this section, we fix $M,K \geq 2$, 
$\alpha$ and $\alpha_{\rm screen}$,
assuming that $\alpha\le1/2$ and $\alpha/M\le\alpha_{\rm screen}\le1-\alpha/M$.
Suppose $m_k/I\to t_k$ with $0<t_1<\cdots<t_K<1$, and let $N_I=\min\{m_1,n_K\}$ denote the smallest pilot or confirmatory sample size.
Let $\hat G_k$ be a maximizer of~\eqref{eq:npmle}, and let $\hat \tau$, $\hat D_k$ and $\hat C_k$ be computed exactly under the fitted model.

\subsection{Outcome-wide analysis in matched designs}
\label{sec:matched-model}
Following the setup in Section~\ref{sec:setup}, 
we use $W_i$ to collect the pre-treatment covariates 
and potential outcomes 
$(t_{ij\ell},c_{ij\ell})$, $j = 1,2$, $\ell \in [M]$,
for pair $i\in[I]$.
We start with the binary treatment.
Under the $\Gamma$-sensitivity model~\citep{rosenbaum1987sensitivity}, 
for a given $\Gamma\ge 1$,  
treatment assignments are independent across pairs 
conditional on $\mathbf{W} = (W_1,\dots,W_I)$ 
and satisfy
\begin{align}\label{eq:matched-assignment}
&Z_{i1}\mid  \mathbf{W}
\sim\operatorname{Bernoulli}\{\pi(W_i)\},
\ifnarrowcol\quad\else\qquad\fi Z_{i2}=1-Z_{i1},
\ncsepn{\qquad}
\frac{1}{1+\Gamma}\le\pi(W_i)\le\frac{\Gamma}{1+\Gamma}.
\end{align}
The observed outcomes and treated-minus-control differences are defined by
\begin{align}
&R_{ij\ell} =Z_{ij}t_{ij\ell}+(1-Z_{ij})c_{ij\ell}, \ncsepn{\qquad} Y_{i\ell}=(Z_{i1}-Z_{i2})(R_{i1\ell}-R_{i2\ell}).
\end{align}
For each outcome, we test the sharp null
\[
\mathcal H_{0\ell}:\quad t_{ij\ell}=c_{ij\ell}\quad\text{for every }i\in[I],\ j=1,2.
\]
Although the null specifies that all the treatment effects 
are zero, 
the treatment assignment probabilities remain unknown under the null. 
The sharp null therefore corresponds to 
a family of distributions, and the validity 
of a test must hold for every distribution permitted 
by~\eqref{eq:matched-assignment}.

We now proceed to introduce the test statistics, 
screening rules, and the specialized power guarantees.
For the ease of presentation, we 
consider Gaussian-calibrated tests  together 
with p-value-based screening in the main text.
We present parallel results
for exact tests and other screening methods in Appendix~\ref{app:matched-exact} and Appendix~\ref{app:matched-sensval}.
\paragraph{The scope of conditioning}
For sensitivity analysis under Fisher's sharp null, 
we condition on the realized covariates and potential outcomes \(\mathbf W\), 
so that randomness arises solely from treatment assignments. 
We note that for power analysis, 
we adopt a superpopulation perspective 
in which the matched pairs are random, 
and expectations are taken over both the sampling of matched pairs and treatment assignments.
In particular, Assumptions~\ref{assumption:iid} 
and~\ref{assump:lower-sigma} concern 
the marginal distribution of the paired differences.

\subsubsection{Test statistics and confirmatory thresholds}
\label{sec:matched-tests}
We consider the upper-tailed versions of the {\em Huber}
and the {\em signed-rank} test for detecting positive effects. 
To test for negative effects, one can simply replace $Y_{i\ell}$ by $-Y_{i\ell}$.
For convenience, define
\[
\kappa_\Gamma=\frac{\Gamma}{1+\Gamma}, \qquad
b_\Gamma=2\kappa_\Gamma-1,\qquad
v_\Gamma=4\kappa_\Gamma(1-\kappa_\Gamma),
\]
and let $z_p=\Phi^{-1}(p)$.
At step $k$, set $u_k = \alpha/(|\calS_k| \vee 1)$.
If we stop at this step, we test each hypothesis 
in $\calS_k$---if nonempty---at 
the Bonferroni-adjusted level $u_k$ on the $n_k = I - m_k$ pairs.

\paragraph{Huber statistic}
Fixing an outcome-specific clipping scale $c_\ell>0$, the Huber statistic on 
a subset $A$ is given by
\begin{align*}
T_{A,\ell}^{H}&=\frac1{|A|}\sum_{i\in A}\xi_{i\ell},\ncsepn{\qquad}
\text{where }
\xi_{i\ell}=\sign(Y_{i\ell})q_{i\ell}\text{ and }
q_{i\ell}=\min\{|Y_{i\ell}|/c_\ell,1\}.
\end{align*}
For $r=1,2$, we further define the moment statistics
\begin{align}\label{eq:matched-huber}
Q_{r,A,\ell}=\frac1{|A|}\sum_{i\in A}q_{i\ell}^{\,r}.
\end{align}
The clipping scale is specified before planning and kept fixed as the pilot grows.
Under the sharp null, conditional on the absolute differences 
$\{|Y_{i\ell}|\}_{i \in A}$, 
$T_{A,\ell}^H$ is stochastically dominated by a reference statistic 
\$
T_{A,\ell}^{H, \text{ref}} := 
\frac{1}{|A|}\sum_{i\in A} \epsilon_iq_{i\ell}, 
\$
where $\epsilon_i$ are independent 
random variables satisfying 
$\PP(\epsilon_i=1) = \kappa_\Gamma = 1-\PP(\epsilon_i=-1)$.
Conditional on the absolute differences $\{|Y_{i\ell}|\}_{i \in A}$,  
this reference statistic has mean $b_\Gamma Q_{1,A,\ell}$ 
and variance $v_\Gamma Q_{2,A,\ell}/|A|$.
With an observed sample subset $A$, we can then define the Gaussian-calibrated threshold at a nominal level $u \in (0,1)$ by
\[
c_N^H(u;A) = b_\Gamma Q_{1,A,\ell}
+z_{1-u}\sqrt{\frac{v_\Gamma Q_{2,A,\ell}}{N}},
\]
where $N$ is the size of the targeted confirmatory set.
Accordingly, the Gaussian-calibrated confirmatory threshold and its pilot estimate are
\begin{align}\label{eq:matched-huber-cutoffs}
\tau_{k,\ell}^{\star,H}
=c_{n_k}^H(u_k;\calJ^c_k),\qquad
\tau_{k,\ell}^{H}
=c_{n_k}^H(u_k;\calJ_k).
\end{align}
Under the superpopulation model,
the Huber statistic is an average of independent bounded scores, with
\begin{align}\label{eq:matched-huber-moments}
&\mu_\ell^H =\EE\xi_{i\ell},\qquad
A_\ell=\EE q_{i\ell},\ncsepn{\qquad} B_\ell=\EE q_{i\ell}^2, \qquad
(\sigma_\ell^H)^2=B_\ell-(\mu_\ell^H)^2.
\end{align}

\paragraph{Signed-rank statistic}
For continuous paired differences, the degree-two signed-rank statistic
on a subset $A$ is defined as
\begin{align}\label{eq:matched-rank}
T_{A,\ell}^{U}
&=\binom N2^{-1}\sum_{i<j:\,i,j\in A}\sign(Y_{i\ell}+Y_{j\ell})\nbrkn=\frac{2}{N(N-1)}\sum_{i\in A}(r_{i\ell}-1)\sign(Y_{i\ell}),
\end{align}
where $N = |A|$ and 
$r_{i\ell}$ is the rank of $|Y_{i\ell}|$ within $A$. Continuity ensures that zeros and tied absolute differences occur with probability zero.
With the reference sign distribution weighted by ranks, the Gaussian threshold can be defined by
\begin{align}\label{eq:matched-rank-cutoff}
&c_N^U(u)=b_\Gamma+z_{1-u}\,\omega_N,
\ncsepn{\qquad} \omega_N=\sqrt{v_\Gamma\frac{2(2N-1)}{3N(N-1)}}.
\end{align}
Since these reference moments are known functions of sample size, it holds that $\tau_{k,\ell}^{\star,U}=\tau_{k,\ell}^{U}=c_{n_k}^U(u_k)$.
Under the superpopulation model, 
we denote by $F_{\ell}$ the distribution function of $Y_{i\ell}$, with which we can further define population moments by
\begin{align}\label{eq:matched-rank-moments}
&g_\ell(y) =1-2F_\ell(-y), \qquad
\mu_\ell^U=\EE g_\ell(Y_{i\ell}), \ncsepn{\qquad}
(\sigma_\ell^U)^2 =4\Var\{g_\ell(Y_{i\ell})\}.
\end{align}

\subsubsection{Pilot screening}
\label{sec:screening}

The simplest screen retains an outcome when its pilot sensitivity $p$-value at $\Gamma$ is below a pre-specified 
$\alpha_{\rm screen} \in (0,1)$.
With Gaussian calibration, it amounts to 
comparing the Huber statistic or 
the signed-rank statistic with the respective 
thresholds:
\begin{align}\label{eq:matched-raw-screen}
&\tilde\tau_{k,\ell}^{H,\rm raw}
=b_\Gamma Q_{1,\mathcal J_k,\ell}
+z_{1-\alpha_{\rm screen}}\sqrt{\frac{v_\Gamma Q_{2,\mathcal J_k,\ell}}{m_k}},
\ncsepn{\qquad} \tilde\tau_{k,\ell}^{U,\rm raw}
=b_\Gamma+z_{1-\alpha_{\rm screen}}\omega_{m_k}.
\end{align}
We retain an outcome if its statistic exceeds the 
corresponding threshold.
Equivalently, one may invert the sensitivity $p$-value and retain an outcome whose sensitivity value exceeds $\Gamma$ at level $\alpha_{\rm screen}$~\citep{zhao2019sensitivity}.
We present an alternative screening rule, Sens-Val \citep{bekerman2024planning}, 
in Appendix~\ref{app:matched-sensval}.

\subsubsection{Estimation of confirmatory power}
\label{sec:matched-power}
For the Huber test, we center the scores at the sensitivity bound,
\begin{align}
&\xi^\Gamma_{i\ell}=\{\sign(Y_{i\ell})-b_\Gamma\}q_{i\ell},
\ncsepn{\qquad}
\mu^\Gamma_\ell=\EE\xi^\Gamma_{i\ell}=\mu^H_\ell-b_\Gamma A_\ell,
\qquad
(\sigma^\Gamma_\ell)^2=\Var(\xi^\Gamma_{i\ell}).
\label{eq:matched-centered}
\end{align}
Write $\bar\xi^\Gamma_{A,\ell}$ for the average of $\xi^\Gamma_{i\ell}$ over a subset $A \subseteq [I]$, and $\hat\omega_{A,\ell}^2=v_\Gamma Q_{2,A,\ell}$, with population value $\omega_\ell^2=v_\Gamma B_\ell$. With the defined notations, the confirmatory test with the threshold $\tau_{k,\ell}^{\star,H}$ in~\eqref{eq:matched-huber-cutoffs} rejects exactly when $\sqrt{n_k}\,\bar\xi^\Gamma_{\calJ_k^c,\ell}\ge z_{1-u_k}\hat\omega_{\calJ_k^c,\ell}$.
Replacing $\hat\omega_{\calJ_k^c,\ell}$ with 
its pilot estimate gives the estimated probability of rejection
when $\mu_\ell^\Gamma = u$:
\begin{align}
\pi^H_{k,\ell}(u)=1-\Phi\left(\frac{z_{1-u_k}\hat\omega_{\calJ_k,\ell}-\sqrt{n_k}\,u}{\hat\sigma^\Gamma_{k,\ell}}\right),
\label{eq:matched-huber-power}
\end{align}
where $\hat\sigma^\Gamma_{k,\ell}$ is the pilot standard deviation of $\xi^\Gamma_{i\ell}$, bounded below by a fixed $\sigma_0\in(0,1]$. 
For the signed-rank test, the cutoff $c^U_{n_k}(u_k)$ in~\eqref{eq:matched-rank-cutoff} is known at planning time, and
\begin{align}
\pi^U_{k,\ell}(u)=1-\Phi\!\left(\frac{\sqrt{n_k}\,\{c^U_{n_k}(u_k)-u\}}{\hat\sigma^U_{k,\ell}}\right),
\label{eq:matched-rank-power}
\end{align}
where $\hat\sigma^U_{k,\ell}$ is twice the pilot standard deviation of the empirical first projections $\hat g_{i\ell}$, $i\in\calJ_k$, with $\hat g_{i\ell}$ being the average of $\sign(Y_{i\ell}+Y_{j\ell})$ over $j\in\calJ_k\setminus\{i\}$.

\subsubsection{Power guarantees}
\label{sec:matched-guarantees}
We now give sufficient conditions under which \adaplan yields more discoveries in expectation than the best fixed split in matched designs.
To this end, we define the smallest sensitivity-adjusted mean
\begin{align*}
\text{(Huber test)}\quad &\ell_0 = \argmin{\ell \in [M]} ~|\mu_\ell^\Gamma|,
\ncsepn{\quad} d_I=|\mu^\Gamma_{\ell_0}|\\
\text{(signed-rank test)} \quad 
& \ell_0=\argmin{\ell\in[M]}~|\mu^U_\ell-b_\Gamma|,
\ncsepn{\quad}
d_I = |\mu^U_{\ell_0}-b_\Gamma|
\end{align*}
where ties are broken arbitrarily.
We assume the following regularity condition on the second-order moments of the Huber and the signed-rank tests.
\begin{assumption}\label{assump:lower-sigma}
For each $I$, the matched-pair difference vectors $\mathbf Y_1,\ldots,\mathbf Y_I$ are identically distributed.
Furthermore, assume the following lower bounds hold with the same $\sigma_{\min}>0$.
For the Huber test, fix the clipping scales and assume $\min_{\ell\in[M]}\sigma^\Gamma_\ell\ge\sigma_{\min}$.
For the signed-rank test, assume the paired differences have continuous marginal distributions and $\min_{\ell\in[M]}\sigma^U_\ell\ge\sigma_{\min}$.
\end{assumption}
Then, for both the Huber test and the signed-rank test, we have the following result.
\begin{proposition}
\label{prop:eps-matched}
Suppose Assumptions~\ref{assumption:iid} and~\ref{assump:lower-sigma} hold,
and that $\Gamma$, $M$, $K$, $\alpha$, and 
$\alpha_{\rm screen} \in [\alpha/M,1-\alpha/M]$
are fixed.
Consider the screening method, 
rejection thresholds, and confirmatory power 
estimation defined above, 
and fix any process $\Lambda \in \{C, L, L^{(\rm roll)}\}$ in Algorithm~\ref{alg:ads}.
There exist constants $c_1>0$ and $c_2>1$, 
independent of $I$ and the dependence across outcomes, such that
for sufficiently large $I$, if
\begin{align}
 \begin{aligned}
 \mu_{\ell_0}^\Gamma
   &=d_I\ge c_1/\sqrt{N_I},\ncsepp{\qquad &}
 \min_{\ell\ne\ell_0}|\mu_\ell^\Gamma|
   &\ge c_2 d_I
   &&\text{(Huber test)},\\
 \mu_{\ell_0}^U-b_\Gamma
   &=d_I\ge c_1 /\sqrt{N_I},\ncsepp{\qquad &}
 \min_{\ell\ne\ell_0}|\mu_\ell^U-b_\Gamma|
   &\ge c_2 d_I
   &&\text{(signed-rank test)},
 \end{aligned}
 \label{eq:local-outcome}
\end{align}
then,
\begin{align}
 \EE[R_{\hat\tau}]-\max_{k\in[K]}\EE[R_k]&>0.
 \label{eq:eps-matched}
\end{align}
\end{proposition}
The proof of Proposition~\ref{prop:eps-matched}
is provided in Appendix~\ref{app:proof-matched}.
We note that Proposition~\ref{prop:eps-matched} holds for either the Gaussian-calibrated confirmatory tests, introduced in this section, or the exact sensitivity tests introduced in Appendix~\ref{app:matched-exact}, and it holds when either test is paired with the sensitivity p-value screening or the Sens-Val screening in Appendix~\ref{app:matched-sensval}. More details and guarantees are deferred to Appendix~\ref{app:proof-examples}.

When $\Gamma>1$, the separation condition 
required in Proposition~\ref{prop:eps-matched}
is compatible with true nulls without unmeasured confounding.
For example, suppose $\pi(W_i) = 1/2$ for every pair $i$.
For any null outcome $\ell$, 
the population mean of the centered statistic is $-b_\Gamma A_\ell$ for the Huber test and $-b_\Gamma$ for the signed-rank test.

\subsubsection{Extensions to continuous exposures}\label{sec:continuous}

We now extend the framework to continuous treatments following \cite{rosenbaum1989sensitivity}.
For each pair $i\in[I]$, unit $j\in\{1,2\}$, and outcome $\ell\in[M]$, let
$Z_{ij}\in\RR$ be the observed treatment level and $R_{ij\ell}(z)$ the potential
outcome at dose~$z$, with observed outcome $R_{ij\ell}=R_{ij\ell}(Z_{ij})$.
As in Section~\ref{sec:matched-model}, let $W_i$ collect the two units' covariates, including an unobserved confounder $u_{ij}\in[0,1]$, their potential outcomes $R_{ij\ell}(\cdot)$ for $\ell\in[M]$, and the two dose levels $z_{iH}\ge z_{iL}$ of the pair.
Given $W_i$, the dose gap $\Delta Z_i=z_{iH}-z_{iL}\ge0$ is fixed, and only which unit receives the higher dose is random.
The sharp null hypothesis for outcome $\ell$ is
\[
\calH_{0\ell}:\quad
R_{ij\ell}(z)=R_{ij\ell}(z')
\quad\text{for all }i,j,z,z'.
\]
Conditional on $W_1,\dots,W_I$, assignments are independent across pairs, and the model of \cite{rosenbaum1989sensitivity} with $\Gamma=e^\gamma\ge1$ sets the odds that unit~1 receives the higher dose to
\begin{align}
\frac{\PP(Z_{i1}=z_{iH}\given\mathbf{W})}{\PP(Z_{i1}=z_{iL}\given\mathbf{W})}
&=\exp\{\gamma\,\Delta Z_i\,(u_{i1}-u_{i2})\}\ncsepn{\ }\in\ \big[\Gamma^{-\Delta Z_i},\,\Gamma^{\Delta Z_i}\big].
\label{eq:dose-assignment}
\end{align}
Equivalently,
\[
\frac{1}{1+\Gamma^{\Delta Z_i}}
\;\le\;
\PP(Z_{i1}=z_{iH}\given\mathbf{W})
\;\le\;
\frac{\Gamma^{\Delta Z_i}}{1+\Gamma^{\Delta Z_i}},
\]
which is~\eqref{eq:matched-assignment} with $\Gamma$ replaced by $\Gamma^{\Delta Z_i}$, and reduces to it when $\Delta Z_i=1$ for all~$i$.

\paragraph*{Examples of tests}
The $M$-statistics of Section~\ref{sec:matched-tests} extend to doses through pair weights.
Let $\Delta R_{i\ell}=R_{iH\ell}-R_{iL\ell}$ be the high-minus-low outcome difference and $w_i\ge0$ a pair weight computed from the two doses.
For any $\calJ\subseteq[I]$, the statistic
\[
T_{\calJ,\ell}=\frac{1}{|\calJ|}\sum_{i\in\calJ}\xi_{i\ell},
\qquad
\xi_{i\ell}=\sign(\Delta R_{i\ell})\,\psi(|\Delta R_{i\ell}|)\,w_i,
\]
is an average of independent pair scores, that is, an M-statistic, so the adaptive method applies; with $\Delta Z_i=w_i=1$ it is the statistic in~\eqref{eq:Mstat}.
Our WLS study (Section~\ref{sec:wls}) takes $\psi(x)=x$ and $w_i=\Delta Z_i$, so that $\xi_{i\ell}=\Delta Z_i\,\Delta R_{i\ell}=(Z_{i1}-Z_{i2})(R_{i1\ell}-R_{i2\ell})=Y_{i\ell}$, and $T_{\calJ,\ell}/(|\calJ|^{-1}\sum_{i\in\calJ}\Delta Z_i^2)$ is the least-squares slope of $\Delta R_{i\ell}$ on $\Delta Z_i$ through the origin.
We test the weak null of a nonpositive slope with the studentized sensitivity analysis of \citet{zhang2025bridging}, which extends \citet{fogarty2020studentized} to doses.
Its score is the centered score~\eqref{eq:matched-centered} without clipping and with the pair-specific bound $\Gamma_i=\Gamma^{\Delta Z_i}$,
\[
\xi^\Gamma_{i\ell}=\{\sign(Y_{i\ell})-b_{\Gamma_i}\}\,a_i|Y_{i\ell}|,
\qquad
a_i=\frac{(\Gamma_i+1)^2}{2\Gamma_i},
\]
so the test statistic $n_k^{-1}\sum_{i\in\calJ_k^c}\xi^\Gamma_{i\ell}$ is again an M-statistic.


\subsection{Composite Gaussian mean testing}
\label{sec:gaussian-instantiation}
We now consider the composite Gaussian mean testing problem 
introduced in Section~\ref{sec:setup}.
Here, for simplicity, we assume known marginal variances $\Sigma_{\ell\ell}=1$, while 
dependence across outcomes is unrestricted.
For each outcome, we test $\mathcal H_{0\ell}:\theta_\ell\le0$ against $\theta_\ell>0$ using
\begin{align}
T_{A,\ell}&=\frac1{|A|}\sum_{i\in A}Y_{i\ell},
\ncsep{\qquad}p_{A,\ell}=1-\Phi(\sqrt{|A|}\,T_{A,\ell}).
\end{align}
The $p$-value is uniform when the null is at the boundary while super-uniform when the null is in the interior.
With $u_k = \alpha/(|\calS_k| \vee 1)$, the raw screening and confirmatory thresholds
for $T_{\calJ_k,\ell}$ and $T_{\calJ^c_k,\ell}$ are, respectively,
\begin{align}
\tilde\tau_{k,\ell}&=\frac{z_{1-\alpha_{\rm screen}}}{\sqrt{m_k}},
\qquad \tau_{k,\ell}^{\star}=\tau_{k,\ell}=\frac{z_{1-u_k}}{\sqrt{n_k}}.
\label{eq:gaussian-thresholds}
\end{align}


\paragraph{Estimation of confirmatory power}
The confirmatory cutoff is known at planning time, and the planning power is the exact rejection probability,
\begin{align}
\pi_{k,\ell}(u)=\Phi\big(\sqrt{n_k}\,u-z_{1-u_k}\big).
\label{eq:gaussian-power}
\end{align}
The prior is fitted to the pilot means, whose standard errors are $m_k^{-1/2}$.

\paragraph{Power guarantees}
For Gaussian composite mean tests with $Y_i\sim\mathcal N(\btheta,\bSigma)$, 
we similarly write 
\$
\ell_0 = \argmin{\ell \in [M]} ~|\theta_\ell|, \quad 
d_I=|\theta_{\ell_0}|,
\$
with ties broken arbitrarily.
Then, the following result holds.
\begin{proposition}
\label{prop:gaussian}
Suppose Assumption~\ref{assumption:iid} holds
and that $M$, $K$, $\alpha$, and 
$\alpha_{\rm screen} \in [\alpha/M,1-\alpha/M]$
are fixed.
Consider the screening and rejection thresholds in~\eqref{eq:gaussian-thresholds}, 
and fix any process $\Lambda \in \{C, L, L^{(\rm roll)}\}$ in Algorithm~\ref{alg:ads}.
There exist constants $c_1>0$ and $c_2>1$, independent
of $I$ and $\Sigma$, such that for sufficiently large $I$, if
\begin{align}
 \theta_{\ell_0}
   &=d_I\ge c_1/\sqrt{N_I},\qquad
 \min_{\ell\ne\ell_0}|\theta_\ell|
   \ge c_2d_I,
 \label{eq:local-gaussian}
\end{align}
then, 
\begin{align}
 \EE[R_{\hat\tau}]-\max_{k\in[K]}\EE[R_k]&>0.
 \label{eq:eps-gaussian}
\end{align}
\end{proposition}
We provide the proof of Proposition~\ref{prop:gaussian}
in Appendix~\ref{appendix:proof-gaussian-pch}.

\subsection{Partial conjunction testing}
\label{sec:pch-instantiation}
We now turn to the partial conjunction problem 
introduced in Section~\ref{sec:setup}.
For ease of presentation, we focus on
finding positive effects across all studies.
Write $J$ for the number of studies,
which is treated as fixed throughout.
Suppose the studies are independent, 
where each study contains $I$ independent Gaussian vectors, with $X_{ij\ell}\sim\mathcal N(\mu_{j\ell},1)$.
The partial conjunction null with $r=J$ is
\begin{align}
\mathcal H_{0\ell}:\min_{j\in[J]}\mu_{j\ell}\le0
\qquad\text{versus}\qquad
\mathcal H_{1\ell}:\min_{j\in[J]}\mu_{j\ell}>0.
\end{align}
For $\bar X_{A,j\ell}=|A|^{-1}\sum_{i\in A}X_{ij\ell}$, the test uses
\begin{align}
&T_{A,\ell} =\min_{j\in[J]}~\bar X_{A,j\ell},\ncsepn{\qquad}
p_{A,\ell} =\max_{j\in[J]}~\big\{1-\Phi(\sqrt{|A|}\,\bar X_{A,j\ell})\big\}.
\label{eq:pch-test}
\end{align}
Under the null, at least one component $p$-value is valid, so their maximum is valid as well.
The screening and rejection thresholds for $T_{A,\ell}$ are exactly~\eqref{eq:gaussian-thresholds}.


\paragraph{Estimation of confirmatory power}
By independence across studies, the vector of pilot means $(\bar X_{\calJ_k,1\ell},\dots,\bar X_{\calJ_k,J\ell})$ is Gaussian with covariance $I_J/m_k$.
The power of the maximum-$p$ test depends on the smallest component, so we fit a $J$-dimensional prior $\hat G_k$ to these vectors, by an analogue of~\eqref{eq:npmle}, and average the exact rejection probability over the joint posterior:
\begin{align}
&p_{k,\ell} =\prod_{j=1}^J\Phi\left(\sqrt{n_k}\mu_{j\ell}-z_{1-u_k}\right),\ncsepn{\qquad}
\hat D_k=\sum_{\ell\in\calS_k}\int\prod_{j=1}^J\Phi\left(\sqrt{n_k}u_j-z_{1-u_k}\right)\hat\Pi_{k,\ell}(du).
\label{eq:pch-power}
\end{align}

\paragraph{Power guarantees}
For partial conjunction testing, 
we similarly define 
\$
\ell_0 = \argmin{\ell \in [M]}~|\min_{j\in[J]}\mu_{j\ell}|,\quad 
d_I=|\min_{j\in[J]}\mu_{j\ell_0}|,
\$
with ties broken arbitrarily.
We have the following result.
\begin{proposition}
\label{prop:pch}
Suppose Assumption~\ref{assumption:iid} holds
and that $M$, $K$, $J$, $\alpha$, and 
$\alpha_{\rm screen} \in [\alpha/M,1-\alpha/M]$
are fixed.
Consider the screening and rejection thresholds defined above, 
and  fix any process $\Lambda \in \{C, L, L^{(\rm roll)}\}$ in Algorithm~\ref{alg:ads}.
There exist constants $c_1>0$ and $c_2>1$, independent
of $I$ and the dependence across outcomes, such that
for sufficiently large $I$, 
if
\begin{align}
 \min_{j\in[J]}\mu_{j\ell_0}
   &=d_I\ge c_1/\sqrt{N_I},\qquad
 \min_{\ell\ne\ell_0}
   \left|\min_{j\in[J]}\mu_{j\ell}\right|
   \ge c_2d_I,
 \label{eq:local-pch}
\end{align}
then, 
\begin{align}
 \EE[R_{\hat\tau}]-\max_{k\in[K]}\EE[R_k]&>0.
 \label{eq:eps-pch}
\end{align}
\end{proposition}
The proof of Proposition~\ref{prop:pch}
is in Appendix~\ref{appendix:proof-gaussian-pch}.

\section{Numerical simulations}\label{sec:simu}
We evaluate \adaplan through simulations in the three 
problem instances described in Section~\ref{sec:outcome}.
In these simulated settings, we check whether \adaplan stops near the best fixed fraction $r_{k^*}$ and whether its power is close to that of the best fixed split.\footnote{Code for reproducing the numerical results in this paper is available at \url{https://github.com/yugjerry/adaptive-sample-splitting}, and the R package \texttt{adaplan}, which implements the proposed method, is available at \url{https://github.com/yugjerry/adaplan}.}

\label{sec:sim-settings}
For each example, we consider four settings A--D 
with null parameters at different distances to the 
null boundary.
When the null parameters move closer to the boundary, 
more nulls pass the screen at a small pilot, so a larger pilot is needed to remove them, 
with $r_{k^*}$ growing from $10\%$--$12\%$ in setting A to $28\%$--$32\%$ in setting D.
The signal multiplier scales the signals and leaves the nulls unchanged.
We use nominal family-wise level $\alpha=0.1$, and candidate pilot fractions $10\%,12\%,\ldots,80\%$.
We compare \adaplan with full-data Bonferroni and Holm, 
as well as the fixed splits F(.1)--F(.6) and F(.8) on the same $1{,}000$ datasets per setting.
We report the power, defined as the fraction of 
the $12$ signals that are rejected, averaged over the repetitions.
All split-based methods use the raw screen with $\alpha_{\rm screen}=0.75$ to encourage rejections.
\adaplan uses $N_{\rm mc}=16$ draws for the rollout value, and more implementation details are deferred to Appendix~\ref{sec:computation}.

\paragraph{Matched pairs}\label{sec:sim-matched}
For $I$ pairs and $M=1{,}000$ outcomes, we generate $Y_{i\ell}=\theta_\ell+U_i+\varepsilon_{i1\ell}-\varepsilon_{i2\ell}$ with independent errors $\varepsilon_{ij\ell}\sim\calN(0,4^2)$.
Here $U_i\in\{-1,1\}$ is the treated-minus-control difference in an unobserved covariate that shifts all outcomes of pair $i$; the unit with the larger covariate is treated with probability $2/3$, the largest probability allowed by~\eqref{eq:matched-assignment} at $\Gamma=2$.
We use the Huber test at $\Gamma=2$ with clipping scale $c_\ell=2.7$.
The $988$ nulls have $\theta_\ell=0$, and the $12$ signals have $\theta_\ell>0$ such that $\sqrt I\,\mu^\Gamma_\ell/\sigma^\Gamma_\ell$ is evenly spaced on $[1.5,3.5]$.
Settings A--D take $I=2{,}000$, $1{,}200$, $700$ and $450$, and the nulls then have $\sqrt I\,\mu^\Gamma_\ell/\sigma^\Gamma_\ell=-11.7$, $-9.0$, $-6.9$ and $-5.5$.
\adaplan determines the testing directions using the 
first pilot sample and keeps them fixed as the pilot expands.
Each fixed-split method chooses the testing direction 
using its own pilot. The full-data Bonferroni and Holm use two-sided tests.

\paragraph{Gaussian means}\label{sec:sim-gaussian}
In the model of Section~\ref{sec:gaussian-instantiation}, we take $I=400$, $M=500$, and $\bSigma$ equal to the identity matrix.
The $12$ signals have $\sqrt I\,\theta_\ell$ evenly spaced on $[2,3]$. Among the nulls, one has $\theta_\ell=0$ and the others have $\sqrt I\,\theta_\ell=-12$, $-8$, $-6$ and $-5$ in settings A--D.

\paragraph{Partial conjunction}\label{sec:sim-partialconjunction}
In the model of Section~\ref{sec:pch-instantiation}, we 
consider $J=2$ studies, $I=400$ samples, 
and $M=500$ independent outcomes.
The $12$ signals have $\sqrt I\,\mu_{1\ell}=\sqrt I\,\mu_{2\ell}$ evenly spaced on $[2.5,3.5]$.
Each null has $\sqrt I\,\mu_{j\ell}=6$ in one study and fails in the other, which is chosen at random for each null: one null has $\sqrt I\,\mu_{j\ell}=0$ in the failing study, and the others have $\sqrt I\,\mu_{j\ell}=-12$, $-8$, $-6$, and $-5$ in settings A--D.

\begin{figure}[h!]
\centering
\includegraphics[width=\linewidth]{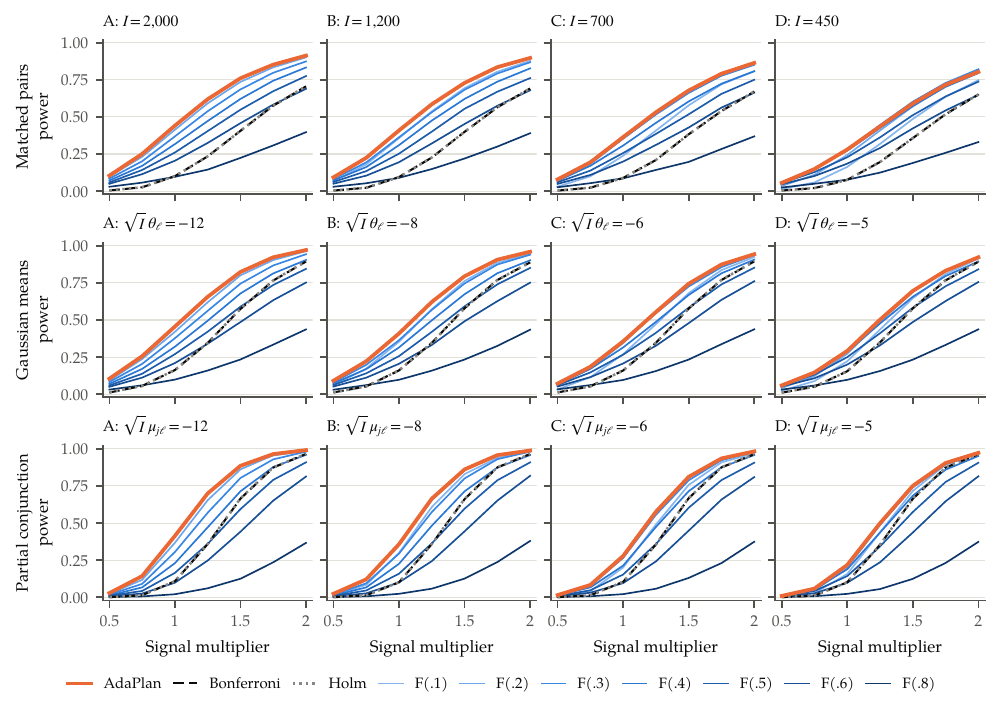}
\caption{Power against the signal strength.
The fixed splits F(.1)--F(.8) are drawn from light to dark.}
\label{fig:power}
\end{figure}

Figure~\ref{fig:power-estimation-accuracy} in the 
introduction reports the power versus the pilot fraction. 
We can observe that in each setting, 
the best fixed fraction $r_{k^*}$ moves to larger pilot fractions from setting A to setting D, and a fixed fraction far from $r_{k^*}$ loses many discoveries.
In every setting, the stops of \adaplan concentrate around $r_{k^*}$, where the curve is close to its maximum.
Figure~\ref{fig:power} plots the power of each method as a function of the signal multiplier. 
Here, the power of \adaplan is higher than that of full-data Bonferroni and Holm, and close to that of the best fixed split across all settings and signal strengths, even when
the best fixed split varies with both.

\section{Childhood SES and later-life outcomes in Wisconsin Longitudinal Study
}\label{sec:wls}
We analyze data from
the Wisconsin Longitudinal Study (WLS), which tracks 
a one-third random sample of men and women
who graduated from Wisconsin high schools in 1957. 
Follow-up surveys
include waves conducted in 1975, 1992, 2004, and 2011 \citep{herd2014cohort,williams2021assessing,williams2025dementia}. 
Recently, WLS respondents have been linked to their childhood households in the 1940 U.S. Census \citep{engelman2021wisconsin}.\footnote{\url{https://www.archives.gov/research/census/1940}.} 
The linkage provides information on the respondents' childhood
socioeconomic circumstances, 
including measures of parental education, household income, housing tenure, household composition, and rural or urban residence \citep{modrek2022long}. 
The longitudinal WLS interviews and questionnaires contain detailed measures of cognition, physical and mental health, functional status, psychological well-being, personality, family formation, and adult socioeconomic attainment.

In our analysis, the exposure is a continuous standardized index of socioeconomic status (SES) in the respondent's childhood household, where larger index values indicate higher childhood SES.
We treat this index as a continuous dose and aim to 
identify which of $62$ outcomes chosen by domain experts
are causally affected by it. 
To analyze these effects, we adopt a 
matched-pair design and conduct sensitivity analysis for 
unmeasured confounding. This yields a multiple 
testing problem with composite nulls described in Section~\ref{sec:setup}.

Our data analysis of the WLS dataset comprises two stages.
\begin{enumerate}
    \item {\bf Stage 1}: We use exploratory data analysis to inspect the data distribution and specify the hypothesis for each outcome in a data-driven way. More concretely, with the $20\%$ warm-up pilot, we estimate the partial correlation between outcomes and the continuous SES index, and, based on this quantity, partition the outcomes into the following groups with the nulls 
    $\calH^+_{0\ell}: \rho_{\ell} \leq 0$ for outcomes with a nonnegative pilot estimate and $\calH^{-}_{0\ell}: \rho_{\ell} \geq 0$ for those with a negative one.
    Here, $\rho_{\ell} \in (-1,1)$ quantifies the correlation between outcomes and the SES index. 
    \item {\bf Stage 2}: In this automatic stage, with specified hypotheses for each outcome, we apply \adaplan, that is, Algorithm~\ref{alg:ads} with $\hat C_k$ replaced by its lower bound $\max\{\hat L_k,\hLroll\}$ (Section~\ref{sec:estimation}): at each candidate pilot, we predict the number of confirmatory discoveries and compare it with the value of continuing to determine a data-dependent stopping time. 
    The remaining pairs are reserved for the confirmatory test.
\end{enumerate}
Prior to working with the confirmatory dataset, we formalize the analysis plan based on the Stage 1 exploratory results from the $20\%$ pilot and discussions with domain experts. 
The plan has been fixed since then and is available in \cite{gui2026protocol}.
Specifically, in this WLS-Census application, Stage~1 exploratory data analysis is based on $420$ matched pairs ($19.7\%$, the nominal $20\%$ pilot) and $62$ outcomes chosen by domain experts to cover a wide range of topics.
The SES index was defined and constructed by the WLS team using the 1940 Census dataset.
The construction uses principal components analysis based solely on Census covariates \citep{vyas2006constructing} to aggregate and quantify respondents' parental education, household income, housing tenure, household composition, and rural or urban residence.
Stage 1 enables analysts to make flexible decisions on the study design, especially the construction of the outcome panel, based on discussions with domain experts.
As one example, we decided to include outcomes related to household income in 1992, net worth in 2004, and years of education as positive controls, which can serve as baselines for quantifying the association and robustness of the effect of the childhood SES index on other outcomes. 

In this study, we considered respondents who were not missing exposure, age, or sex, and had fewer than 20\% of outcomes missing, and then constructed a nonbipartite match \citep{lu2011optimal} on a graduate's age and sex between lower and higher childhood SES.   
The resulting dataset contained $4{,}268$ WLS graduates across $I=2{,}134$ matched pairs.
Details of the dataset, its preprocessing, and matching are presented in our protocol \citep{gui2026protocol}.

With the design determined by the $20\%$ pilot, we also use this pilot to specify and freeze the directional hypotheses.
Starting from the warm-up pilot, the candidate pilots grow by $\lfloor0.02I\rfloor=42$ pairs; the screen is the predictive-bound-based screen (Sens-Val, \cite{bekerman2024planning}), which is formally defined in Section~\ref{app:matched-sensval}, at the working sensitivity parameter $\Gamma=1.1$, and the prior is fitted to the oriented pilot means of the score of the weak-null test (see Section~\ref{sec:continuous}), each divided by its pilot standard deviation, and the planning power is calculated by~\eqref{eq:pi}.
\adaplan stops at $462$ pairs ($21.6\%$ of the sample), leaving $1{,}672$ pairs for confirmatory testing of the $46$ selected hypotheses, with a Bonferroni adjustment at the familywise level $\alpha = 0.10$.

\begin{figure}[ht]
    \centering
    \includegraphics[width=\linewidth]{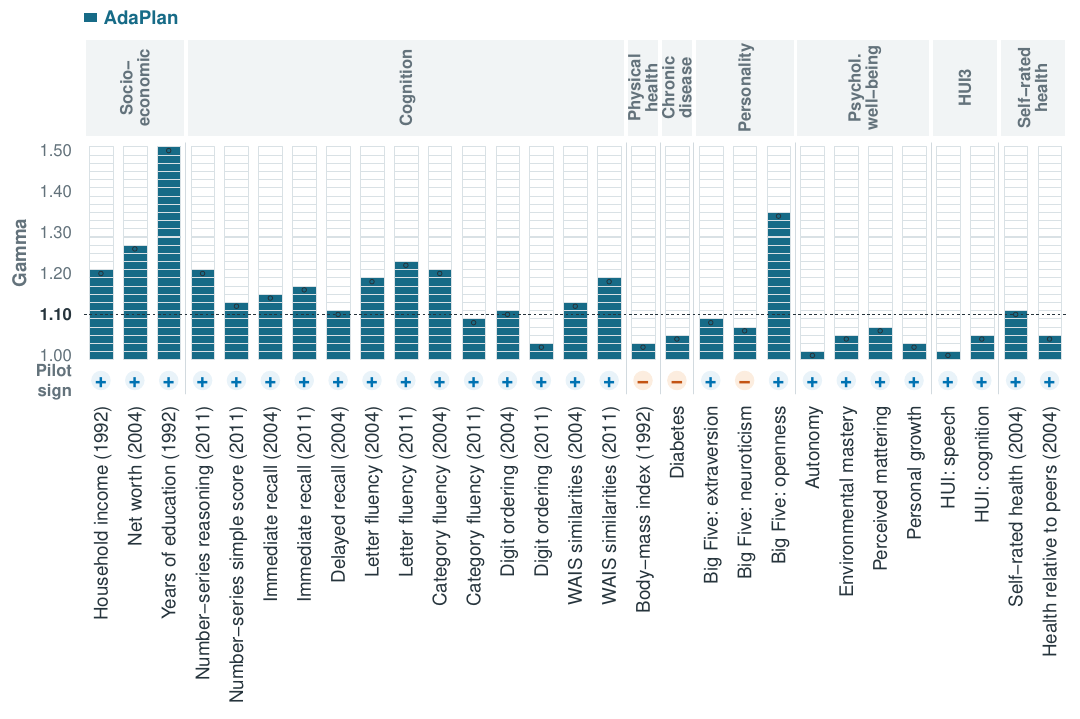}
    \caption{Sensitivity values of \adaplan for the $29$ outcomes that it rejects at some $\Gamma$ on the grid.}
    \label{fig:sens-tab}
\end{figure}

For the confirmatory test, at the sensitivity level $\Gamma=1.1$ and FWER significance level $0.10$, our adaptive procedure rejects $16$ hypotheses, compared with $15$ for both the fixed-$20\%$-pilot baseline and the full-data Bonferroni procedure.
Appendix~\ref{sec:wls-baselines} compares \adaplan with the baselines, including the Bonferroni and fixed-ratio splits, over the whole sensitivity grid.
For more detailed results, Figure~\ref{fig:sens-tab} shows outcomes rejected at least once on the sensitivity grid, with sensitivity values defined as the largest evaluated $\Gamma\in\{1.00,1.02,\ldots,1.50\}$ at which rejection occurs.
Under our method, higher childhood SES is positively associated with adult socioeconomic attainment: rejection persists through $\Gamma=1.50$ for education, while household income and net worth have sensitivity values of $1.20$ and $1.26$, respectively.
Positive associations also appear for better later-life cognition, with sensitivity values of $1.20$ for number-series reasoning and $1.22$ for letter fluency, both measured in 2011.
The associations with body-mass index and diabetes tend to be negative and are more sensitive to unmeasured confounding, reaching only $1.02$ and $1.04$, respectively.
Higher childhood SES is positively associated with both openness to experience and self-rated health, with sensitivity values of $1.34$ and $1.10$, respectively.
Overall, these results are in the expected direction, indicating that higher childhood SES is associated with health advantages in mid and later life.

\section{Outcome-wide analysis in other datasets}\label{sec:public-data}
In addition to studying the effect of childhood SES on 
later-life health outcomes, we apply our method to three other matched observational studies.
The studies differ in the number of pairs, the number of outcomes and the strength of the effects, so the best split may differ across them.
We consider the NHANES fish-consumption study of \citet{zhao2018cross}, with $234$ matched pairs and $45$ outcomes (the original $46$ without the survey weight); the Bangladesh 1998 flood study \citep{del20011998,bekerman2024planning}, with $215$ pairs and $79$ outcomes; and a WLS study of the effects of childhood sexual abuse, with $446$ pairs and $28$ outcomes, mainly on health and well-being.
For each study, the initial pilot is $10\%$ of the pairs, and the directions of the hypotheses are frozen on it.
Recall that we write \adaplan for Algorithm~\ref{alg:ads} with $\hat C_k$ replaced by $\max\{\hat L_k,\hLroll\}$ (Section~\ref{sec:estimation}) throughout all our analyses.
We compare \adaplan with full-data Bonferroni and with fixed splits at pilot fractions $0.1,0.2,0.3,0.4,0.5,0.6$ and $0.8$, denoted F(.1)--F(.8).
The analyses otherwise follow Section~\ref{sec:wls}.

At every displayed sensitivity level, \adaplan rejects at least as many hypotheses as Bonferroni and as every fixed split (Tables~\ref{tab:nhanes-rejections-roy}--\ref{tab:wls-abuse-rejections-roy}).
For example, at $\Gamma=1.5$, it rejects $9$ hypotheses in the flood study, compared with $7$ for both Bonferroni and the best fixed split.
The best fixed fraction varies: at $\Gamma=1$, the most discoveries among the fixed splits come from $10\%$, $20\%$, $40\%$ and $50\%$ in NHANES, from $10\%$ in the flood study, and from $10\%$ and $30\%$ in the abuse study, whereas in the abuse study at $\Gamma=1.25$, only the $20\%$ split rejects a hypothesis.
No single fixed fraction is therefore best for all studies and sensitivity levels.

Several outcomes are rejected by \adaplan but not by Bonferroni.
In NHANES at $\Gamma=2$, \adaplan rejects methylmercury, total mercury, and inorganic mercury; it is the only method that rejects inorganic mercury.
In the flood study at $\Gamma=1.5$, \adaplan also finds that exposed households spent a larger share of their budget on pulses and had more days of illness.
Bonferroni misses both outcomes, and no fixed split finds the budget share on pulses.
In the abuse study at $\Gamma=1$, which assumes no hidden bias, the Bonferroni test rejects only for three physical-health outcomes: the number of physical symptoms, the number of illnesses, and lack of energy.
\adaplan also finds that respondents who reported abuse had higher depression (CES-D) scores; among the fixed splits, only F(.1) and F(.3) find all four outcomes.
At $\Gamma=1.1$, \adaplan still rejects the null hypothesis for lack of energy, which Bonferroni no longer does, and at $\Gamma=1.15$, it still rejects the null hypothesis for the number of illnesses.

\begin{table}[!h]
\centering
\caption{NHANES fish-consumption study (blood biomarkers).}
\label{tab:nhanes-rejections-roy}
\scriptsize\setlength{\tabcolsep}{3pt}\renewcommand{\arraystretch}{1.10}
\begin{adjustbox}{max width=\linewidth,center}
\begin{tabular}{l c c c c c c c c B c c c c c c c c B}
\toprule
{} & \multicolumn{9}{c}{$\Gamma = 1$} & \multicolumn{9}{c}{$\Gamma = 2$} \\
\cmidrule(lr){2-10} \cmidrule(lr){11-19}
Method & Bonf. & F(.1) & F(.2) & F(.3) & F(.4) & F(.5) & F(.6) & F(.8) & \adaplan & Bonf. & F(.1) & F(.2) & F(.3) & F(.4) & F(.5) & F(.6) & F(.8) & \adaplan \\
No.\ Tested & 45 & 45 & 43 & 37 & 25 & 17 & 11 & 7 & 40 & 45 & 20 & 14 & 6 & 3 & 3 & 3 & 3 & 4 \\
\midrule
Blood methylmercury (+) & $\checkmark$ & $\checkmark$ & $\checkmark$ & $\checkmark$ & $\checkmark$ & $\checkmark$ & $\checkmark$ & $\checkmark$ & $\checkmark$ & $\checkmark$ & $\checkmark$ & $\checkmark$ & $\checkmark$ & $\checkmark$ & $\checkmark$ & $\checkmark$ & $\checkmark$ & $\checkmark$ \\
Total blood mercury (+) & $\checkmark$ & $\checkmark$ & $\checkmark$ & $\checkmark$ & $\checkmark$ & $\checkmark$ & $\checkmark$ & $\checkmark$ & $\checkmark$ & $\checkmark$ & $\checkmark$ & $\checkmark$ & $\checkmark$ & $\checkmark$ & $\checkmark$ & $\checkmark$ & $\checkmark$ & $\checkmark$ \\
Blood inorganic mercury (+) & $\checkmark$ & $\checkmark$ & $\checkmark$ & $\checkmark$ & $\checkmark$ & $\checkmark$ & $\checkmark$ & $\checkmark$ & $\checkmark$ &  &  &  &  &  &  &  &  & $\checkmark$ \\
Blood selenium (+) & $\checkmark$ & $\checkmark$ & $\checkmark$ &  & $\checkmark$ & $\checkmark$ &  &  & $\checkmark$ &  &  &  &  &  &  &  &  &  \\
\bottomrule
\end{tabular}
\end{adjustbox}
\vspace{6pt}
\begin{adjustbox}{max width=\linewidth,center}
\begin{tabular}{l c c c c c c c c B c c c c c c c c B}
\toprule
{} & \multicolumn{9}{c}{$\Gamma = 9$} & \multicolumn{9}{c}{$\Gamma = 13$} \\
\cmidrule(lr){2-10} \cmidrule(lr){11-19}
Method & Bonf. & F(.1) & F(.2) & F(.3) & F(.4) & F(.5) & F(.6) & F(.8) & \adaplan & Bonf. & F(.1) & F(.2) & F(.3) & F(.4) & F(.5) & F(.6) & F(.8) & \adaplan \\
No.\ Tested & 45 & 5 & 3 & 3 & 2 & 2 & 2 & 2 & 3 & 45 & 4 & 3 & 3 & 2 & 2 & 2 & 0 & 3 \\
\midrule
Blood methylmercury (+) & $\checkmark$ & $\checkmark$ & $\checkmark$ & $\checkmark$ & $\checkmark$ & $\checkmark$ & $\checkmark$ & $\checkmark$ & $\checkmark$ & $\checkmark$ & $\checkmark$ & $\checkmark$ & $\checkmark$ & $\checkmark$ & $\checkmark$ & $\checkmark$ &  & $\checkmark$ \\
Total blood mercury (+) & $\checkmark$ & $\checkmark$ & $\checkmark$ & $\checkmark$ & $\checkmark$ & $\checkmark$ & $\checkmark$ & $\checkmark$ & $\checkmark$ & $\checkmark$ & $\checkmark$ & $\checkmark$ & $\checkmark$ & $\checkmark$ & $\checkmark$ & $\checkmark$ &  & $\checkmark$ \\
\bottomrule
\end{tabular}
\end{adjustbox}
\end{table}

\begin{table}[!h]
\centering
\caption{Bangladesh 1998 flood study.}
\label{tab:flood-rejections-roy}
\scriptsize\setlength{\tabcolsep}{3pt}\renewcommand{\arraystretch}{1.10}
\begin{adjustbox}{max width=\linewidth,center}
\begin{tabular}{l c c c c c c c c B c c c c c c c c B}
\toprule
{} & \multicolumn{9}{c}{$\Gamma = 1$} & \multicolumn{9}{c}{$\Gamma = 1.5$} \\
\cmidrule(lr){2-10} \cmidrule(lr){11-19}
Method & Bonf. & F(.1) & F(.2) & F(.3) & F(.4) & F(.5) & F(.6) & F(.8) & \adaplan & Bonf. & F(.1) & F(.2) & F(.3) & F(.4) & F(.5) & F(.6) & F(.8) & \adaplan \\
No.\ Tested & 79 & 78 & 74 & 63 & 57 & 39 & 35 & 21 & 77 & 79 & 62 & 39 & 34 & 26 & 17 & 17 & 10 & 63 \\
\midrule
Days under flood water (+) & $\checkmark$ & $\checkmark$ & $\checkmark$ & $\checkmark$ & $\checkmark$ & $\checkmark$ & $\checkmark$ & $\checkmark$ & $\checkmark$ & $\checkmark$ & $\checkmark$ & $\checkmark$ & $\checkmark$ & $\checkmark$ & $\checkmark$ & $\checkmark$ & $\checkmark$ & $\checkmark$ \\
Flood-water depth (+) & $\checkmark$ & $\checkmark$ & $\checkmark$ & $\checkmark$ & $\checkmark$ & $\checkmark$ & $\checkmark$ & $\checkmark$ & $\checkmark$ & $\checkmark$ & $\checkmark$ & $\checkmark$ & $\checkmark$ & $\checkmark$ & $\checkmark$ & $\checkmark$ & $\checkmark$ & $\checkmark$ \\
Days displaced from home (+) & $\checkmark$ & $\checkmark$ & $\checkmark$ & $\checkmark$ & $\checkmark$ & $\checkmark$ & $\checkmark$ & $\checkmark$ & $\checkmark$ & $\checkmark$ & $\checkmark$ & $\checkmark$ & $\checkmark$ & $\checkmark$ & $\checkmark$ & $\checkmark$ & $\checkmark$ & $\checkmark$ \\
Tube well for cooking water (-) & $\checkmark$ & $\checkmark$ & $\checkmark$ & $\checkmark$ & $\checkmark$ & $\checkmark$ & $\checkmark$ & $\checkmark$ & $\checkmark$ & $\checkmark$ & $\checkmark$ & $\checkmark$ & $\checkmark$ & $\checkmark$ & $\checkmark$ & $\checkmark$ & $\checkmark$ & $\checkmark$ \\
Tube well for washing water (-) & $\checkmark$ & $\checkmark$ & $\checkmark$ & $\checkmark$ & $\checkmark$ & $\checkmark$ & $\checkmark$ & $\checkmark$ & $\checkmark$ & $\checkmark$ & $\checkmark$ & $\checkmark$ &  &  & $\checkmark$ & $\checkmark$ &  & $\checkmark$ \\
Food price index (+) & $\checkmark$ & $\checkmark$ & $\checkmark$ & $\checkmark$ & $\checkmark$ & $\checkmark$ & $\checkmark$ &  & $\checkmark$ & $\checkmark$ & $\checkmark$ & $\checkmark$ &  &  &  &  &  & $\checkmark$ \\
Value of credit taken (+) & $\checkmark$ & $\checkmark$ & $\checkmark$ &  &  &  &  &  & $\checkmark$ &  &  &  &  &  &  &  &  &  \\
Food bought on credit per capita (+) & $\checkmark$ & $\checkmark$ & $\checkmark$ & $\checkmark$ & $\checkmark$ & $\checkmark$ &  &  & $\checkmark$ & $\checkmark$ & $\checkmark$ &  &  &  &  &  &  & $\checkmark$ \\
Budget share on pulses (+) & $\checkmark$ & $\checkmark$ & $\checkmark$ & $\checkmark$ & $\checkmark$ & $\checkmark$ & $\checkmark$ &  & $\checkmark$ &  &  &  &  &  &  &  &  & $\checkmark$ \\
Days ill (+) & $\checkmark$ & $\checkmark$ & $\checkmark$ & $\checkmark$ & $\checkmark$ & $\checkmark$ & $\checkmark$ &  & $\checkmark$ &  &  &  & $\checkmark$ & $\checkmark$ & $\checkmark$ & $\checkmark$ &  & $\checkmark$ \\
Food produced per capita (-) &  & $\checkmark$ &  &  &  &  &  &  & $\checkmark$ &  &  &  &  &  &  &  &  &  \\
\bottomrule
\end{tabular}
\end{adjustbox}
\vspace{6pt}
\begin{adjustbox}{max width=\linewidth,center}
\begin{tabular}{l c c c c c c c c B c c c c c c c c B}
\toprule
{} & \multicolumn{9}{c}{$\Gamma = 2.5$} & \multicolumn{9}{c}{$\Gamma = 4$} \\
\cmidrule(lr){2-10} \cmidrule(lr){11-19}
Method & Bonf. & F(.1) & F(.2) & F(.3) & F(.4) & F(.5) & F(.6) & F(.8) & \adaplan & Bonf. & F(.1) & F(.2) & F(.3) & F(.4) & F(.5) & F(.6) & F(.8) & \adaplan \\
No.\ Tested & 79 & 37 & 18 & 14 & 12 & 11 & 9 & 6 & 17 & 79 & 25 & 16 & 12 & 8 & 7 & 7 & 4 & 13 \\
\midrule
Days under flood water (+) & $\checkmark$ & $\checkmark$ & $\checkmark$ & $\checkmark$ & $\checkmark$ & $\checkmark$ & $\checkmark$ & $\checkmark$ & $\checkmark$ & $\checkmark$ & $\checkmark$ & $\checkmark$ & $\checkmark$ & $\checkmark$ & $\checkmark$ & $\checkmark$ & $\checkmark$ & $\checkmark$ \\
Flood-water depth (+) & $\checkmark$ & $\checkmark$ & $\checkmark$ & $\checkmark$ & $\checkmark$ & $\checkmark$ & $\checkmark$ & $\checkmark$ & $\checkmark$ & $\checkmark$ & $\checkmark$ & $\checkmark$ & $\checkmark$ & $\checkmark$ & $\checkmark$ & $\checkmark$ & $\checkmark$ & $\checkmark$ \\
Days displaced from home (+) & $\checkmark$ & $\checkmark$ & $\checkmark$ & $\checkmark$ & $\checkmark$ & $\checkmark$ & $\checkmark$ & $\checkmark$ & $\checkmark$ & $\checkmark$ & $\checkmark$ & $\checkmark$ & $\checkmark$ & $\checkmark$ & $\checkmark$ & $\checkmark$ & $\checkmark$ & $\checkmark$ \\
Tube well for cooking water (-) & $\checkmark$ & $\checkmark$ & $\checkmark$ & $\checkmark$ & $\checkmark$ & $\checkmark$ & $\checkmark$ &  & $\checkmark$ &  &  &  &  &  &  &  &  &  \\
\bottomrule
\end{tabular}
\end{adjustbox}
\end{table}

\begin{table}[!h]
\centering
\caption{Wisconsin Longitudinal Study, health and well-being outcomes (exposure: childhood sexual abuse).}
\label{tab:wls-abuse-rejections-roy}
\scriptsize\setlength{\tabcolsep}{3pt}\renewcommand{\arraystretch}{1.10}
\begin{adjustbox}{max width=\linewidth,center}
\begin{tabular}{l c c c c c c c c B c c c c c c c c B}
\toprule
{} & \multicolumn{9}{c}{$\Gamma = 1$} & \multicolumn{9}{c}{$\Gamma = 1.1$} \\
\cmidrule(lr){2-10} \cmidrule(lr){11-19}
Method & Bonf. & F(.1) & F(.2) & F(.3) & F(.4) & F(.5) & F(.6) & F(.8) & \adaplan & Bonf. & F(.1) & F(.2) & F(.3) & F(.4) & F(.5) & F(.6) & F(.8) & \adaplan \\
No.\ Tested & 28 & 27 & 27 & 21 & 19 & 16 & 15 & 9 & 26 & 28 & 27 & 25 & 19 & 17 & 13 & 13 & 7 & 25 \\
\midrule
Number of physical symptoms (+) & $\checkmark$ & $\checkmark$ & $\checkmark$ & $\checkmark$ & $\checkmark$ & $\checkmark$ & $\checkmark$ &  & $\checkmark$ & $\checkmark$ & $\checkmark$ & $\checkmark$ & $\checkmark$ & $\checkmark$ & $\checkmark$ &  &  & $\checkmark$ \\
Number of illnesses (+) & $\checkmark$ & $\checkmark$ & $\checkmark$ & $\checkmark$ &  &  &  &  & $\checkmark$ & $\checkmark$ & $\checkmark$ & $\checkmark$ & $\checkmark$ &  &  &  &  & $\checkmark$ \\
Lack of energy (+) & $\checkmark$ & $\checkmark$ &  & $\checkmark$ &  & $\checkmark$ &  &  & $\checkmark$ &  & $\checkmark$ &  &  &  & $\checkmark$ &  &  & $\checkmark$ \\
Good at managing responsibilities (+) &  &  &  &  &  &  &  & $\checkmark$ &  &  &  &  &  &  &  &  &  &  \\
CES-D depression score (+) &  & $\checkmark$ & $\checkmark$ & $\checkmark$ & $\checkmark$ & $\checkmark$ &  &  & $\checkmark$ &  &  &  &  &  &  &  &  &  \\
\bottomrule
\end{tabular}
\end{adjustbox}
\vspace{6pt}
\begin{adjustbox}{max width=\linewidth,center}
\begin{tabular}{l c c c c c c c c B c c c c c c c c B}
\toprule
{} & \multicolumn{9}{c}{$\Gamma = 1.15$} & \multicolumn{9}{c}{$\Gamma = 1.25$} \\
\cmidrule(lr){2-10} \cmidrule(lr){11-19}
Method & Bonf. & F(.1) & F(.2) & F(.3) & F(.4) & F(.5) & F(.6) & F(.8) & \adaplan & Bonf. & F(.1) & F(.2) & F(.3) & F(.4) & F(.5) & F(.6) & F(.8) & \adaplan \\
No.\ Tested & 28 & 27 & 23 & 17 & 14 & 12 & 10 & 6 & 23 & 28 & 25 & 19 & 12 & 10 & 9 & 9 & 5 & 23 \\
\midrule
Number of physical symptoms (+) & $\checkmark$ & $\checkmark$ & $\checkmark$ & $\checkmark$ &  & $\checkmark$ &  &  & $\checkmark$ & $\checkmark$ &  & $\checkmark$ &  &  &  &  &  & $\checkmark$ \\
Number of illnesses (+) &  & $\checkmark$ & $\checkmark$ & $\checkmark$ &  &  &  &  & $\checkmark$ &  &  &  &  &  &  &  &  &  \\
\bottomrule
\end{tabular}
\end{adjustbox}
\end{table}

\section{Discussion}\label{sec:discuss}
In this paper, we propose an adaptive sample splitting approach (\adaplan) to 
multiple testing of composite hypotheses that 
tracks the near-optimal split fraction in a data-driven manner.
In large-scale testing of composite nulls, sample splitting offers a general approach to separating exploratory data analysis, including the screening of hypotheses that lie well within the null space, from confirmatory tests. 
However, as shown in Figure~\ref{fig:power-estimation-accuracy}, the optimal split fraction varies in different data-generating processes and is unknown to analysts.

Our approach \adaplan determines the split fraction by an optimal stopping formulation, in which, at each step, we compare $D_k$, the expected number of discoveries at the current step, with $C_k$, the expected number of discoveries we would obtain if we further expand the pilot. 
The Snell envelope yields the optimal stopping time that first stops when $D_k \geq C_k$, and the challenge lies in estimating $D_k$ and $C_k$ without distributional information about the underlying data and using only the pilot sample.
We propose a flexible and efficient empirical Bayes approach based on Gaussian approximation of test statistics. By approximating the pilot and confirmatory test statistics with Gaussian distributions, the two tests can share the same moments, and, as a consequence, we can approximate the distribution of the unseen confirmatory test using pilot data. 
We also use an empirical Bayes prior that pools information across outcomes to estimate $D_k$ and $C_k$, which implicitly mitigates selection bias in estimating Gaussian moments arising from screening on the same pilot \citep{dawid1994selection,efron2011tweedie}.
Since both estimates use only the pilot information, a confirmatory procedure that controls the familywise error rate (FWER) conditional on each candidate pilot is guaranteed to be valid at the split chosen by \adaplan as long as 
the final test is valid, even if the working empirical Bayes model is misspecified.
To assess the optimality of the power at the split chosen by \adaplan, we compare \adaplan's power with that of the best fixed split and bound any shortfall by the sum of the Gaussian approximation error and the accumulated errors in estimating $D_k$ and $C_k$.

We demonstrate the applicability of the proposed procedure in three examples in Section~\ref{sec:outcome}: outcome-wide analysis in the matched design, composite Gaussian mean testing, and partial conjunction hypothesis testing. 
In simulations, the power of \adaplan stays close to that of the best fixed split, which varies across settings.
In the Wisconsin Longitudinal Study, we apply \adaplan to analyze the effect of childhood socioeconomic status on later-life outcomes. 
Higher childhood socioeconomic status is associated with higher adult household income and net worth, better performance on tests of reasoning and verbal fluency, and better self-rated health. 

The pilot can be used more flexibly than in Algorithm~\ref{alg:ads}.
For example, the screening threshold can be updated as the pilot grows.
Suppose that we retain the hypotheses whose pilot $p$-values are at most $\beta$, that is, $\calS_k(\beta)=\{\ell\in[M]:p_{\calJ_k,\ell}\le\beta\}$.
The expected number of discoveries in~\eqref{eq:Dk} is then a function of $\beta$, denoted by $D_k(\beta)$.
Instead of fixing $\beta$ in advance, we can update it at each step by maximizing the estimated number of discoveries.
For each $\beta$ on a grid, we compute $\hat D_k(\beta)$ as in~\eqref{eq:reward-hat}, with the screened set $\calS_k(\beta)$ and the confirmatory level $\alpha/|\calS_k(\beta)|$, and let $\hat\beta_k$ be the maximizer.
The stopping rule then compares $\hat D_k(\hat\beta_k)$ with $\hat C_k$, which is computed with the same update at the later steps.
Since 
$\hat\beta_k$ depends only on the pilot, Proposition~\ref{prop:fwer} and Theorem~\ref{thm:oracle} still hold, with $D_k(\hat\beta_k)$ in place of $D_k$.

The analyst can also be involved while the pilot expands.
For example, the analyst can pause after some steps, explore the enlarged pilot, and then resume.
After the expansion stops, the analyst can also revise the hypotheses or the tests.
By the argument for Proposition~\ref{prop:fwer}, the FWER is still controlled if these decisions use only the pilot and the final test is valid conditional on it.
However, choosing the optimal pilot size in this setting remains an open problem.
The main difficulty is to estimate the value of continuing.
A prespecified rule, such as the update of $\beta$ above, can be applied to simulated future pilots, so $\hat C_k$ accounts for it.
In contrast, the analyst's future decisions do not follow a known rule, making their effect on power difficult to predict.
They may also change the hypotheses, and then the numbers of discoveries at different steps are no longer comparable.
This problem is important in practice, because a larger pilot helps not only with screening but also with forming better hypotheses together with domain experts, as in Stage~1 of our WLS analysis.

\section*{Reproducibility}
Code for reproducing the numerical results in this paper is available at \url{https://github.com/yugjerry/adaptive-sample-splitting}, and the R package \texttt{adaplan}, which implements the proposed method, is available at \url{https://github.com/yugjerry/adaplan}.

\section*{Acknowledgement}
 Z.R. is supported by NSF grant DMS-2413135 and the Wharton AI \& Analytics Initiative.
D.S. is supported by the Wharton AI \& Analytics Initiative.

\bibliography{main}
\bibliographystyle{apalike}

\appendix

\addtocontents{toc}{\protect\setcounter{tocdepth}{3}}
\tableofcontents

\section{Proof of Theorem~\ref{thm:snell}}
\label{app:proof-snell}

We decompose the proof into two steps.
Step~1 shows, by backward induction, that $V_k$ is the value of the best stopping rule starting at step $k$, which is exactly the finite-horizon Snell envelope \citep[Chapter~1]{peskir2006optimal}.
Step~2 passes from the rewards $D_k$ to the discoveries $R_k$, thereby proving the theorem.

\paragraph{Step 1: $V_k$ is the optimal value}
Since $0\le R_k\le M$, all conditional expectations below lie in $[0,M]$.
Set $C_K=-\infty$, so that $V_K=\max(D_K,C_K)$.
For $k\in[K]$, let $\calT_k=\{\tau\in\calT:\tau\ge k\}$ and $\tau^*_k=\min\{j\ge k:D_j\ge C_j\}$, so that $\tau^*_k\in\calT_k$ and $\tau^*=\tau^*_1$.
We shall show, by induction, that
\begin{align}
V_k=\operatorname*{ess\,sup}_{\tau\in\calT_k}\EE[D_\tau\given\calF_k]=\EE[D_{\tau^*_k}\given\calF_k],\qquad k\in[K].
\label{eq:snell-induction}
\end{align}
To see this, for $k=K$, every $\tau\in\calT_K$ equals $K$, and the three quantities all equal $D_K$.
Suppose that~\eqref{eq:snell-induction} holds at step $k+1 \le K$, 
and let $\tau\in\calT_k$.
Since $\{\tau>k\}\in\calF_k$ and $\tau\vee(k+1)\in\calT_{k+1}$, the tower property and the induction hypothesis give
\begin{align*}
\EE[D_\tau\given\calF_k]
=D_k\ind\{\tau=k\}+\ind\{\tau>k\}\,\EE\big[\EE[D_{\tau\vee(k+1)}\given\calF_{k+1}]\biggiven\calF_k\big]
\le D_k\ind\{\tau=k\}+\ind\{\tau>k\}\,C_k
\le V_k.
\end{align*}
The rule $\tau^*_k$ attains this bound, i.e., it equals $k$ on the event $\{D_k\ge C_k\}\in\calF_k$ and $\tau^*_{k+1}$ on its complement, so
\begin{align*}
\EE[D_{\tau^*_k}\given\calF_k]=D_k\ind\{D_k\ge C_k\}+C_k\ind\{D_k<C_k\}=V_k.
\end{align*}
This proves~\eqref{eq:snell-induction}, which gives the first claim.

\paragraph{Step 2: from rewards to discoveries}
For $\tau\in\calT$, the events $\{\tau=k\}$ belong to $\calF_k$, so
\begin{align}
\EE[R_\tau]=\sum_{k=1}^K\EE\big[\ind\{\tau=k\}\,\EE[R_k\given\calF_k]\big]=\EE[D_\tau].
\label{eq:R-to-D}
\end{align}
By~\eqref{eq:snell-induction} with $k=1$, $\EE[R_{\tau^*}]=\EE[V_1]\ge\EE[D_\tau]=\EE[R_\tau]$ for every $\tau\in\calT$, so $\EE[R_{\tau^*}]=\EE[V_1]=\sup_{\tau\in\calT}\EE[R_\tau]$.
Fixed splits are constant stopping times, which gives the last inequality.
\qed

\section{Proof of Proposition~\ref{prop:fwer}}
\label{app:proof-fwer}

For any event $B \in \calF_{\hat \tau}$,
we have 
\begin{align}\label{eq:cond-fwer}
& \PP\big(\{|\calR_{\hat \tau} \cap \calS_0| \ge 1\} \cap B \big) \notag \\
=~& 
\PP\big(\{\exists \ell \in \calS_{\hat \tau} \cap \calS_0
\text{ such that } T_{\calJ_{\hat \tau}^c,\ell} \in \calI_{\hat \tau,\ell}^\star \}
\cap B \big) \notag \\
=~& \sum^K_{k = 1}\PP\big(\{\exists \ell \in \calS_{k} \cap \calS_0
\text{ such that } T_{\calJ_{k}^c,\ell} \in \calI_{k,\ell}^\star \}
\cap B \cap \{\hat \tau = k\}\big). 
\end{align}
Since $B \in \calF_{\hat \tau}$, we have $B \cap \{\hat \tau = k\} \in \calF_k$.
As a result
\begin{align*}
\eqref{eq:cond-fwer}
& = \sum^K_{k = 1}\EE\big[\PP\big(\{\exists \ell \in \calS_{k} \cap \calS_0
\text{ such that } T_{\calJ_{k}^c,\ell} \in \calI_{k,\ell}^\star \}
\cap B \cap \{\hat \tau =k\} \mid \calF_k\big)\big]\\
& = \sum^K_{k = 1}\EE\big[\ind\{B\cap \{\hat \tau=k\}\}
\cdot \PP\big(\exists \ell \in \calS_{k} \cap \calS_0
\text{ such that } T_{\calJ_{k}^c,\ell} \in \calI_{k,\ell}^\star  \mid \calF_k\big)\big]\\
& \le \alpha \sum^K_{k=1} \EE[\ind\{B\cap \{\hat \tau = k\}\}]
= \alpha \PP(B).
\end{align*}
Above, the inequality is due to the assumption. 
Since the above applies for any $B \in \calF_{\hat \tau}$, 
we arrive at
\begin{align*}
    \PP(|\calR_{\hat \tau} \cap \calS_0| \ge 1 \mid \calF_{\hat \tau}) \le \alpha, \quad \text{ almost surely.}
\end{align*}
Taking expectation on both sides leads to FWER control at level $\alpha$.
\qed

\section{Proofs of Theorem~\ref{thm:oracle} and Corollary~\ref{cor:two-errors}}
\label{app:proof-oracle}

For each target, we set $\Lambda_K=-\infty$ without loss of generality, 
so that $\max\{D_K,\Lambda_K\}=D_K$.
We first present the following two useful lemmas.

\begin{lemma}[One-step inequality]
\label{lem:subsolution}
For each of the targets $\Lambda=C$, $L^{(\rm roll)}$ and $L$,
\begin{align}
\Lambda_k\ \le\ \EE\big[\max\{D_{k+1},\Lambda_{k+1}\}\biggiven\calF_k\big],\qquad k<K.
\label{eq:subsolution}
\end{align}
\end{lemma}


\begin{lemma}[Two reward processes]
\label{lem:two-rewards}
Let $(D_k)$ and $(D'_k)$ be adapted to $(\calF_k)$ with values in $[0,M]$, and let $\Lambda_k$ and $\Lambda'_k$ be the same target, i.e., one of $C_k$, $\Lroll$ or $L_k$, computed from $D_k$ and $D_k'$, respectively.
Then
\begin{align}
\big|\Lambda_k-\Lambda'_k\big|\ \le\ \EE\Big[\max_{j>k}\big|D_j-D'_j\big|\Biggiven\calF_k\Big],\qquad k<K.
\label{eq:two-rewards}
\end{align}
\end{lemma}

\subsection{Proof of Theorem~\ref{thm:oracle}}
\label{app:oracle-thm}
We follow the working rule backward from the last step and compare its value at each step with $\max\{D_k,\Lambda_k\}$ (Steps~1 and~2).
Step~3 compares this benchmark with the fixed splits.

\paragraph{Step 1: the rule started at step $k$}
Recall that $e_k=|\hat D_k-D_k|+|\hat C_k-\Lambda_k|$.
For $k\in[K]$, we define the stopping time starting from time $k$
\$
\hat\tau_k=\inf\Big(\big\{j\in\{k,\dots,K-1\big\}:\hat D_j\ge\hat C_j\}\cup\{K\}\Big),
\$ 
so that $\hat\tau_1=\hat\tau$. We further define
\begin{align*}
W_k=\EE\big[D_{\hat\tau_k}\given\calF_k\big],
\qquad
E_k=\EE\Bigg[\sum_{j=k}^{\hat\tau_k\wedge(K-1)}e_j\Biggiven\calF_k\Bigg],
\end{align*}
with $E_K=0$.

\paragraph{Step 2: backward induction}
We shall show by induction that, almost surely,
\begin{align}
W_k\ \ge\ \max\{D_k,\Lambda_k\}-E_k,\qquad k\in[K].
\label{eq:oracle-induction}
\end{align}
For $k=K$, both sides equal $D_K$.
Suppose that~\eqref{eq:oracle-induction} holds at step $k+1\le K$.
On the event $\{\hat D_k\ge\hat C_k\}\in\calF_k$, the rule stops, so $W_k=D_k$ and $E_k=e_k$.
On this event, \[D_k\ge\hat D_k-|\hat D_k-D_k|\ge\hat C_k-|\hat D_k-D_k|\ge\Lambda_k-e_k,\] 
yielding $W_k\ge\max\{D_k,\Lambda_k\}-e_k$.
On the complement, the rule continues, so $\hat\tau_k=\hat\tau_{k+1}$ and $E_k=e_k+\EE[E_{k+1}\given\calF_k]$.
The tower property, the induction hypothesis and Lemma~\ref{lem:subsolution} give
\begin{align*}
W_k=\EE[W_{k+1}\given\calF_k]
\ \ge\ \EE\big[\max\{D_{k+1},\Lambda_{k+1}\}\biggiven\calF_k\big]-\EE[E_{k+1}\given\calF_k]
\ \ge\ \Lambda_k-\EE[E_{k+1}\given\calF_k].
\end{align*}
On this event, it holds that
\[D_k\le\hat D_k+|\hat D_k-D_k|<\hat C_k+|\hat D_k-D_k|\le\Lambda_k+e_k,\] 
so $\max\{D_k,\Lambda_k\}\le\Lambda_k+e_k$, and~\eqref{eq:oracle-induction} holds at step $k$.
With $k=1$, taking expectations and using $\EE[R_{\hat\tau}]=\EE[D_{\hat\tau}]$ from~\eqref{eq:R-to-D} gives~\eqref{eq:oracle}.

\paragraph{Step 3: comparing with the benchmark}
By Theorem~\ref{thm:snell}, $\EE[\max\{D_1,C_1\}]=\EE[V_1]=\sup_{\tau\in\calT}\EE[R_\tau]$.
Since $C_1\ge L^{(\rm roll)}_1\ge L_1$ by~\eqref{eq:lookahead-order}, each of the three benchmarks is at least
\begin{align*}
\EE\big[\max\{D_1,L_1\}\big]\ \ge\ \max\Big\{\EE[D_1],\,\max_{j>1}\EE[D_j]\Big\}=\max_{k\in[K]}\EE[R_k].
\end{align*}
\qed

\subsection{Proof of Corollary~\ref{cor:two-errors}}
\label{app:oracle-cor}
We split each error $e_k$ in Theorem~\ref{thm:oracle} into a part involving the estimates and a part involving only the normal approximation.
Concretely, the process $(D^{\calN}_k)$ is adapted and takes values in $[0,M]$, so Lemma~\ref{lem:two-rewards} applies to $(D_k)$ and $(D^{\calN}_k)$.
The triangle inequality then yields
\begin{align*}
e_k\ \le\ \big|\hat D_k-D^{\calN}_k\big|+\big|\hat C_k-\Lambda^{\calN}_k\big|+\big|D_k-D^{\calN}_k\big|+\EE\Big[\max_{j>k}\big|D_j-D^{\calN}_j\big|\Biggiven\calF_k\Big].
\end{align*}
We sum over $k\le\hat\tau\wedge(K-1)$ and take expectations.
The first two terms give $\varepsilon_I$.
Since $\{k\le\hat\tau\}\in\calF_k$, the last two terms give at most $2(K-1)\,\EE[\max_{k\in[K]}|D_k-D^{\calN}_k|]$, which is at most $\delta_I$ because $|D_k-D^{\calN}_k|\le\sum_{\ell\in\calS_k}|p_{k,\ell}-p^{\calN}_{k,\ell}|$.
Theorem~\ref{thm:oracle} then yields~\eqref{eq:two-errors}, which completes the proof.
\qed

\subsection{Proof of Lemma~\ref{lem:subsolution}}
For $\Lambda=C$, \eqref{eq:subsolution} holds with equality, because $V_{k+1}=\max\{D_{k+1},C_{k+1}\}$.
For $\Lambda=L$, the right-hand side of~\eqref{eq:subsolution} 
is $\Lroll \ge \EE[D_{k+1} \given \calF_k]$.
When $k+1<K$, the right-hand side
\$ 
\Lroll \ge \EE[L_{k+1} \given \calF_k] 
= \EE\Big[\max_{j>k+1} \EE[D_j \given \calF_{k+1}] \biggiven \calF_k\Big]
\ge \max_{j > k+1} \EE[D_j \given \calF_k].
\$
As a result, $\Lroll\ge L_k$.
For $\Lambda=L^{(\rm roll)}$, the inequality $L^{(\rm roll)}_{k+1}\ge L_{k+1}$ gives $\EE[\max\{D_{k+1},L^{(\rm roll)}_{k+1}\}\given\calF_k]\ge\EE[\max\{D_{k+1},L_{k+1}\}\given\calF_k]=\Lroll$,
finishing the proof.
\qed

\subsection{Proof of Lemma~\ref{lem:two-rewards}}
For the look-ahead value $L_k$, 
the elementary inequality 
$|\max_ja_j-\max_jb_j|\le\max_j|a_j-b_j|$ yields
\$
|L_k-L'_k|\le\max_{j>k}\big|\EE[D_j-D'_j\given\calF_k]\big|
\le\EE\Big[\max_{j>k}|D_j-D'_j|\given\calF_k\Big].
\$
For the Snell value $C_k$, 
Step~1 of Appendix~\ref{app:proof-snell} uses only that the rewards are adapted and bounded, so~\eqref{eq:snell-induction} holds for both processes, and
\begin{align*}
\big|V_{k+1}-V'_{k+1}\big|\ \le\ \operatorname*{ess\,sup}_{\tau\in\calT_{k+1}}\EE\big[|D_\tau-D'_\tau|\biggiven\calF_{k+1}\big]\ \le\ \EE\Big[\max_{j>k}\big|D_j-D'_j\big|\Biggiven\calF_{k+1}\Big].
\end{align*}
Taking $\EE[\cdot\given\calF_k]$ gives the claim.
For the rollout value, $\max\{D_{k+1},L_{k+1}\}$ and $\max\{D'_{k+1},L'_{k+1}\}$ differ by at most $\max\{|D_{k+1}-D'_{k+1}|,|L_{k+1}-L'_{k+1}|\}$ (only the first term when $k+1=K$, since $L_K=L'_K=-\infty$), which is at most $\EE[\max_{j>k}|D_j-D'_j|\given\calF_{k+1}]$ by the look-ahead case at step $k+1$.
Taking $\EE[\cdot\given\calF_k]$ gives the claim.
\qed

\subsection{Control of the Gaussian approximation error}
\label{app:gaussian-approx}
The confirmatory test rejects when $T_{\calJ^c_k,\ell} \geq \tau^\star_{k,\ell}$. Its cutoff $\tau^\star_{k,\ell}$ may depend on the unseen confirmatory sample.
To approximate the probability of this rejection event given pilot $\calF_k$, we use a cutoff $\tau^{\calN}_{k,\ell}$ that is fixed given the pilot. 
In our examples, we keep the testing level chosen by the pilot and replace any confirmatory moments in the cutoff by their population values. 
For $\calF_k$-measurable thresholds $\tau^{\calN}_{k,\ell}$, the normal approximation of the conditional power in~\eqref{eq:Dk} is
\begin{align}
p^{\calN}_{k,\ell}=1-\Phi\bigg(\frac{\sqrt{n_k}\,\big(\tau^{\calN}_{k,\ell}-\mu_\ell\big)}{\sigma_\ell}\bigg).
\label{eq:pN}
\end{align}

\begin{theorem}[Gaussian approximation error]
\label{thm:delta}
Suppose that $\sigma_{\ell} > 0$ for every $\ell \in [M]$ and there is a constant $\beta \geq 0$ such that, almost surely, for all $k\in[K]$ and $\ell\in[M]$,
\begin{align}
\sup_{t\in\RR}\,\bigg|\PP\bigg(\frac{\sqrt{n_k}\,\big(T_{\calJ_k^c,\ell}-\mu_\ell\big)}{\sigma_\ell}\le t ~\big|~ \calF_k\bigg)-\Phi(t)\bigg|\ \le\ \frac{\beta}{\sqrt{n_k}}.
\label{eq:BE}
\end{align}
For any $h \geq 0$, almost surely
\begin{align}
    |p_{k,\ell}-p^{\calN}_{k,\ell}|\le \frac{\beta}{\sqrt{n_k}} + \frac{\sqrt{n_k} h}{\sigma_{\ell} \sqrt{2\pi}} + \PP\left(|\tau^\star_{k,\ell} - \tau^{\calN}_{k,\ell}| > h \mid \calF_k\right).
\end{align}
If $\tau^\star_{k,\ell} = \tau^{\calN}_{k,\ell}$ almost surely, then taking $h=0$ gives
\begin{align}
\delta_I\ \le\ \frac{2K\beta}{\sqrt{n_K}}\,\EE\Big[\max_{k\in[K]}|\calS_k|\Big]\ \le\ \frac{2KM\beta}{\sqrt{n_K}}.
\label{eq:delta-bound}
\end{align}
\end{theorem}

Condition~\eqref{eq:BE} holds in the following cases, where the observations of each hypothesis are i.i.d.\ across samples.
\begin{enumerate}[label=(\alph*),nosep]
\item Gaussian statistics, $T_{\calJ,\ell}\sim\calN(\mu_\ell,\sigma_\ell^2/|\calJ|)$: \eqref{eq:BE} holds with $\beta=0$.
In the unit-variance model, both cutoffs equal $z_{1-u_k}/\sqrt{n_k}$, and $h=0$ gives exact conditional power.
\item $M$-statistics~\eqref{eq:Mstat}: For the score mean in~\eqref{eq:Mstat},
let $\sigma_\ell^2=\Var(\xi_{i\ell})>0$ and
$\rho_\ell=\EE|\xi_{i\ell}-\mu_\ell|^3<\infty$. The Berry--Esseen
constant $C_0$ gives $\beta=C_0\max_\ell(\rho_\ell/\sigma_\ell^3)$ \citep{berry1941accuracy}.
For the Huber test, subtract $b_\Gamma Q_{1,\calJ_k^c,\ell}$ from both the statistic and its confirmatory cutoff in~\eqref{eq:matched-huber-cutoffs}.
The centered mean $\bar\xi^\Gamma_{\calJ_k^c,\ell}$ then has cutoff $\tau^\star_{k,\ell}=z_{1-u_k}\hat\omega_{\calJ_k^c,\ell}/\sqrt{n_k}$.
Replacing the confirmatory second moment $Q_{2,\calJ_k^c,\ell}$ by
$B_\ell=\EE q_{i\ell}^2$ gives the population cutoff $\tau^{\calN}_{k,\ell}=z_{1-u_k}\omega_\ell/\sqrt{n_k}$, where $\omega_\ell^2=v_\Gamma B_\ell$.
Given $\calF_k$, the multiplier $z_{1-u_k}/\sqrt{n_k}$ is fixed and nonnegative. 
Since $|\operatorname{sign}(Y_{i\ell}) - b_\Gamma| \le 2$ implies $(\sigma_\ell^\Gamma)^2 \le \mathbb{E}[(\xi_{i\ell}^\Gamma)^2] \le 4B_\ell$ and $v_\Gamma \le 1$, we have 
\[|\widehat{\omega}_{\mathcal{J}_k^c,\ell} - \omega_\ell| = \sqrt{v_\Gamma}\,|Q_{2,\mathcal{J}_k^c,\ell} - B_\ell|/(\sqrt{Q_{2,\mathcal{J}_k^c,\ell}} + \sqrt{B_\ell}) \le (2/\sigma_{\min})|Q_{2,\mathcal{J}_k^c,\ell} - B_\ell|.\] 
Applying Hoeffding's inequality \citep{hoeffding1963probability} to the i.i.d.\ variables $q_{i\ell}^2 \in [0,1]$ ($i \in \mathcal{J}_k^c$) at deviation $\frac{1}{2}\sqrt{(\log n_k)/n_k}$ shows that the conditional probability that the two cutoffs differ by more than $h = z_{1-u_k}\eta_{n_k}/\sqrt{n_k}$ is at most $2/\sqrt{n_k}$, where
\[
  \eta_{n_k}=\frac{1}{\sigma_{\min}}\sqrt{\frac{\log n_k}{n_k}},
  \qquad \sigma_{\min}=\min_{j\in[M]}\sigma^\Gamma_j>0.
\]
\item $U$-statistics: For a kernel $h_\ell$ of fixed degree
$m$ with $|h_\ell|\le1$, write
$h_{\ell,1}(y)=\EE h_\ell(y,Y_{2\ell},\ldots,Y_{m\ell})$.
If $\sigma_\ell^2=m^2\Var\{h_{\ell,1}(Y_{1\ell})\}>0$, \eqref{eq:BE} holds with
$\beta=C_m\max_\ell\sigma_\ell^{-3}$, where $C_m$ depends only on $m$ \citep{callaert1978berry,chen2007nonlinear}.
The Gaussian signed-rank cutoff in~\eqref{eq:matched-rank-cutoff} is
the same for confirmation and planning, so $h=0$.
\end{enumerate}

\subsubsection{Proof of Theorem~\ref{thm:delta}}

Fix $k\in[K]$ and $\ell\in\calS_k$, and condition on $\calF_k$.
Write
\[
q(h) = \PP\left(|\tau^\star_{k,\ell} - \tau^{\calN}_{k,\ell}| > h \mid \calF_k\right).
\]
Whenever the cutoffs differ by at most $h$, it suffices for rejection if the test statistic reaches $\tau^{\calN}_{k,\ell} + h$. In the meantime, a rejection requires the statistic to reach $\tau^{\calN}_{k,\ell} - h$. Consequently,
\begin{align}
    \PP\left(T_{\calJ^c_k,\ell} \geq \tau^{\calN}_{k,\ell} + h \mid \calF_k\right) - q(h) \leq p_{k,\ell} \leq \PP\left(T_{\calJ^c_k,\ell} \geq \tau^{\calN}_{k,\ell} - h \mid \calF_k\right) + q(h).
\end{align}
Both endpoints are measurable with respect to $\calF_k$.
For either endpoint $t$, taking left limits in~\eqref{eq:BE} gives
\[
\left|
  \PP\!\left(T_{\calJ_k^c,\ell}\ge t \mid \calF_k\right)
  - \left\{1-\Phi\!\left(
      \frac{\sqrt{n_k}(t-\mu_\ell)}{\sigma_\ell}
    \right)\right\}
\right|
\le \frac{\beta}{\sqrt{n_k}}.
\]
By~\eqref{eq:pN}, the Gaussian tail at $\tau^{\calN}_{k,\ell}$ equals
$p^{\calN}_{k,\ell}$. Moving the cutoff by $h$ in either direction changes the standardized argument by $\sqrt{n_k}\,h/\sigma_\ell$.
Since the standard normal density is bounded by $1/\sqrt{2\pi}$, the Gaussian tail at either endpoint differs from $p^{\calN}_{k,\ell}$ by at most $\sqrt{n_k}\,h/(\sigma_\ell\sqrt{2\pi})$.
Substituting these bounds into the two inequalities above gives
\[
|p_{k,\ell}-p^{\calN}_{k,\ell}|
\le \frac{\beta}{\sqrt{n_k}}
   + \frac{\sqrt{n_k}\,h}{\sigma_\ell\sqrt{2\pi}}
   + q(h).
\]
If $\tau^\star_{k,\ell}=\tau^{\calN}_{k,\ell}$ almost surely for every $k \in [K]$ and $\ell \in [M]$, take $h=0$. Then $q(0)=0$, and summing over $\ell\in\calS_k$ gives
\[
\sum_{\ell\in\calS_k}|p_{k,\ell}-p^{\calN}_{k,\ell}|
\le \frac{\beta|\calS_k|}{\sqrt{n_k}}
\le \frac{\beta|\calS_k|}{\sqrt{n_K}}.
\]
Taking the maximum over $k$ and using the definition of $\delta_I$ in~\eqref{eq:eps-delta} yields
\[
\delta_I
\le \frac{2(K-1)\beta}{\sqrt{n_K}}\,
    \EE\!\left[\max_{k\in[K]}|\calS_k|\right].
\]
Since $K-1\le K$ and $|\calS_k|\le M$, this proves~\eqref{eq:delta-bound}.
\qed



\section{Additional details of outcome-wide analysis in matched designs}\label{app:matched-design}

\subsection{Exact sensitivity tests}\label{app:matched-exact}
In Section~\ref{sec:outcome}, we have shown how the proposed method can be applied to outcome-wide analysis in matched designs using Gaussian calibrated tests and p-value-based screening.
In this section, we formally define the exact test in our notation and show that Proposition~\ref{prop:eps-matched} still holds.

Let $S_i \in \{-1,1\}$ be independent signs with $\PP_S(S_i=1) = \kappa_{\Gamma}$, where $\PP_S$ and $\EE_S$ are over the signs only.
For nonnegative weights $w_i \geq 0$, let $\calA(w)=\{\sum_i w_i s_i:s_i\in\{-1,1\}\}$ be the set of attainable sums.
Define
\[
c_\Gamma(w,u)=\min\left\{s\in\calA(w):\PP_S\!\left(\sum_i w_iS_i\ge s\right)\le u\right\},
\]
with $\min\varnothing=+\infty$.
For the Huber test, recall that $q_{i\ell} = \min\{|Y_{i\ell}|/c_{\ell}, 1\}$; for the signed-rank test, the rank $r$ has weight $r-1$.
The exact rejection cutoffs take the following forms for the Huber and signed-rank tests, respectively:
\[
 \tau^{\star,H,\mathrm{exact}}_{k,\ell}
 =\frac{c_\Gamma((q_{i\ell})_{i\in\calJ_k^c},u_k)}{n_k},
 \qquad
 \tau^{\star,U,\mathrm{exact}}_{k,\ell}
 =\frac{c_\Gamma((0,1,\ldots,n_k-1),u_k)}{\binom{n_k}{2}}.
\]

\subsection{Screening hypotheses via Sens-Val}
\label{app:matched-sensval}
Recall notations in Section~\ref{sec:matched-power}.
On a set $A$ of $N$ pairs, the test at level $u$ rejects at $\Gamma$ when
\begin{align}
T^H_{A,\ell}\ \ge\ b_\Gamma\,Q_{1,A,\ell}+z_{1-u}\sqrt{v_\Gamma\,Q_{2,A,\ell}/N}.
\label{eq:sv-test}
\end{align}
The Sens-Val screen introduced by \citet{bekerman2024planning} 
uses the pilot to construct a predictive upper bound for the transformed sensitivity value on the unseen confirmatory sample and discards the 
outcomes whose predictive upper bound 
falls below $\kappa_\Gamma$.
Let $\hat\kappa_{k,\ell}$ denote the transformed pilot sensitivity value at significance level $\alpha_{\rm screen}$.
For a candidate pilot sensitivity value $\kappa$,
let $H_{k,\ell}(\kappa)$ denote the upper predictive bound
computed using the pilot sample.

To simplify notation, write $\hat\kappa=\hat\kappa_{k,\ell}$ and $Q_r=Q_{r,\calJ_k,\ell}$ for $r=1,2$.
For the Huber test, let $T=T^H_{\calJ_k,\ell}$.
For the signed-rank test, let $T=T^U_{\calJ_k,\ell}$ and take $Q_1=1$ and $Q_2=2(2m_k-1)/\{3(m_k-1)\}$.
If $Q_1=0$, we discard the outcome.
Otherwise, the transformed pilot sensitivity value $\hat\kappa$ is obtained by equating the pilot statistic to its Gaussian cutoff at level $\alpha_{\rm screen}$.
Since $b_\Gamma=2\kappa_\Gamma-1$ and $v_\Gamma=4\kappa_\Gamma(1-\kappa_\Gamma)$, we have
\begin{align}
 T&=F(\hat\kappa),\ncsep{\qquad}
 F(q)=(2q-1)Q_1
 +2z_{1-\alpha_{\rm screen}}
 \sqrt{\frac{q(1-q)Q_2}{m_k}}.
 \label{eq:sv-inversion}
\end{align}
We take the solution on the increasing branch of $F$ on $[0,1]$, using one-sided limits at $T=\pm Q_1$.

The upper predictive bound is given by
\begin{align}
H_{k,\ell}(\kappa)
=\kappa
+\frac{Q_2^{1/2}}{Q_1}\bigg(\frac{z_{1-\alpha_{\rm screen}}}{\sqrt{m_k}}-\frac{z_{1-u_k}}{\sqrt{n_k}}\bigg)\sqrt{\kappa(1-\kappa)}
+z_{1-\alpha_{\rm cov}}\,\hat\sigma^\kappa_{k,\ell}\bigg(\frac1{m_k}+\frac1{n_k}\bigg)^{1/2}.
\label{eq:sv-H}
\end{align}
At $\kappa=\hat\kappa$, the first two terms approximate the transformed sensitivity value of the $n_k$ confirmatory pairs at the Bonferroni level $u_k$, if their statistic and magnitudes match those of the pilot.
The last term is a one-sided predictive margin at level $\alpha_{\rm cov}$ for the errors in the pilot and confirmatory sensitivity values, where $\hat\sigma^\kappa_{k,\ell}$ estimates the standard deviation of $\sqrt{m_k}\,\hat\kappa$ by the delta method:
\begin{align*}
 \hat\sigma^\kappa_{k,\ell}
 &=\frac{2\{\hat\kappa(1-\hat\kappa)Q_2\}^{1/2}}
 {|F'(\hat\kappa)|},\ncsep{\qquad}
 F'(q)=2Q_1
 +z_{1-\alpha_{\rm screen}}(1-2q)
 \sqrt{\frac{Q_2}{m_kq(1-q)}}.
\end{align*}
The numerator is the standard deviation of $\sqrt{m_k}\,T$ under the working model in which, conditional on the magnitudes, the signs are independent and positive with probability $\hat\kappa$.
The denominator follows from differentiating~\eqref{eq:sv-inversion}.
At $\hat\kappa=0$ or $1$, we use the limiting value $\hat\sigma^\kappa_{k,\ell}=0$.

The screen selects outcome $\ell$ when $H_{k,\ell}(\hat\kappa_{k,\ell})\ge\kappa_\Gamma$.
Holding the pilot-estimated coefficients fixed, suppose that $H_{k,\ell}$ is strictly increasing and crosses $\kappa_\Gamma$ on the relevant range.
Define $\kappa_{k,\ell}^{\rm SV} =H_{k,\ell}^{-1}(\kappa_\Gamma)$ and $\Gamma_{k,\ell}^{\rm SV}
=\kappa_{k,\ell}^{\rm SV}/(1-\kappa_{k,\ell}^{\rm SV})$.
If the pilot sensitivity value is also increasing within the relevant range of the pilot statistic, this rule is equivalent to $T_{\mathcal J_k,\ell}\ge\tilde\tau_{k,\ell}^{\rm UPB}$.
Under Gaussian calibration, its threshold is obtained from~\eqref{eq:matched-raw-screen} by replacing $\Gamma$ with $\Gamma_{k,\ell}^{\rm SV}$:
\begin{align}
\tilde\tau_{k,\ell}^{H,\rm UPB}
=b_{\Gamma_{k,\ell}^{\rm SV}}Q_{1,\mathcal J_k,\ell}
\nbrk+z_{1-\alpha_{\rm screen}}
\sqrt{\frac{v_{\Gamma_{k,\ell}^{\rm SV}}Q_{2,\mathcal J_k,\ell}}{m_k}},\qquad 
\tilde\tau_{k,\ell}^{U,\rm UPB}
=b_{\Gamma_{k,\ell}^{\rm SV}}
\nbrk+z_{1-\alpha_{\rm screen}}
\sqrt{v_{\Gamma_{k,\ell}^{\rm SV}}
\frac{2(2m_k-1)}{3m_k(m_k-1)}}.
\end{align}

\section{Proofs of Propositions~\ref{prop:eps-matched}--\ref{prop:pch}}
\label{app:proof-examples}


\subsection{Preliminaries}\label{app:gain-prelim}

For $B\subseteq[I]$ with $s=|B|\ge2$, let $x_{B,\ell}$, $\delta_\ell$ and $\sigma_\ell$ denote the centered statistic computed with $B$, 
population margin and scale in the table below.
\begin{center}
\ifnarrowcol\small\setlength{\tabcolsep}{2pt}\fi
\renewcommand{\arraystretch}{1.12}
\begin{tabular}{@{}lccc@{}}
\toprule
Test & $x_{B,\ell}$ & $\delta_\ell$ & $\sigma_\ell$\\
\midrule
Huber & $\bar\xi^\Gamma_{B,\ell}$ & $\mu^\Gamma_\ell$ & $\sigma^\Gamma_\ell$\\
Signed rank & $T^U_{B,\ell}-b_\Gamma$ & $\mu^U_\ell-b_\Gamma$ & $\sigma^U_\ell$\\
Gaussian means & $T_{B,\ell}$ & $\theta_\ell$ & $1$\\
Partial conjunction & $\min_j\bar X_{B,j\ell}$ & $\min_j\mu_{j\ell}$ & $1$\\
\bottomrule
\end{tabular}
\end{center}
For partial conjunction, the prior is fitted to the full vector of study means.
When simulating future pilots from the model fitted at step $k$, we hold the prior $\hat G_k$ and the scales $\hat\sigma_{k,\ell}$ fixed.
For the Huber test, we fit the prior to the centered means $\bar\xi^\Gamma_{\calJ_k,\ell}$ while holding $Q_{1,\calJ_k,\ell}$ and $Q_{2,\calJ_k,\ell}$ fixed.

\subsection{Joint proof of Propositions~\ref{prop:eps-matched}--\ref{prop:pch}}\label{app:gain-proof}
\label{app:proof-matched}\label{appendix:proof-gaussian-pch}

We prove Propositions~\ref{prop:eps-matched}--\ref{prop:pch} 
by contradiction. Assume for the purpose of contradiction that 
one of the propositions fails. Then we take $c_1 = c_2 =r$, 
for successive integers $r \rightarrow \infty$.
For each $r$, we can then find a counterexample such that 
$I \ge r$ and $\max_k |m_k/I - t_k| \le 1/r$, 
\$ 
\delta_{\ell_0} >0,~
d_I \sqrt{N_I} \ge r,~ 
\min_{\ell \neq \ell_0} \frac{|\delta_\ell|}{d_I} \ge r,
\$
and $\EE[R_{\hat \tau}] \le \max_{k\in[K]}\EE[R_k]$.
We further define
\begin{align*}
 A&=\sqrt I\,d_I/\sigma_{\ell_0},\ncsep{\qquad}
 L(t)=\exp(-tA^2/2).
\end{align*}
Since $\sigma_{\ell_0}$ is bounded above, 
we have for the counterexample sequence (indexed by $r$) that
\begin{align}
 &A\to\infty,\ncsep{\qquad}
 \min_{\ell\ne\ell_0}|\delta_\ell|/d_I\to\infty.
 \label{eq:gain-sequence}
\end{align}
We will show that along any such sequence, AdaPlan eventually achieves strictly more expected rejections than every fixed split, yielding a contradiction.

We  define
\begin{align*}
 &\calP=\{\ell\ne\ell_0:\delta_\ell>0\},\qquad b=|\calP|,\ncsep{\qquad}
 \Delta_I=\frac{\sqrt{N_I}}{2}\min_{\ell\ne\ell_0}|\delta_\ell|.
\end{align*}
Then $\Delta_I/A\to\infty$ by~\eqref{eq:gain-sequence}, since $N_I/I$ and $\sigma_{\ell_0}$ are bounded away from zero.

Let $p_{\calJ_k^c,\ell}$ denote the $p$-value based on $\calJ_k^c$ alone, defined even if $\ell\notin\calS_k$.
For split $k$, outcome $\ell$ and confirmation level $u\in[\alpha/M,\alpha]$, define
\[
 E=
 \begin{cases}
 \{\ell\in\calS_k\}, & B=\calJ_k,\\
 \{p_{\calJ_k^c,\ell}\le u\}, & B=\calJ_k^c.
 \end{cases}
\]
For $\ell_0$, let $H_k$ be the screening event and $E_k$ the confirmation event at the fixed level $\alpha/(b+1)$.
Write
\begin{align*}
 &H_k=\{\ell_0\in\calS_k\},\ncsep{\qquad}
 E_k=\{p_{\calJ_k^c,\ell_0}\le\alpha/(b+1)\},\\
 &Z_k=\sqrt{m_k}\,x_{\calJ_k,\ell_0},\ncsep{\qquad}
 q_k=\PP(H_k^c),\qquad p_k=\PP(E_k).
\end{align*}

\begin{lemma}[Screening and confirmation]\label{lem:gain-thresholds}
There is a constant $B_0>0$ such that, for both choices of $B$ and all $k,\ell,u$,
\begin{align}
 &\{\sqrt s\,x_{B,\ell}>B_0\}\subseteq E
 \nbrk\subseteq\{\sqrt s\,x_{B,\ell}\ge-B_0\}.
 \label{eq:gain-cutoffs}
\end{align}
For the Huber screen, assume $Q_1\ge\sigma_{\min}^2/8$ on the observed pilot.
\end{lemma}

\begin{lemma}[Sampling probabilities]\label{lem:gain-sampling}
For any fixed $B$, $\ell\in[M]$ and $v>0$,
\begin{align}
 \PP\{\sqrt s\,|x_{B,\ell}-\delta_\ell|>v\}&\le Ce^{-cv^2}.
 \label{eq:gain-concentration}
\end{align}
where $c,C>0$ are uniform in $I,B,\ell$ and $v$.
Under~\eqref{eq:gain-sequence}, for each $k\in[K]$,
\begin{align}
 &q_k=L(t_k+o(1)),\ncsep{\qquad}
 \PP(Z_k\le\sqrt A)=L(t_k+o(1)),\ncsep{\qquad}
 1-p_k=L(1-t_k+o(1)),
 \label{eq:gain-tails}
\end{align}
where we recall that $t_k = \lim_{I\rightarrow \infty} m_k/I$
denotes the limiting pilot fraction of split $k$.
\end{lemma}

\begin{lemma}[Stopping decisions]\label{lem:gain-stopping}
Under~\eqref{eq:gain-sequence}, with probability $1-o(L(2))$, for every $k<K$,
\begin{align}
 &H_k^c\ \Longrightarrow\ \hat D_k<\hat C_k,\ncsep{\qquad}
 Z_k>\sqrt A\ \Longrightarrow\ \hat D_k>\hat C_k.
 \label{eq:gain-stopping}
\end{align}
\end{lemma}

\paragraph{Rejection sets at the fixed splits}
Assume~\eqref{eq:gain-sequence}.
Fix $\ell\ne\ell_0$ and $B\in\{\calJ_k,\calJ_k^c\}$.
Since $s\ge N_I$ and $\Delta_I>B_0$ for large $I$,
\begin{align*}
 &|x_{B,\ell}-\delta_\ell|\le|\delta_\ell|/2
 \quad\Longrightarrow\quad\nbrk
 \begin{cases}
 \sqrt s\,x_{B,\ell}\ge\Delta_I>B_0 &\text{if }\delta_\ell>0,\\
 \sqrt s\,x_{B,\ell}\le-\Delta_I<-B_0 &\text{if }\delta_\ell<0.
 \end{cases}
\end{align*}
Thus $\ind\{E\}=\ind\{\ell\in\calP\}$ by Lemma~\ref{lem:gain-thresholds}, even at $u_k=\alpha/(|\calS_k|\vee1)$.
Define
\begin{align*}
 \calA&=\bigcap_{k=1}^K
 \big\{\calS_k\setminus\{\ell_0\}
 =\calR_k\setminus\{\ell_0\}=\calP\big\}.
\end{align*}
By~\eqref{eq:gain-concentration} and a union bound over 
$k\in[K]$, $B\in \{\calJ_k,\calJ_k^c\}$, and $\ell\ne\ell_0$,
\[
 \PP(\calA^c)\le 2CMK e^{-c\Delta_I^2}=o(L(2)).
\]
On $\calA$, $|\calS_k|=b+\ind\{H_k\}$ for every $k$.
Hence $u_k=\alpha/(b+1)$ whenever $H_k$ occurs, and
\begin{align*}
 R_k&=b+\ind\{H_k\}\ind\{p_{\calJ_k^c,\ell_0}\le u_k\}
 \nbrk=b+\ind\{H_k\}\ind\{E_k\}.
\end{align*}

\paragraph{Expected rejections at a stopping time}
For any $\tau\in\calT$, the event $\{\tau=k\}\cap H_k$ belongs to $\calF_k$.
Since $E_k$ depends only on the independent sample $\calJ_k^c$,
\[
 \PP(\tau=k,H_k,E_k)=\PP(\tau=k,H_k)\,p_k.
\]
The bound $|R_\tau-b-\ind\{H_\tau\}\ind\{E_\tau\}|\le M\ind\{\calA^c\}$ therefore gives
\begin{align}
 \EE R_\tau&=b+\sum_{k=1}^K p_k\PP(\tau=k,H_k)+o(L(2))
 \nbrk=b+\EE[p_\tau\ind\{H_\tau\}]+o(L(2)).
 \label{eq:gain-reward}
\end{align}

\paragraph{Comparison with a fixed split}
On the event in Lemma~\ref{lem:gain-stopping}, the stopping rule~\eqref{eq:stop-hat} gives
\begin{align*}
 &H_{\hat\tau}^c\subseteq\{\hat\tau=K\}\cap H_K^c,\ncsep{\qquad}
 \{\hat\tau>k\}\subseteq\{Z_k\le\sqrt A\}\quad(k<K).
\end{align*}
The first inclusion implies $\EE[p_{\hat\tau}\ind\{H_{\hat\tau}^c\}]\le p_K q_K+o(L(2))$.
By~\eqref{eq:gain-reward},
\begin{align}
 \EE R_{\hat\tau}-\EE R_k
 &=p_k q_k-\EE[p_{\hat\tau}\ind\{H_{\hat\tau}^c\}]
 \nbrk+\EE[p_{\hat\tau}-p_k]+o(L(2))\notag\\
 &\ge p_k q_k-p_K q_K
 \nbrk+\EE[p_{\hat\tau}-p_k]-o(L(2)).
 \label{eq:gain-comparison}
\end{align}

\paragraph{Splits $k<K$}
By~\eqref{eq:gain-tails}, $q_K=o(q_k)$ and $p_1>\cdots>p_K$ for all large $I$.
Thus $p_{\hat\tau}<p_k$ only if $\hat\tau>k$, and
\begin{align*}
 p_k-\EE p_{\hat\tau}
 &\le (p_k-p_K)\PP(\hat\tau>k)\\
 &\le (1-p_K)\{\PP(Z_k\le\sqrt A)
 \nbrk+o(L(2))\}\\
 &=L(1-t_K+t_k+o(1))=o(q_k),
\end{align*}
where the last equality uses $t_K<1$.
As $p_k\to1$, \eqref{eq:gain-comparison} gives
\[
 \EE R_{\hat\tau}-\EE R_k\ge(1-o(1))q_k>0.
\]

\paragraph{Split $K$}
At $k=K$ the screening terms in~\eqref{eq:gain-comparison} cancel.
By~\eqref{eq:gain-tails} and Lemma~\ref{lem:gain-stopping},
\[
 \PP(\hat\tau>1)\le\PP(Z_1\le\sqrt A)+o(L(2))=o(1).
\]
Since $p_{\hat\tau}\ge p_K$ and $1-p_1=o(1-p_K)$,
\begin{align*}
 \EE R_{\hat\tau}-\EE R_K
 &\ge(p_1-p_K)\PP(\hat\tau=1)-o(L(2))
 \nbrk=(1-o(1))(1-p_K)>0.
\end{align*}
This contradicts the construction of the sequence and completes the proof.

\qed

\subsection{Proof of Lemma~\ref{lem:gain-thresholds}}

We first bound the screening and confirmatory cutoffs for all four tests under Gaussian calibration.
For matched pairs, we then verify~\eqref{eq:gain-cutoffs} for exact confirmation and Sens-Val screening.

\paragraph{Gaussian calibration}
Let $z=z_{1-\alpha_{\rm screen}}$ for screening and $z=z_{1-u}$ for confirmation.
For Gaussian means and partial conjunction, the cutoff for $\sqrt s\,x_{B,\ell}$ is $z$.
For Huber and signed rank, respectively, multiply $z$ by
\begin{align*}
 &\sqrt{v_\Gamma Q_{2,B,\ell}}\le1,\ncsep{\qquad}
 \sqrt s\,\omega_s=\sqrt{\frac{2v_\Gamma(2s-1)}{3(s-1)}}\le\sqrt2.
\end{align*}
Since $|z|\le z_{1-\alpha/M}$, all cutoffs have absolute value at most $\sqrt2\,z_{1-\alpha/M}$.
This includes the Huber planning cutoff based on the pilot.
When all Huber weights vanish, $x_{B,\ell}=0$ and~\eqref{eq:gain-cutoffs} holds for either decision.

\paragraph{Exact confirmation}
Use $w_i=q_{i\ell}$ for Huber and $w_i=2(r_{i\ell}-1)/(s-1)$ for signed rank.
Given the magnitudes, the reference signs $S_i$ in Appendix~\ref{app:matched-exact} give
\begin{align*}
 &Z=s^{-1/2}\sum_{i\in B}w_i(S_i-b_\Gamma),\ncsep{\qquad}
 \EE_S [Z]=0,\qquad \EE_S [Z^2]=\frac{v_\Gamma}{s}\sum_{i\in B}w_i^2\le2,
\end{align*}
where $\PP_S$ and $\EE_S$ are over the signs only.
The exact $p$-value is $\PP_S(Z\ge\sqrt s\,x_{B,\ell})$.
Increase $B_0$ so that $2/B_0^2<\alpha/M$.
Chebyshev's inequality gives
\begin{align*}
 \PP_S(Z\ge B_0)&\le 2/B_0^2<u,\ncsep{\qquad}
 \PP_S(Z\ge-B_0)\ge1-2/B_0^2>u.
\end{align*}
Monotonicity of the upper tail gives~\eqref{eq:gain-cutoffs}.

\paragraph{Sens-Val screening}
We adopt the notation of Appendix~\ref{app:matched-sensval} and suppress the indices $k$ and $\ell$.
Write $m=m_k$, $n=n_k$, $x=x_{\calJ_k,\ell}=T-b_\Gamma Q_1$, $q=\hat\kappa$ and $\hat\sigma^\kappa=\hat\sigma^\kappa_{k,\ell}$.
For $u\in[\alpha/M,\alpha]$, we write $H^{(u)}(\kappa)$ for the right-hand side of~\eqref{eq:sv-H} with $u_k$ replaced by $u$, suppressing the indices $k$ and $\ell$.
We need only consider $Q_1>0$.

Differentiating $F$ in~\eqref{eq:sv-inversion} and using $F(q)=T$ gives
\begin{align*}
 F'(q)&=\frac{Q_1-(2q-1)T}{2q(1-q)}
 \nbrk\ge\frac{2Q_1}{1+|2q-1|}\ge Q_1,
\end{align*}
since $|T|\le Q_1$.
It follows that
\[
 Q_1\hat\sigma^\kappa
 =\frac{2Q_1\sqrt{q(1-q)Q_2}}{F'(q)}
 \le\sqrt{Q_2}.
\]
At the endpoints we use one-sided limits.
Substituting $T=F(q)$ into~\eqref{eq:sv-H} cancels the pilot quantile and gives
\begin{align*}
 2Q_1\{H^{(u)}(q)-\kappa_\Gamma\}
 &\nbrk=x-2z_{1-u}\sqrt{q(1-q)Q_2/n}
 \nbrk+2Q_1 z_{1-\alpha_{\rm cov}}\hat\sigma^\kappa\sqrt{1/m+1/n}\\
 &=x+O(m^{-1/2}).
\end{align*}
As $Q_2\le2$ and $m/n$ is bounded, we can choose $B_0$ so the remainder is at most $B_0/\sqrt m$ in absolute value for every $u$.
The rule $\ell\in\calS_k\iff H^{(u)}(q)\ge\kappa_\Gamma$ now gives~\eqref{eq:gain-cutoffs}.

On fitted paths, clipping $T$ to $[-Q_1,Q_1]$ before inversion clips $x$ to
\[
 [-(1+b_\Gamma)Q_1,\,(1-b_\Gamma)Q_1].
\]
Here $Q_1=1$ for signed rank and $Q_1\ge\sigma_{\min}^2/8$ for Huber by hypothesis.
Thus $(1-b_\Gamma)Q_1>B_0/\sqrt m$ for all large $I$, so clipping preserves both inequalities in~\eqref{eq:gain-cutoffs}.
\qed

\subsection{Proof of Lemma~\ref{lem:gain-sampling}}

We first prove the concentration bound~\eqref{eq:gain-concentration} for all outcomes.
The three rates in~\eqref{eq:gain-tails} for $\ell_0$ all follow from one lower-tail estimate.
In the Gaussian examples, we obtain this estimate directly from the normal distribution.
For matched pairs, we analyze the linear term and bound the remainder for signed ranks.

\paragraph{Concentration}
For Gaussian means, the left side of~\eqref{eq:gain-concentration} equals $2\Phi(-v)$.
For partial conjunction,
\begin{align*}
 &\PP\{\sqrt s\,|x_{B,\ell}-\delta_\ell|>v\}
 \nbrk\le\PP\{\sqrt s\max_j|\bar X_{B,j\ell}-\mu_{j\ell}|>v\}
 \nbrk\le2J\Phi(-v).
\end{align*}
Replacing one pair changes the Huber average by at most $2/s$ and the signed-rank statistic by at most $2(s-1)/\binom s2=4/s$.
Both centered statistics have mean $\delta_\ell$, so the bounded differences inequality gives~\eqref{eq:gain-concentration}.

\paragraph{Lower tail for $\ell_0$}
For $s/I\to t\in(0,1)$ and any deterministic $a_I=o(A)$, we show that
\begin{align}
 \PP(\sqrt s\,x_{B,\ell_0}\le a_I)&=L(t+o(1)).
 \label{eq:gain-md}
\end{align}
To deduce~\eqref{eq:gain-tails}, take $E=H_k$ for $B=\calJ_k$ and $E=E_k$ for $B=\calJ_k^c$.
By Lemma~\ref{lem:gain-thresholds},
\begin{align*}
 &\PP(\sqrt s\,x_{B,\ell_0}\le-B_0-1)
 \nbrk\le\PP(E^c)\le\PP(\sqrt s\,x_{B,\ell_0}\le B_0).
\end{align*}
Apply~\eqref{eq:gain-md} at both endpoints for $q_k$ and $1-p_k$, and at $a_I=\sqrt A$ for $\PP(Z_k\le\sqrt A)$.

\paragraph{Gaussian data}
Take $J=1$ for Gaussian means.
For partial conjunction at least one study has mean $d_I$ and every study has mean at least $d_I$.
Hence
\begin{align*}
 &\Phi(a_I-\sqrt s\,d_I)\le\PP(\sqrt s\,x_{B,\ell_0}\le a_I)
 \nbrk\le J\Phi(a_I-\sqrt s\,d_I).
\end{align*}
Both bounds give~\eqref{eq:gain-md} since $\sqrt s\,d_I/A\to\sqrt t$.

\paragraph{Matched pairs}
Write $\sigma=\sigma_{\ell_0}$ and suppress the outcome index.
Since $M\ge2$ and $|\delta_\ell|\le2$, \eqref{eq:gain-sequence} implies $d_I\to0$.
For the cutoff in~\eqref{eq:gain-md}, set
\begin{align*}
 z&=\frac{d_I-a_I/\sqrt s}{\sigma}\to0,\ncsep{\qquad}
 \sqrt s\,z\sim\sqrt t\,A\to\infty.
\end{align*}
For both tests, write
\begin{align*}
 \frac{d_I-x_{B,\ell_0}}{\sigma}
 &=\bar W_s+R_s,\qquad \bar W_s=\frac1s\sum_{i\in B}W_i,\\
 W_i&=
 \begin{cases}
 (d_I-\xi_i^\Gamma)/\sigma &\text{for Huber},\\
 2\{\mu^U-g(Y_i)\}/\sigma &\text{for signed rank}.
 \end{cases}
\end{align*}
We need to bound $\PP(\bar W_s+R_s\ge z)$.
The remainder $R_s$ is zero for Huber.

\emph{The linear term.}
The $W_i$ are independent and identically distributed, with mean zero, variance one and a uniform bound on $|W_i|$.
We show that whenever $u\to0$ and $\sqrt s\,u\to\infty$,
\[
 \log\PP(\bar W_s\ge u)\sim -su^2/2.
\]
Write $\Lambda(v)=\log\EE e^{vW_i}=v^2/2+O(|v|^3)$.
Markov's inequality gives the upper bound
\begin{align*}
 \PP(\bar W_s\ge u)
 &\le \exp\{s\Lambda(u)-su^2\}
 \nbrk=\exp\{-su^2/2+o(su^2)\}.
\end{align*}
For the lower bound, we change measure so that the mean of $\bar W_s$ lies just above $u$.
Set
\begin{align*}
 &\Lambda'(v)=u+2/\sqrt s,\ncsep{\qquad}
 \frac{d\PP_v}{d\PP}=\exp\{sv\bar W_s-s\Lambda(v)\}.
\end{align*}
Since $\Lambda'(0)=0$ and $\Lambda''(v)=1+O(|v|)$ near zero, this equation has a solution $v\sim u$.
Under $\PP_v$,
\begin{align*}
 &\EE_v\bar W_s=u+2/\sqrt s,\ncsep{\qquad}
 \Var_v(\bar W_s)=\Lambda''(v)/s\le 2/s.
\end{align*}
Chebyshev's inequality gives $\PP_v(u\le\bar W_s\le u+4/\sqrt s)\ge1/2$.
On this interval, $d\PP/d\PP_v$ is smallest at the right endpoint, so
\begin{align*}
 \PP(\bar W_s\ge u)
 &\ge \tfrac12\exp\{s\Lambda(v)-sv(u+4/\sqrt s)\}
 \nbrk=\exp\{-su^2/2+o(su^2)\}.
\end{align*}
Taking $u=z$ proves~\eqref{eq:gain-md} for Huber.

\emph{The signed-rank remainder.}
Subtracting the linear term gives
\begin{align*}
 R_s&=-\frac{1}{\sigma\binom s2}\sum_{i<j:\,i,j\in B}h_2(Y_i,Y_j),\\
 h_2(y,y')&=\sign(y+y')-g(y)-g(y')+\mu^U.
\end{align*}
For even $p\le s$, expand $\EE R_s^p$.
A product has expectation zero if any index occurs only once, since $\EE[h_2(Y_i,Y_j)\mid Y_i]=0$.
The other products use at most $p$ distinct indices.
We can choose $v$ indices in $\binom sv$ ways and assign them to the $2p$ positions in at most $v^{2p}$ ways.
Since $|h_2|\le4$,
\begin{align*}
 \EE|R_s|^p
 &\le\left(\frac{4}{\sigma\binom s2}\right)^p\sum_{v=1}^p\binom sv v^{2p}
 \nbrk\le\left(\frac{Cp}{s}\right)^p,
\end{align*}
where $\binom sv\le(es/v)^v\le(es/p)^p$ for $v\le p$.
Fix $0<\epsilon<1$ and take an even integer $p\sim sz^2$.
By Markov's inequality, for any fixed $D>0$,
\begin{align*}
 r_s&=\PP(|R_s|>\epsilon z)
 \nbrk\le\left(\frac{Cp}{s\epsilon z}\right)^p=o(L(D)),
\end{align*}
since $p/(sz)\sim z\to0$ and $p\sim tA^2$.
On $|R_s|\le\epsilon z$, we have $(1-\epsilon)z\le z-R_s\le(1+\epsilon)z$.
Hence
\begin{align*}
 &\PP\{\bar W_s\ge(1+\epsilon)z\}-r_s
 \nbrk\le\PP(\bar W_s+R_s\ge z)
 \nbrk\le\PP\{\bar W_s\ge(1-\epsilon)z\}+r_s.
\end{align*}
The two outer probabilities are $L(t(1+\epsilon)^2+o(1))$ and $L(t(1-\epsilon)^2+o(1))$, respectively.
Letting $\epsilon\downarrow0$ proves~\eqref{eq:gain-md} for signed rank.
\qed

\subsection{Proof of Lemma~\ref{lem:gain-stopping}}

Fix $k<K$.
In this proof, $\hat\PP_k$ and $\hat\EE_k$ are always conditional on $\calF_k$.
Let $\eta\ge k$ be a stopping time based on the pilots simulated from the model fitted at $k$.
By~\eqref{eq:snell-hat},
\begin{align*}
 \hat D_k&=\hat D_k^{(k)},\ncsep{\qquad}
 \hat C_k=\sup_{\eta>k}\hat\EE_k[\hat D_\eta^{(k)}].
\end{align*}
On $H_k^c$, it suffices to show that waiting until $K$ gives more expected rejections than stopping at $k$.
On $\{Z_k>\sqrt A\}$, we must compare stopping at $k$ with every $\eta>k$.
We first show that the outcomes other than $\ell_0$ contribute $b+O(e^{-c\Delta_I^2})$ to either choice.

\paragraph{The observed pilot}
Write $m=m_k$ and $v_\ell=\hat\sigma_{k,\ell}$.
We multiply all pilot means and posterior draws by $\sqrt m$.
Taking $J=1$ for scalar tests, define
\begin{align*}
 y_\ell&=
 \begin{cases}
  \sqrt m\,(\bar X_{\calJ_k,a\ell})_{a=1}^J &\text{for partial conjunction},\\
  \sqrt m\,x_{\calJ_k,\ell} &\text{otherwise}.
 \end{cases}
\end{align*}
For signed rank we subtract $b_\Gamma$ before rescaling, as in Section~\ref{sec:matched-power}.
Let $h(u)=\min_{a\in[J]}u_a$, so $h(y_\ell)=\sqrt m\,x_{\calJ_k,\ell}$ and $h(y_{\ell_0})=Z_k$.
The population margins satisfy
\begin{align*}
 &\sqrt m\,d_I=O(A),\ncsep{\qquad}
 \sqrt m\,|\delta_\ell|\ge2\Delta_I\quad(\ell\ne\ell_0).
\end{align*}
Since $\Delta_I/A\to\infty$, \eqref{eq:gain-concentration} gives, for a sufficiently large constant $B_1$,
\begin{align}
 &|Z_k|\le B_1 A,\ncsep{\qquad}
 \sign(\delta_\ell)h(y_\ell)\ge\Delta_I\quad(\ell\ne\ell_0)
 \label{eq:gain-pilot}
\end{align}
with probability $1-o(L(2))$.

\emph{Pilot scales.}
Increasing $B_1$ if necessary, we also have
\[
 B_1^{-1}\le v_\ell\le B_1\qquad(\ell\in[M])
\]
except with probability $o(L(2))$.
For Gaussian data $v_\ell=1$.
For Huber the scores are bounded and $v_\ell\ge\sigma_0$.
For Huber with Sens-Val, Hoeffding's inequality gives the additional bound
\begin{align*}
 &\EE q_{i\ell}\ge\EE q_{i\ell}^2\ge(\sigma_\ell^\Gamma)^2/4
 \nbrk\ \Longrightarrow\
 \PP(Q_{1,\calJ_k,\ell}<\sigma_{\min}^2/8)\le e^{-cm}.
\end{align*}

For signed rank, put $g_i=g_\ell(Y_{i\ell})$.
Conditional on $Y_{i\ell}$, $\hat g_{i\ell}$ averages $m-1$ independent signs with mean $g_i$.
By Hoeffding's inequality,
\begin{align*}
 &\PP\left(\max_{i\in\calJ_k}|\hat g_{i\ell}-g_i|>\epsilon\right)
 \nbrk\le 2m e^{-(m-1)\epsilon^2/2}.
\end{align*}
When the maximum is at most $\epsilon$, we have $|\hat g_{i\ell}^2-g_i^2|\le2\epsilon$ as well.
Applying Hoeffding's inequality to the averages of $g_i$ and $g_i^2$ gives
\begin{align*}
 &4\widehat{\operatorname{Var}}_{i\in\calJ_k}(\hat g_{i\ell})
 \nbrk=4\Var(g_i)+O(\epsilon)=(\sigma_\ell^U)^2+O(\epsilon)
\end{align*}
except with probability $Ce^{-c_\epsilon m}$.
For small enough $\epsilon$ this gives $v_\ell\ge\sigma_{\min}/2$.
For both matched tests, $A^2=o(m)$, so these error probabilities are $o(L(2))$.

\paragraph{The fitted posterior}
Fix an observed pilot satisfying the preceding bounds.
Let $G$ be the fitted prior on the $\sqrt m$ scale and $\phi_v$ the $\calN(0,v^2I_J)$ density.
For a posterior draw $U_\ell$, write
\begin{align*}
 &\hat\PP_k(U_\ell\in du)=r_\ell(u)\,G(du),\ncsep{\qquad}
 r_\ell(u)=\frac{\phi_{v_\ell}(y_\ell-u)}
 {\int\phi_{v_\ell}(y_\ell-w)\,G(dw)}.
\end{align*}
At the maximizer in~\eqref{eq:npmle}, the derivative of the log likelihood toward a point mass at $u$ is nonpositive.
Hence
\begin{align*}
 &\sum_{\ell=1}^M\{r_\ell(u)-1\}\le0,\ncsep{\qquad}
 \int\sum_{\ell=1}^M r_\ell(u)\,G(du)=M.
\end{align*}
Thus the sum of the $r_\ell$ equals $M$ on the support of $G$ by continuity.
Since $r_\ell(y_\ell)\le M$,
\begin{align*}
 r_\ell(u)&=r_\ell(y_\ell)\exp\left(-\frac{\|u-y_\ell\|^2}{2v_\ell^2}\right)
 \nbrk\le M\exp\left(-\frac{\|u-y_\ell\|^2}{2B_1^2}\right).
\end{align*}
Integrating this bound gives
\begin{align}
 \hat\PP_k(\|U_\ell-y_\ell\|>r)&\le M e^{-r^2/(2B_1^2)}.
 \label{eq:gain-prior}
\end{align}

For $\ell_0$ we can strengthen~\eqref{eq:gain-prior} at the fixed radius $R=B_1\sqrt{2\log M}$.
At each $u$ in the support of $G$, some $r_\ell(u)\ge1$ and hence $\|u-y_\ell\|\le R$.
If $\|u-y_{\ell_0}\|>R$, then $\ell\ne\ell_0$ and~\eqref{eq:gain-pilot} gives
\begin{align*}
 \|u-y_{\ell_0}\|
 &\ge\|y_\ell-y_{\ell_0}\|-R
 \nbrk\ge |h(y_\ell)-Z_k|-R\\
 &\ge\Delta_I-B_1 A-R\ge\Delta_I/2
\end{align*}
for large $I$.
Applying~\eqref{eq:gain-prior} at $\Delta_I/2$ gives
\begin{align}
 \hat\PP_k(\|U_{\ell_0}-y_{\ell_0}\|>R)
 &\le M e^{-\Delta_I^2/(8B_1^2)}.
 \label{eq:gain-isolation}
\end{align}

\paragraph{Screening and confirmation at split $j$}
Write $y_{k,\ell}=y_\ell$ and let $y_{j,\ell}$ denote the simulated pilot on the same scale for $j>k$.
With $a_j=m/m_j$, \eqref{eq:future-pilot} gives
\begin{align}
 &y_{j,\ell}\mid U_\ell=u
 \nbrk\sim\calN\big(a_j y_\ell+(1-a_j)u,\ a_j(1-a_j)v_\ell^2 I_J\big).
 \label{eq:gain-transition}
\end{align}
For every $j\ge k$, Lemma~\ref{lem:gain-thresholds} and $m\le m_j$ imply
\begin{align*}
 &\{h(y_{j,\ell})>B_0\}\subseteq\{\ell\in\calS_j\}
 \nbrk\subseteq\{h(y_{j,\ell})\ge-B_0\}.
\end{align*}
The planning power at mean $u/\sqrt m$ is
\begin{align}
 &\pi_{j,\ell}^{(k)}(u)=\prod_{a=1}^J\Phi\left(\frac{\lambda_j u_a-c_{j,\ell}}{v_\ell}\right),\ncsep{\qquad}
 \lambda_j=\sqrt{n_j/m}.
 \label{eq:gain-power}
\end{align}
Here $c_{j,\ell}$ is the centered confirmatory cutoff at level $\alpha/(|\calS_j|\vee1)$ multiplied by $\sqrt{n_j}$.
The proof of Lemma~\ref{lem:gain-thresholds} gives $|c_{j,\ell}|\le B_0$ for every screen size.

\paragraph{Expected rejections under the fitted model}
Given the pilot through $j$ and the posterior draw $U_\ell$, the probability of rejecting $\ell$ is
\begin{align*}
 &\rho_{j,\ell}=\ind\{\ell\in\calS_j\}\pi_{j,\ell}^{(k)}(U_\ell),\ncsep{\qquad}
 \rho_j=\rho_{j,\ell_0}.
\end{align*}
With the prior and scales fixed at step $k$, the cumulative pilot mean is sufficient for $U_\ell$.
By~\eqref{eq:reward-hat} and $\{\eta=j\}\in\calF_j$,
\begin{align*}
 &\hat D_j^{(k)}=\hat\EE_k\left[\sum_{\ell=1}^M \rho_{j,\ell}\biggiven\calF_j\right],\ncsep{\qquad}
 \hat\EE_k[\hat D_\eta^{(k)}]=\hat\EE_k\sum_{\ell=1}^M\rho_{\eta,\ell}.
\end{align*}
To bound the contributions of $\ell\ne\ell_0$, let $\calB$ be the event that
\begin{align*}
 &\max_\ell\|U_\ell-y_\ell\|\le\Delta_I/4,\ncsep{\qquad}
 \max_{j\ge k,\,\ell}\|y_{j,\ell}-y_\ell\|\le\Delta_I/2.
\end{align*}
By~\eqref{eq:gain-prior}, the first inequality fails with probability at most $Ce^{-c\Delta_I^2}$ under the fitted model.
When it holds, the mean in~\eqref{eq:gain-transition} is within $\Delta_I/4$ of $y_\ell$.
A Gaussian tail bound and a union bound over $j,\ell$ therefore give $\hat\PP_k(\calB^c)\le Ce^{-c\Delta_I^2}$.

By~\eqref{eq:gain-pilot}, on $\calB$ we have for every $j\ge k$,
\begin{align*}
 \ell\in\calP&\ \Longrightarrow\
 h(y_{j,\ell})\ge\Delta_I/2,\quad h(U_\ell)\ge\Delta_I/2,\\
 \delta_\ell<0&\ \Longrightarrow\
 h(y_{j,\ell})\le-\Delta_I/2.
\end{align*}
Thus $\calS_j\setminus\{\ell_0\}=\calP$.
Since $\lambda_j\ge\lambda_K$ is bounded away from zero, \eqref{eq:gain-power} yields
\begin{align*}
 0\le b-\sum_{\ell\ne\ell_0}\rho_{j,\ell}
 &=\sum_{\ell\in\calP}\{1-\pi_{j,\ell}^{(k)}(U_\ell)\}
 \nbrk\le bJ\Phi(-c\Delta_I).
\end{align*}
On $\calB^c$ the absolute difference is at most $M$.
Consequently, for every $\eta\ge k$,
\begin{align}
 \hat\EE_k[\hat D_\eta^{(k)}]
 &=b+\hat\EE_k\rho_\eta+O(e^{-c\Delta_I^2}).
 \label{eq:gain-fitted}
\end{align}

\paragraph{Continuing on $H_k^c$}
Here $\rho_k=0$.
Taking $\eta=K$ in~\eqref{eq:gain-fitted} gives
\[
 \hat C_k-\hat D_k\ge\hat\EE_k\rho_K-Ce^{-c\Delta_I^2}.
\]
To bound $\hat\EE_k\rho_K$, fix $U_{\ell_0}=u$ with $\|u-y_{\ell_0}\|\le R$.
By~\eqref{eq:gain-pilot}, $h(u)\ge -B_1 A-R$.
In~\eqref{eq:gain-transition}, each coordinate at $K$ has mean at least $-CA$ and variance bounded away from zero.
Conditional independence gives
\begin{align*}
 \hat\PP_k(H_K\mid U_{\ell_0}=u)
 &\ge\hat\PP_k\{h(y_{K,\ell_0})>B_0\mid U_{\ell_0}=u\}
 \nbrk\ge\Phi(-CA)^J.
\end{align*}
By~\eqref{eq:gain-power}, $\pi_{K,\ell_0}^{(k)}(u)\ge\Phi(-CA)^J$ for every final screen size.
Multiplying the two bounds and integrating over the ball in~\eqref{eq:gain-isolation} gives
\begin{align*}
 \hat C_k-\hat D_k
 &\ge\Phi(-CA)^{2J}-Ce^{-c\Delta_I^2}
 \nbrk\ge e^{-C'A^2}-Ce^{-c\Delta_I^2}>0,
\end{align*}
since $\Delta_I/A\to\infty$.

\paragraph{Stopping on $\{Z_k>\sqrt A\}$}
For every $\eta>k$, $\rho_\eta\le\max_{j>k}\rho_j$ on each simulated path.
Thus~\eqref{eq:gain-fitted} gives
\begin{align*}
 \hat D_k-\hat C_k
 &\ge\hat\EE_k\left[\rho_k-\max_{j>k}\rho_j\right]-Ce^{-c\Delta_I^2}.
\end{align*}
Here $\ell_0\in\calS_k$ since $\sqrt A>B_0$ for large $I$.
Again fix $U_{\ell_0}=u$ with $\|u-y_{\ell_0}\|\le R$.
Then
\[
 \sqrt A-R<h(u)\le B_1 A+R.
\]
For $j>k$, the factor in~\eqref{eq:gain-power} at a coordinate attaining $h(u)$ is at most $\Phi(z)$, where
\[
 z=\frac{\lambda_{k+1}h(u)+B_0}{v_{\ell_0}}.
\]
At split $k$, every factor is at least $\Phi(z+1)$ for large $I$, since
\begin{align*}
 \frac{\lambda_k h(u)-B_0}{v_{\ell_0}}-z
 &=\frac{(\lambda_k-\lambda_{k+1})h(u)-2B_0}{v_{\ell_0}}
 \nbrk\to\infty.
\end{align*}
Here $\lambda_k-\lambda_{k+1}$ is bounded away from zero by the fixed grid.
It follows from~\eqref{eq:gain-power} that
\begin{align*}
 \rho_k-\max_{j>k}\rho_j
 &\ge \Phi(z+1)^J-\Phi(z)\\
 &\ge \Phi(-z)-J\Phi(-z-1).
\end{align*}
To compare the two tails, write
\begin{align*}
 \Phi(-z-1)&=\int_z^\infty e^{-t-1/2}\phi(t)\,dt
 \nbrk\le e^{-z-1/2}\Phi(-z).
\end{align*}
Since $z\to\infty$ and $z=O(A)$ uniformly on the ball,
\begin{align*}
 \rho_k-\max_{j>k}\rho_j
 &\ge(1-Je^{-z-1/2})\Phi(-z)
 \nbrk\ge\tfrac12\Phi(-z)\ge e^{-CA^2}.
\end{align*}
Outside the ball, the difference is at least $-1$.
Taking $\hat\EE_k$ and using~\eqref{eq:gain-isolation} gives
\[
 \hat D_k-\hat C_k\ge e^{-CA^2}-Ce^{-c\Delta_I^2}>0.
\]
A union bound over $k<K$ proves~\eqref{eq:gain-stopping}.
\qed

\section{Implementation details}
\label{sec:computation}

\subsection{Additional details of Algorithm~\ref{alg:ads}}
Propositions~\ref{prop:eps-matched}--\ref{prop:pch} assume that $\hat D_k$ and $\hat C_k$ are computed exactly under the fitted model.
This section describes the implementation details of 
simulations in Section~\ref{sec:simu} and the data analyses 
in Sections~\ref{sec:wls} and~\ref{sec:public-data}.
We note that none of these choices affects validity, 
since Proposition~\ref{prop:fwer} holds for every rule that uses only the pilot and the auxiliary randomness.

In all our data analyses and simulations, our method \adaplan replaces $\hat C_k$ in Algorithm~\ref{alg:ads} by $\max\{\hat L_k,\hLroll\}$.
Since both $\hat L_k$ and $\hLroll$ are lower bounds for $\hat C_k$ 
under the common fitted model, their maximum is also a lower bound
(when both are computed exactly, the maximum equals $\hLroll$ by~\eqref{eq:lookahead-order}).
For computational efficiency, 
we evaluate $\hLroll$ only when $\hat D_k\ge\hat L_k$, since 
\adaplan otherwise continues regardless of the value of $\hLroll$.

\paragraph{Look-ahead value}
On the fitted model, $\hat L_k=\max_{j>k}\hat\EE_k[\hat D^{(k)}_j]$.
By the tower property, $\hat\EE_k[\hat D^{(k)}_j]=\sum_{\ell=1}^M\hat\EE_k[\ind\{\ell\in\calS_j\}\,\pi_{j,\ell}(\mu_\ell)]$, where $\pi_{j,\ell}$ is the planning power~\eqref{eq:pi} at step $j$, with the scales kept at their values at step $k$.
For $j>k$, let $\varsigma_{j|k,\ell}(u)$ be the probability that hypothesis $\ell$ passes the screen at step $j$, given the current pilot and $\mu_\ell=u$.
For a screen with threshold $\tilde\tau_{j,\ell}$ on the pilot mean,~\eqref{eq:future-pilot} gives
\begin{align}
\varsigma_{j|k,\ell}(u)=1-\Phi\bigg(\frac{m_j\tilde\tau_{j,\ell}-m_kx_{k,\ell}-(m_j-m_k)\,u}{\hat\sigma_{k,\ell}\sqrt{m_j-m_k}}\bigg),
\label{eq:screen-prob}
\end{align}
and for partial conjunction, $\varsigma_{j|k,\ell}$ is the product of these probabilities over the studies.
The planning power $\pi_{j,\ell}$ depends on the other hypotheses only through the Bonferroni level $\alpha/|\calS_j|$.
We replace $|\calS_j|$ by its predicted value $\bar q_{j|k}=\sum_{\ell=1}^M\int\varsigma_{j|k,\ell}(u)\,\hat\Pi_{k,\ell}(du)$, which is accurate when many hypotheses pass the screen, and obtain
\begin{align}
\hat L_k=\max_{j>k}\sum_{\ell=1}^M\int\varsigma_{j|k,\ell}(u)\,\pi_{j,\ell}(u)\,\hat\Pi_{k,\ell}(du),
\label{eq:lookahead-closed}
\end{align}
where $\pi_{j,\ell}$ now uses the level $\alpha/(\bar q_{j|k}\vee1)$.
For the Sens-Val screen, the threshold $\tilde\tau_{j,\ell}$ also depends on the confirmatory level and, hence, on the number of retained hypotheses we want to predict.
Let $\bar q_{j|k}(d)$ be the predicted number when $\tilde\tau_{j,\ell}$ is computed at the level $\alpha/d$.
We look for the solution of $d=\bar q_{j|k}(d)\vee1$, which is unique because a larger $d$ makes the screen stricter and $\bar q_{j|k}(d)$ smaller.
Following \cite{bekerman2024planning}, we adopt an iterative approximation and start from $d_0=|\calS_k|\vee1$, and set $d_t=\bar q_{j|k}(d_{t-1})\vee1$, rounded to the nearest integer, for $t=1,2,\dots$.
We stop when $d_t=d_{t-1}$ or after five iterations, and we use the last computed value of $\bar q_{j|k}(\cdot)$ and its thresholds in~\eqref{eq:lookahead-closed}.
In the simulations, we evaluate the posteriors at the pilot means binned into $200$ equal bins, into $64$ bins per study for partial conjunction, and, for matched pairs, into $200$ bins of the pilot mean and $6$ bins of the log pilot standard deviation.

\paragraph{Rollout value}
On the fitted model, $\hLroll=\hat\EE_k[\max\{\hat D^{(k)}_{k+1},\hat L^{(k)}_{k+1}\}]$, where $\hat L^{(k)}_{k+1}$ is the look-ahead value~\eqref{eq:lookahead-closed} at step $k+1$ with the prior kept at $\hat G_k$.
We estimate this expectation by Monte Carlo with $N_{\rm mc}=16$ draws, which use the auxiliary randomness $\zeta$ in~\eqref{eq:Fk}.
In each draw, we sample $\mu_\ell$ from $\hat\Pi_{k,\ell}$, independently across hypotheses, and then the next block of the pilot from~\eqref{eq:future-pilot}.
On the simulated pilot at step $k+1$, we recompute the screen, the reward $\hat D^{(k)}_{k+1}$ and the look-ahead value $\hat L^{(k)}_{k+1}$, and we average $\max\{\hat D^{(k)}_{k+1},\hat L^{(k)}_{k+1}\}$ over the draws.

\section{The Wisconsin Longitudinal Study linked to the 1940 Census}
\label{sec:dataset}

The Wisconsin Longitudinal Study (WLS) has tracked a sample of $10{,}317$ men and women who graduated from Wisconsin high schools in 1957, with follow-up waves in 1975, 1992, 2004, and 2011 \citep{herd2014cohort,williams2021assessing,williams2025dementia}. 
Recently, WLS respondents have been linked to their childhood households in the 1940 U.S. Census.\footnote{\url{https://www.archives.gov/research/census/1940}.} 
The linkage provides information about the household and the socioeconomic circumstances in which respondents grew up, including measures of parental education, household income, housing tenure, household composition, and rural or urban residence. 

The longitudinal WLS interviews and questionnaires contain detailed measures of cognition, physical and mental health, functional status, psychological well-being, personality, family formation, and adult socioeconomic attainment.
Together with the Census linkage, these data permit an outcome-wide matched observational study of how childhood socioeconomic circumstances are associated with multiple dimensions of later life.
In this study, the linked dataset contained $8{,}931$ respondents before preprocessing, with linkage implemented using a private identifier. 
After excluding respondents who were missing the exposure, age, or at least $20\%$ of the outcomes, and forming nonbipartite pairs~\citep{lu2011optimal}, the analytic sample
contained $4{,}268$ unique WLS graduates across $I=2{,}134$ matched pairs.
Details of the dataset, its preprocessing and matching are presented in the following sections.

\subsection{Exposure: the childhood SES index}

\begin{figure}[ht]
    \centering
    \includegraphics[width=0.75\linewidth]{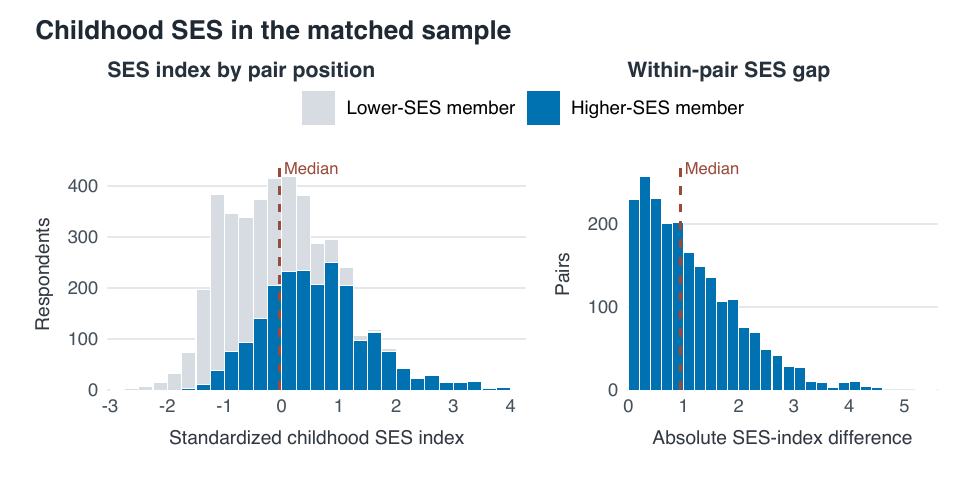}
    \caption{Histogram of SES index and paired SES difference after matching.}
    \label{fig:ses}
\end{figure}

The exposure is a continuous standardized index of socioeconomic status (SES) in the respondent's childhood household, where larger index values indicate higher childhood SES and the index is treated as a continuous dose. 
The SES index supplied by the WLS team is constructed from the linked 1940 Census dataset, using principal components analysis \citep{vyas2006constructing}, to aggregate and quantify, among others, respondents' parental occupation, education, household income, housing tenure, household composition, and rural or urban residence.
The SES distributions of the higher- and lower-SES members in the final matched sample, together with the paired gaps, are shown in Figure~\ref{fig:ses}.

\subsection{Data preprocessing}

The analysis dataset was constructed from the WLS dataset (release 15.2 data \url{https://researchers.wls.wisc.edu/data/survey-data/}), linked to 1940 U.S.\ Census person and household records.
We combine respondents' records from both datasets by matching private identifiers, and after linkage, each of the $8{,}931$ identifiers matches exactly one graduate record in both source files.

For baseline covariates (age and sex) for matching, and the SES index, we remove records with any missingness in these three variables (no missingness in sex, missing age for $335$ respondents, and missing SES index for $185$ respondents).
For outcome panels, negative WLS missing-value codes were set to missing for the Big Five measures, selected Ryff well-being measures, HUI3 single-attribute scores, self-rated health items, and the two family-formation outcomes. For the overall HUI3 utility, which can legitimately be negative, only values below $-1$ were set to missing.
Negative values were retained for the residualized or standardized cognition and physical-function measures because they represent valid scores.
Cognition variables supplied by the WLS team with imputed values were used as provided.

Concretely, with a total of $62$ outcomes (to be introduced in Section~\ref{sec:outcomes}) and baseline covariates, we first required complete graduate sex, graduate age, and childhood SES index, which left $8{,}418$ graduates.
We then required the remaining graduates to have observed values for at least $80\%$ of the $62$ outcomes, equivalent to at least $50$ observed outcomes. Removing graduates with severe missingness retained $4{,}268$ graduates. 
We note that these $4{,}268$ graduates have complete covariate observations for matching, and the remaining missing entries are handled in the testing stage for each outcome individually, i.e., we will use only matched pairs in which both respondents have an observed value. 

\subsection{Matching}\label{sec:match}

To reduce measured differences unrelated to the childhood SES index, we formed
pairs of respondents who were similar on the two fields available to the active matching procedure but differed in SES. 
In this study, we use baseline covariates age and sex: graduate sex came from \nolinkurl{z_sexrsp} in the restricted WLS release, and graduate age came from \nolinkurl{agersp} in the same record.
The choice of these two variables is that age and sex are external to the childhood SES index itself and could affect outcomes while not being consequences of socioeconomic status or adult health.

Matching was based on graduate sex and age, standardized over the eligible sample, using optimal non-bipartite matching with Euclidean distance. 
Within the $4{,}268$-graduate eligible sample, graduate sex (numeric WLS code 1 or 2) and graduate age (integer years) were each centered and divided by their sample standard deviation. For graduates $i$ and $j$, the resulting distance was $d_{ij}=\{[(\mathrm{sex}_i-\mathrm{sex}_j)/s_{\mathrm{sex}}]^2+[(\mathrm{age}_i-\mathrm{age}_j)/s_{\mathrm{age}}]^2\}^{1/2}$, where the two standard deviations were calculated over the eligible sample and childhood SES did not enter this distance.
The pipeline computed this distance with the defaults \texttt{scale(center = TRUE, scale = TRUE)} and \texttt{stats::dist(method = "euclidean")}, converted the full distance matrix using \texttt{nbpMatching::distancematrix}, and called \texttt{nbpMatching::nonbimatch(dm)} to minimize the total within-pair distance.
No optional \texttt{nonbimatch} argument was overridden: \texttt{threshold = NA} imposed no distance threshold or chameleon matches, and \texttt{precision = 6} used the package's default six-digit precision.

\begin{figure}[ht]
    \centering
    \includegraphics[width=0.75\linewidth]{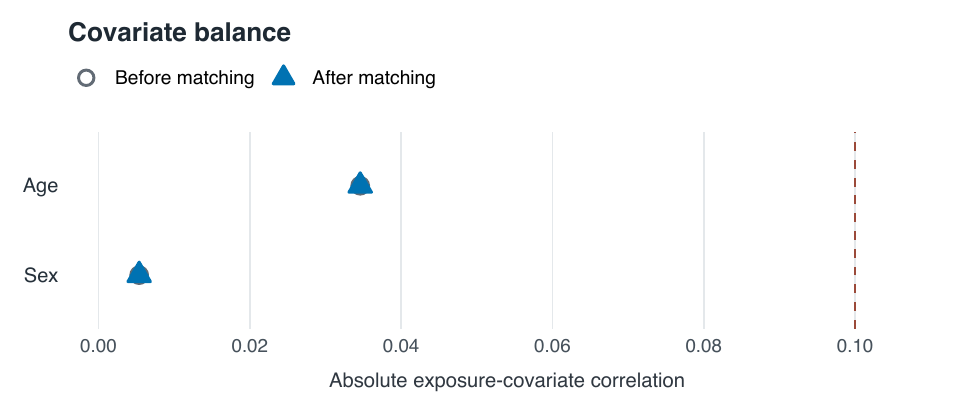}
    \caption{Absolute exposure-covariate correlations before and after matching.}
    \label{fig:love-plot}
\end{figure}

Because childhood SES is continuous, Figure~\ref{fig:love-plot} follows the \texttt{cobalt} convention and reports absolute SES--covariate correlations rather than standardized mean differences. The before-matching statistics use all $4{,}268$ eligible graduates. 
Because the matching retained all eligible graduates and there were no unmatched respondents, the after-matching statistics use the same respondents with unit weights. Consequently, the before- and after-matching correlations overlap exactly in the figure. Both are calculated using the unadjusted standard deviations.
Pair-level agreement is summarized separately. Of the $2{,}134$ pairs, $2{,}132$ were matched exactly on graduate sex and $2{,}132$ were matched exactly on graduate age; $2{,}131$ were exact on both covariates. The two age-discordant pairs differed by one and two years, respectively.

\subsection{Pre-specified panel of outcomes}\label{sec:outcomes}

In this study, we consider a panel of $62$ outcomes spanning a wide range of measurements. 
These items were selected based on pre-existing evidence that they were linked to childhood SES.
Of these, $56$ are continuous, ordinal, or count measures that can be analyzed through the continuous-outcome procedure, and six are binary chronic-disease indicators.
Together, they capture cognition, mental and physical health, functional status, psychological well-being, personality, adult socioeconomic attainment, economic preferences, and family formation. 

The full list of outcomes in this study is presented as follows.
\paragraph*{Adult socioeconomic anchors ($3$ outcomes, higher$=$more)}
\begin{itemize}[leftmargin=2em,itemsep=0.15em,topsep=0.25em]
    \item Household income in 1992, transformed using the inverse hyperbolic sine
    (\nolinkurl{ihsTHI92imp}).
    \item Net worth in 2004, transformed using the inverse hyperbolic sine
    (\nolinkurl{ihsNW04imp}).
    \item Completed years of education recorded in the 1992--93 interview
    (\nolinkurl{edyrs_base92}).
\end{itemize}

\paragraph*{Cognition ($15$ outcomes, higher$=$more)}
\begin{itemize}[leftmargin=2em,itemsep=0.15em,topsep=0.25em]
    \item Number-series ability in 2010--11, represented by Rasch and simple-form
    scores (\nolinkurl{McArdleRasch11}, \nolinkurl{imp_McArdleSimple11}).
    \item Immediate word-list recall in 2003--05 and 2010--11
    (\nolinkurl{imp_ImRec04}, \nolinkurl{imp_ImRec11}).
    \item Delayed word-list recall in 2003--05 and 2010--11
    (\nolinkurl{imp_DelRec04}, \nolinkurl{imp_DelRec11}).
    \item Letter fluency in 2003--05 and 2010--11
    (\nolinkurl{imp_LetFlu04}, \nolinkurl{imp_LetFlu11}).
    \item Category fluency in 2003--05 and 2010--11
    (\nolinkurl{imp_CatFlu04}, \nolinkurl{imp_CatFlu11}).
    \item Digit ordering in 2003--05 and 2010--11
    (\nolinkurl{imp_DigOrd04}, \nolinkurl{imp_DigOrd11}).
    \item Six-item WAIS scores in 2003--05 and 2010--11
    (\nolinkurl{imp_wais6item04}, \nolinkurl{imp_wais6item11}).
    \item Standardized modified Telephone Interview for Cognitive Status score
    (\nolinkurl{std_TICS20}).
\end{itemize}

\paragraph*{Physical health, physical function, and activities of daily living
($6$ outcomes)}
\begin{itemize}[leftmargin=2em,itemsep=0.15em,topsep=0.25em]
    \item Number of basic activities of daily living with reported difficulty,
    ranging from 0 to 3 (\nolinkurl{ADLs}). Higher$=$more difficulty.
    \item Body-mass index in 1992 (\nolinkurl{cBMI92}).
    \item Residualized chair-rise speed (\nolinkurl{chair_rise}).
    \item Residualized grip strength (\nolinkurl{grip_strength}).
    \item Residualized walking speed (\nolinkurl{walking_speed}).
    \item Peak-flow lung strength normalized for sex, age, and height
    (\nolinkurl{lung_strength}).
\end{itemize}

\paragraph*{Chronic disease ($7$ outcomes, higher$=$more)}
\begin{itemize}[leftmargin=2em,itemsep=0.15em,topsep=0.25em]
    \item Self-reported hypertension (\nolinkurl{sum_hypertension}).
    \item Self-reported diabetes (\nolinkurl{sum_diabetes}).
    \item Self-reported cancer (\nolinkurl{sum_cancer}).
    \item Self-reported lung disease (\nolinkurl{sum_LungDisease}).
    \item Self-reported heart disease (\nolinkurl{sum_HeartDisease}).
    \item Self-reported stroke (\nolinkurl{sum_stroke}).
    \item Number of reported conditions among stroke, heart disease,
    hypertension, and lung disease, ranging from 0 to 4
    (\nolinkurl{n_chronic_conditions}).
\end{itemize}

\paragraph*{Personality ($5$ outcomes)}
\begin{itemize}[leftmargin=2em,itemsep=0.15em,topsep=0.25em]
    \item Big Five agreeableness (\nolinkurl{big5_agree}).
    \item Big Five conscientiousness (\nolinkurl{big5_consc}).
    \item Big Five extraversion (\nolinkurl{big5_extra}).
    \item Big Five neuroticism (\nolinkurl{big5_neuro}).
    \item Big Five openness (\nolinkurl{big5_open}).
\end{itemize}

\paragraph*{Psychological well-being ($6$ outcomes)}
\begin{itemize}[leftmargin=2em,itemsep=0.15em,topsep=0.25em]
    \item Ryff autonomy (\nolinkurl{ryff_auton}).
    \item Ryff environmental mastery (\nolinkurl{ryff_envmast}).
    \item Ryff mattering (\nolinkurl{ryff_matter}).
    \item Ryff personal growth (\nolinkurl{ryff_pgrow}).
    \item Positive relations (\nolinkurl{positive_rel}).
    \item Purpose in life (\nolinkurl{purp_in_life}).
\end{itemize}

\paragraph*{Mental health ($1$ outcome)}
\begin{itemize}[leftmargin=2em,itemsep=0.15em,topsep=0.25em]
    \item Modified CES-D depressive-symptom score in 2003--05
    (\nolinkurl{depression04}).
\end{itemize}

\paragraph*{HUI3 health utility ($9$ outcomes, higher$=$better)}
\begin{itemize}[leftmargin=2em,itemsep=0.15em,topsep=0.25em]
    \item HUI Mark 3 vision (\nolinkurl{hui_vision}).
    \item HUI Mark 3 hearing (\nolinkurl{hui_hearing}).
    \item HUI Mark 3 speech (\nolinkurl{hui_speech}).
    \item HUI Mark 3 ambulation (\nolinkurl{hui_ambulation}).
    \item HUI Mark 3 dexterity (\nolinkurl{hui_dexterity}).
    \item HUI Mark 3 emotion (\nolinkurl{hui_emotion}).
    \item HUI Mark 3 cognition (\nolinkurl{hui_cognition}).
    \item HUI Mark 3 pain (\nolinkurl{hui_pain}).
    \item Overall multi-attribute HUI Mark 3 utility (\nolinkurl{hui_overall}).
\end{itemize}

\paragraph*{Self-rated health ($4$ outcomes, higher$=$better)}
\begin{itemize}[leftmargin=2em,itemsep=0.15em,topsep=0.25em]
    \item Present self-rated health in 2003--05 and 2010--11
    (\nolinkurl{srh_now_05}, \nolinkurl{srh_now_06}).
    \item Self-rated health relative to peers in 2003--05 and 2010--11
    (\nolinkurl{srh_peers_05}, \nolinkurl{srh_peers_06}).
\end{itemize}

\paragraph*{Economic measures and preferences ($4$ outcomes)}
\begin{itemize}[leftmargin=2em,itemsep=0.15em,topsep=0.25em]
    \item Standardized financial-literacy index (\nolinkurl{zFinLitInd}).
    \item Standardized risk-tolerance index over gains
    (\nolinkurl{zRiskGainInd}).
    \item Standardized risk-tolerance index over losses
    (\nolinkurl{zRiskLossInd}).
    \item Standardized time-preference index (\nolinkurl{zTimePrefInd}).
\end{itemize}

\paragraph*{Family formation ($2$ outcomes)}
\begin{itemize}[leftmargin=2em,itemsep=0.15em,topsep=0.25em]
    \item Number of children ever reported in the 1975--77 interview
    (\nolinkurl{n_children_bio}).
    \item Age at first marriage in years (\nolinkurl{age_first_marriage}).
\end{itemize}

The outcomes retain their source scoring, so a larger value does not have a common meaning across the panel. Larger values generally indicate better cognition, HUI3 health utility, physical performance, or well-being, whereas they indicate more depressive symptoms, neuroticism, activities-of-daily-living difficulty, a higher body mass index, or more chronic conditions on other measures. We interpret each association using the direction of the relevant scale.

\subsection{Comparison with Bonferroni and fixed splits}
\label{sec:wls-baselines}

\begin{figure}
    \centering
    \includegraphics[width=\linewidth]{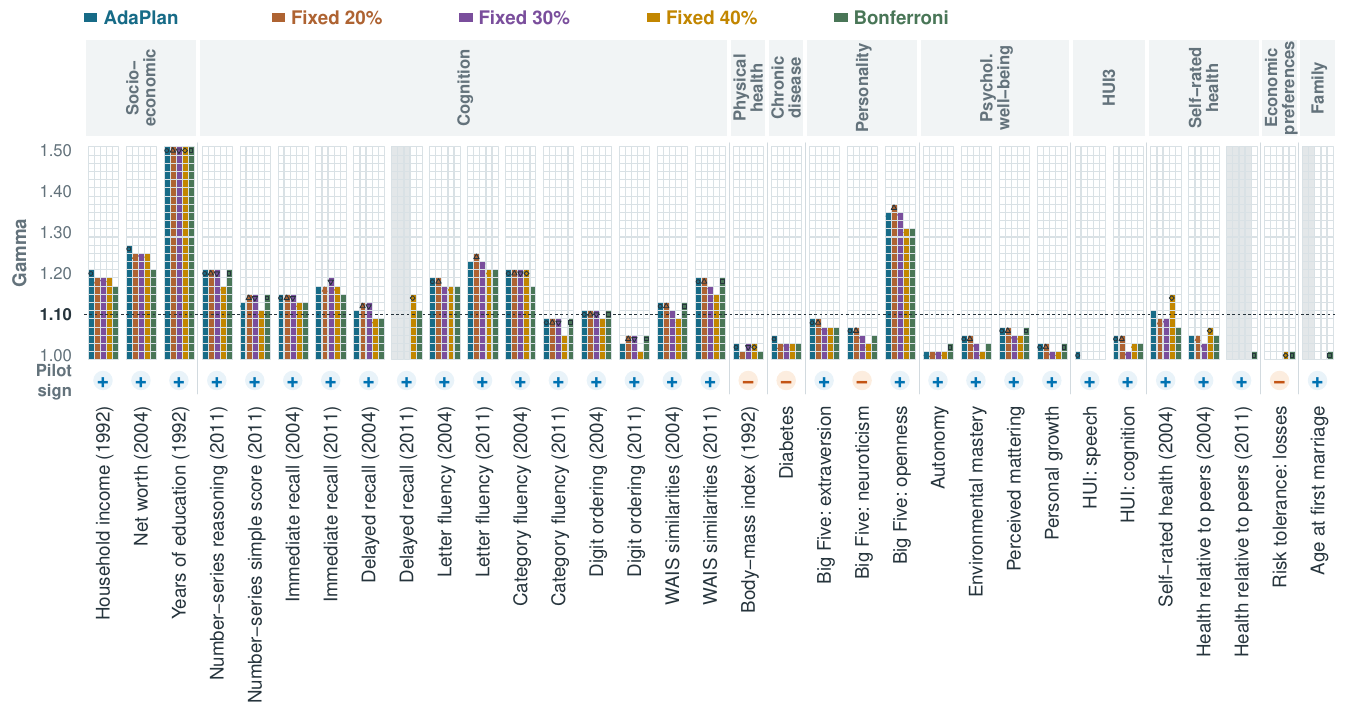}
    \caption{Sensitivity profiles of \adaplan (Adaptive), the fixed splits with $20\%$, $30\%$ and $40\%$ pilots ($420$, $630$ and $840$ pairs) and full-data Bonferroni, for the $33$ outcomes that at least one method rejects at some $\Gamma$ on the grid. The signs are the directions frozen on the warm-up pilot; Bonferroni tests are two-sided.}
    \label{fig:sens-five}
\end{figure}

Figure~\ref{fig:sens-five} compares \adaplan with full-data Bonferroni and with fixed splits whose pilots hold $20\%$, $30\%$ and $40\%$ of the pairs.
The fixed splits differ from \adaplan only in the size of the pilot, and Bonferroni tests all $62$ outcomes, two-sided, on all pairs.
At the working value $\Gamma=1.1$, \adaplan rejects the most hypotheses, and at every other $\Gamma$ on the grid it stays within one rejection of the best fixed split.
Among the fixed splits, the $20\%$ split does best overall: the larger pilots test fewer hypotheses, but they leave fewer pairs for the confirmatory test and often reject fewer.
Bonferroni rejects the most hypotheses near $\Gamma=1$, through weak associations that the split methods miss, such as health relative to peers in 2011 and age at first marriage, but from $\Gamma=1.04$ on it never rejects more than \adaplan.
For most outcomes, the sensitivity value of \adaplan is at least that of the best fixed split.
Where a fixed split does better, the best pilot size depends on the outcome, for example $20\%$ for openness and $40\%$ for self-rated health in 2004, so no single fixed split is best for every outcome.

\newpage
\appendix

\end{document}